\documentclass[10pt]{iopart}
\usepackage{graphicx}
\makeatletter
\expandafter\let\csname equation*\endcsname\relax
\expandafter\let\csname endequation*\endcsname\relax
\g@addto@macro\ps@myheadings{\def\@oddhead{\hfil\normalfont LLNL-JRNL-2024963}}
\makeatother
\usepackage{amsmath}
\usepackage{amssymb}
\usepackage{xcolor}
\usepackage{placeins}
\usepackage{microtype}

\usepackage[a4paper,textwidth=460pt,textheight=714pt,centering,headheight=13pt,headsep=12pt]{geometry}
\begin{document}

\title[Inventory Coordinate]{A Physics-Based Reduced-Order Framework for Actuator-Driven Edge-Plasma Response: Particle-Inventory Dynamics and Slow-Manifold Reconstruction}

\author{M. Zhao$^1$, X. Xu$^1$, T.D. Rognlien$^1$, B. Dudson$^1$, K.B. Kwon$^2$, B. Zhu$^3$, D. Eldon$^4$, J. van de Wetering$^1$,  H. Lee$^5$, J. Hwang$^6$}

\address{$^1$Lawrence Livermore National Laboratory, 7000 East Ave, Livermore, CA 94550, USA\\
$^2$Department of Applied Physics and Applied Mathematics, Columbia University, New York, NY 10027, USA\\
$^3$Oak Ridge Associated Universities, 100 ORAU Way, Oak Ridge, TN 37830, USA\\
$^4$General Atomics, P.O. Box 85608, San Diego, CA 92186, USA\\
$^5$Samsung C\&T, 26 Sangil-ro 6-gil, Gangdong-gu, Seoul 05288, Republic of Korea\\
$^6$Korea Advanced Institute of Science and Technology, 291 Daehak-ro, Yuseong-gu, Daejeon 34141, Republic of Korea}

\vspace*{5pt}
\begin{indented}
\item[]\rm\raggedright E-mail: \texttt{zhao17@llnl.gov}
\end{indented}

\begin{abstract}
Two-dimensional edge-plasma transport models can couple tens of thousands of variables, making actuator-driven dynamics difficult to interpret and expensive to predict. Building on the identification of an inventory-organized attracting slow manifold, we develop a physics-based predictive reduced-order framework from Jacobian analysis of the complete nonlinear plasma--neutral transport model. UEDGE simulations show how the plasma responds to two experimental controls, gas puffing and heating power. Gas puffing primarily excites one slow mode whose coordinate is the total particle inventory and whose timescale is set by global particle balance. We find nearly the same spatial response per added particle when we vary the prescribed core particle flux or either of two model parameters, the recycling coefficient and pump albedo. Changes in heating power also excite faster modes transverse to this inventory direction, as do changes in the prescribed particle and thermal diffusivities. Time-dependent simulations with sinusoidal actuator modulation, actuator step changes, and switches between steady states confirm the need for transverse corrections. The reduced model is assembled entirely from quantities evaluated at steady states. Jacobian eigenvalues set the modal relaxation rates, the corresponding right eigenvectors specify the full-state response directions, and steady-state sensitivities or neighboring steady states supply the actuator gains. The model therefore predicts full-state dynamics without fitting a library of time-dependent trajectories. We test nonlinear manifold reconstruction, full-state prediction and inverse targeting in the reference configuration. A second configuration with drifts and evolving carbon charge states supports the particle-balance interpretation of the slow mode.
\end{abstract}

\section{Introduction}

Edge-plasma transport is governed by the nonlinear interaction of cross-magnetic-field and parallel transport, neutral dynamics, atomic processes, sheath boundary conditions, impurity radiation, and plasma--wall recycling. Together, these processes determine particle and power exhaust and the transition to detached divertor conditions~\cite{Stangeby2000,Loarte2007,Leonard2018}. State-of-the-art two-dimensional transport codes---including UEDGE, SOLPS-ITER, EDGE2D-EIRENE, SOLEDGE2D-EIRENE, SONIC, and Hermes-3---can therefore involve tens of thousands of coupled variables~\cite{Rognlien1992,Wiesen2015,Harting2011,Bufferand2015,Asakura2022,Dudson2024}. This fidelity is essential for divertor and detachment modeling, but it obscures the organizing dynamics needed for physical interpretation, rapid prediction, and control-oriented modeling.

Experiments nevertheless reveal responses to external actuation that are much simpler than the underlying transport system. Gas-puff-modulation studies on ASDEX Upgrade, TCV, and DIII-D, together with systematic multi-machine comparisons, report smooth exhaust responses that can often be represented by low-order linear or approximately first-order models over the operating ranges examined~\cite{schuster2023,winkel2026,derks2026,ceelen2026,vanberkel2026}. Closed-loop experiments further show that reduced descriptions of divertor observables can support real-time regulation of detachment, impurity-emission fronts, and heat exhaust~\cite{eldon2017,ravensbergen2021,eldon2022,eldon2021nme,gupta2026}. Time-dependent UEDGE simulations exhibit a corresponding spatially coherent, approximately first-order response across density and temperature fields~\cite{ZhaoNF2026,SlowManifoldLetter}. Across these experimental and numerical studies, diagnostic signals at different locations may exhibit related temporal behavior even when their amplitudes, signs, and spatial sensitivities differ. Such independently fitted input--output models are useful for system identification and control, but they do not establish whether the similar responses of different diagnostic observables arise from a common low-dimensional structure of the full plasma state. They also do not directly predict unmeasured fields or reveal whether different actuators excite the same underlying state-space direction.

Our previous work identifies the physical structure behind this simplicity~\cite{SlowManifoldLetter}. One eigenmode---hereafter the \emph{dominant mode}---is spectrally isolated from the remainder of the UEDGE spectrum and dominates the response to particle actuators. Fast particle-conserving processes determine its direction, whereas the directional derivative of the losses due to incomplete recycling and pumping sets its decay rate. Time-dependent simulations further show that this local mode is tangent to a nonlinear attracting slow manifold organized by the total particle inventory.

Whereas our previous work establishes the existence and physical origin of the inventory-organized slow manifold~\cite{SlowManifoldLetter}, the present work develops that structure into a predictive reduced-order framework, quantifies its accuracy for experimental inputs and model parameters, and identifies the transverse-mode corrections required beyond particle-dominated forcing. The central factorization separates the high-dimensional response into (I) actuator-dependent scalar inventory dynamics and (II) an actuator-independent, inventory-conditioned state reconstruction. We test these two factors separately. Throughout this paper, prediction from \emph{steady-state information} means that the reduced model is parameterized by quantities evaluated at steady states: Jacobian eigenvalues that set the relaxation rates, corresponding right eigenvectors that specify the full-state response directions, and actuator gains obtained from steady-state sensitivities or neighboring steady states. No library of time-dependent trajectories needs to be fitted or learned.

The remainder of the paper is organized around the two factors of the proposed description. Section~\ref{sec:model} introduces the simulation configurations, actuators, and response protocols. Section~\ref{sec:framework} then derives the inventory-coordinate framework: scalar dynamics determine how the total particle inventory evolves (factor I), while an inventory-conditioned state direction determines how the full plasma state changes with that inventory (factor II). Section~\ref{sec:timescale} validates the first factor and identifies the particle-loss mechanisms that set its dominant timescale. Section~\ref{sec:reconstruction} validates the second factor across actuators, time-dependent trajectories, and finite excursions, and extends the local state direction to a nonlinear manifold at fixed control parameters. Section~\ref{sec:applications} combines both factors for full-state dynamic prediction, accelerated steady-state initialization, and inverse targeting. Section~\ref{sec:transverse} identifies when the one-coordinate description becomes insufficient and extends the framework with fast transverse modes for power and transport-coefficient actuation. Section~\ref{sec:discussion} gives a physical picture of fast and slow motion and its implications for control. Section~\ref{sec:conclusions} summarizes the results and their limitations.

\section{UEDGE configurations and response methods}
\label{sec:model}

\subsection{Complementary simulation configurations}

We use two complementary UEDGE configurations that differ in numerical resolution and in the optional physics included. The \emph{reference configuration} uses a magnetic equilibrium based on DIII-D~\cite{Fenstermacher2022}, a $40\times24$ physical-cell mesh (poloidal $\times$ radial), and a deuterium plasma--neutral model without cross-magnetic-field drifts or evolving impurity species. It nevertheless retains the coupled nonlinear particle, momentum, energy, neutral, atomic, sheath, recycling, and pumping dynamics and is not a reduced-order model. The relatively compact mesh and state vector make dense parameter scans and time-dependent tests practical and permit easier Jacobian analysis and interpretation.

The \emph{extended-physics configuration} uses a magnetic equilibrium based on KSTAR~\cite{Ko2024}, a $64\times24$ physical-cell mesh, and additionally includes cross-magnetic-field drifts, multi-charge-state impurity transport, and a more detailed numerical and boundary setup. Its UEDGE implementation and steady-state database are described in Ref.~\cite{ZhaoNF2026}. The reference system has $6{,}552$ unknowns. The extended system has $24{,}024$ unknowns, comprising $19{,}920$ differential and $4{,}104$ algebraic variables. We use this configuration to test spatial coherence and the relation between the slow eigenvalue and the deuterium boundary-loss slope. The tests of actuator alignment, nonlinear manifold reconstruction and full-state prediction use the reference configuration.

In the reference case, $n_i$ denotes deuterium ions. The radiation model uses a fixed carbon fraction of $1\%$. The extended configuration evolves the carbon charge states and calculates carbon release by sputtering at material surfaces. Neither configuration uses an independently varied impurity source.

In the reference configuration, UEDGE~\cite{Rognlien1992} treats neutrals as a fluid and solves separate momentum equations for the parallel ion and neutral velocities. Across the magnetic field, the ion velocity follows from anomalous particle diffusion with $D=0.2~\mathrm{m^2\,s^{-1}}$, and the neutral velocity from flux-limited diffusion driven by the neutral pressure gradient. The electron and ion thermal diffusivities are $\chi_e=\chi_i=0.8~\mathrm{m^2\,s^{-1}}$. These diffusivities and the local density and temperature gradients determine the plasma particle and conductive heat fluxes across the separatrix.

The electron and ion energy equations include convection and parallel collisional heat conduction. To approximate kinetic limits on parallel heat transport, we use heat-flux limiters with coefficients of 0.21 for electrons and 1.0 for ions. At the divertor plates, the ion outflow satisfies the Bohm criterion, and sheath heat transmission coefficients set the electron and ion energy fluxes.

At the core interface, we prescribe the net particle flux integrated over the boundary, including the neutral return flux, and impose a poloidally uniform ion density. In the common case the imposed net particle current is zero, and the electron and ion power inputs are each 0.5~MW.

\subsection{Actuators and analysis strategy}

We use \emph{actuator} as shorthand for seven inputs to the simulation. Gas puffing and heating power can be varied experimentally. Core fueling, for example by neutral beam injection, can change the particle flux from the core into the edge. The simulation prescribes this flux at the inner boundary and can vary it independently of the heating power. Relating it to a beam command requires accounting for particle deposition and core transport, as well as the accompanying heating. We vary the recycling coefficient, pump albedo and diffusivities $D$ and $\chi$ as model parameters. Their independent variation need not be achievable experimentally.

Four inputs primarily affect the particle balance. They are the gas-puff rate, divertor recycling coefficient, wall or pump albedo, and core-interface particle flux. They modify particle sources or boundary losses through distinct mechanisms and therefore provide independent tests of whether their high-dimensional responses share a common inventory-conditioned direction. For compact case labels below, $\mathit{igas}$ denotes the imposed gas-puff source setting in amperes of equivalent particle current, $\mathit{igas}=e\Gamma_{\rm puff}$, where $e$ is the elementary charge and $\Gamma_{\rm puff}$ is the injected particle rate in $\mathrm{s}^{-1}$; $\mathit{rec}$ the recycling coefficient (the fraction of incident target particle flux returned as recycled neutrals), and $\mathit{alb}$ the neutral albedo of the pumping surface (the fraction returned from that surface rather than removed; a lower albedo therefore corresponds to stronger pumping). The remaining inputs---input power, perpendicular plasma particle diffusivity $D$, and thermal diffusivity $\chi$---act directly on the energy balance or cross-magnetic-field transport. We use them to probe departures transverse to the inventory direction and thereby identify where the one-coordinate description becomes insufficient.

Figure~\ref{fig:revision_workflow} summarizes the construction and validation workflow. The analysis combines four complementary approaches: Jacobian-based eigenmode and sensitivity calculations at converged steady states, steady-state actuator scans, sinusoidal system identification, and independent step-response tests~\cite{Keesman2011}. Together they examine the same dynamics from local linear, finite-amplitude steady-state, frequency-domain, and time-domain perspectives. We track both the complete plasma state and derived quantities, including the total ion-plus-neutral inventory $N$ and local $n_i$ and $T_e$. The state scaling and eigensolver procedure are described in~\ref{app:modal_numerics}; the perturbation amplitudes, harmonic extraction, response fitting, and spatial aggregation are detailed in~\ref{app:response_protocols}.

\section{Inventory-coordinate framework}
\label{sec:framework}

\subsection{Linearized dynamics and the dominant mode}
\label{sec:linear_dynamics}

The discretized UEDGE equations can be written in descriptor form~\cite{Brenan1996} as
\begin{equation}
 M(\mathbf U)\dot{\mathbf U}=\mathbf R(\mathbf U,\boldsymbol\theta),
 \label{eq:descriptor}
\end{equation}
where $\mathbf U$ is the spatially discretized state, $\boldsymbol\theta$ contains actuators and background parameters, $M$ is the descriptor mass matrix, and $\mathbf R$ is the nonlinear residual. For the reference configuration, the state can be represented schematically as
\begin{equation*}
 \mathbf U=
 \begin{bmatrix}
  \mathbf n_i\\ \mathbf n_g\\ \mathbf u_{\parallel i}\\
  \mathbf u_{\parallel g}\\ \mathbf T_e\\ \mathbf T_i
 \end{bmatrix},
\end{equation*}
where $\mathbf n_i$ and $\mathbf n_g$ are the discrete ion- and neutral-density fields, $\mathbf u_{\parallel i}$ and $\mathbf u_{\parallel g}$ are the corresponding parallel-velocity fields, and $\mathbf T_e$ and $\mathbf T_i$ are the electron- and ion-temperature fields. Each bold lower-case quantity is a column vector containing that field's values over the computational mesh, including the guard-cell unknowns. The resulting state contains $6552$ coupled variables, of which $5712$ are differential and $840$ are algebraic. After partitioning the state as $\mathbf U=(\mathbf U_d,\mathbf U_a)^T$, the mass matrix has the block form
\begin{equation*}
 M(\mathbf U)=
 \begin{pmatrix}
  M_d(\mathbf U) & 0\\
  0 & 0
 \end{pmatrix},
\end{equation*}
where the nonsingular $5712\times5712$ block $M_d$ contains the coefficients of the time derivatives in the continuity, momentum, and energy equations. The $840\times840$ zero block corresponds to algebraic boundary constraints, which contain no time derivatives; hence, $M$ is singular. At a steady state---that is, a fixed point satisfying $\mathbf R(\mathbf U_0,\boldsymbol\theta_0)=0$--- the algebraic rows are eliminated by a Schur complement~\cite{Zhang2005}, following the procedure described in our previous work~\cite{SlowManifoldLetter}, giving
\begin{equation}
 \delta\dot{\mathbf U}=K\delta\mathbf U+B_\theta\delta\theta .
 \label{eq:linear}
\end{equation}
To define these operators, partition the residual Jacobian as $J_{\alpha\beta}=\partial\mathbf R_\alpha/\partial\mathbf U_\beta$ and the residual derivative as $\mathbf R_{\theta,\alpha}=\partial\mathbf R_\alpha/\partial\theta$, where $\alpha,\beta\in\{d,a\}$ denote differential and algebraic components. The reduced dynamical Jacobian and actuator-input operator are then
\begin{equation*}
 K=M_d^{-1}\!\left(J_{dd}-J_{da}J_{aa}^{-1}J_{ad}\right),\qquad
 B_\theta=M_d^{-1}\!\left(\mathbf R_{\theta,d}-J_{da}J_{aa}^{-1}\mathbf R_{\theta,a}\right).
\end{equation*}
Thus, $\mathbf R_\theta=\partial\mathbf R/\partial\theta$ describes how the actuator changes the original residual, whereas $B_\theta$ maps that forcing into the reduced differential-state dynamics after algebraic elimination and multiplication by $M_d^{-1}$. In Eq.~\eqref{eq:linear} and below, the subscript $d$ is suppressed for compactness; the algebraic perturbations are reconstructed from $\delta\mathbf U_a=-J_{aa}^{-1}(J_{ad}\delta\mathbf U_d+\mathbf R_{\theta,a}\delta\theta)$ whenever the full state is required.

Because $K$ is generally non-normal, its right and left eigenvectors play distinct roles in the forced response~\cite{TrefethenEmbree2005}. Let $\mathbf v_k$ and $\mathbf w_k$ denote these eigenvectors,
\begin{equation}
 K\mathbf v_k=\lambda_k\mathbf v_k,\qquad \mathbf w_k^T K=\lambda_k\mathbf w_k^T,\qquad \mathbf w_j^T\mathbf v_k=\delta_{jk}.
 \label{eq:biorthogonal}
\end{equation}
We refer to the decomposition in Eq.~\eqref{eq:biorthogonal} as the \emph{biorthogonal eigenmode analysis}. It provides both the state-response directions $\mathbf v_k$ and the adjoint directions $\mathbf w_k$ that determine how external forcing excites those responses.
Expanding the state as $\delta\mathbf U(t)=\sum_k a_k(t)\mathbf v_k$ and projecting Eq.~\eqref{eq:linear} with $\mathbf w_k$ gives the time-domain modal dynamics
\begin{equation}
 \dot a_k(t)=\lambda_k a_k(t)+b_k\delta\theta(t),\qquad b_k\equiv\mathbf w_k^TB_\theta.
 \label{eq:modal_time}
\end{equation}
This form separates the intrinsic modal rate $\lambda_k$ from the actuator--mode coupling $b_k$. For a step $\delta\theta(t)=\Delta\theta H(t)$, where $H(t)$ is the Heaviside step function, and zero initial perturbation,
\begin{equation}
 a_k^{\rm step}(t)=\frac{b_k\Delta\theta}{-\lambda_k}\left(1-e^{\lambda_k t}\right).
 \label{eq:step_response}
\end{equation}
For a sinusoidal input $\delta\theta(t)=\Delta\theta\cos(\omega t)$, the steady periodic response after the initial transient is
\begin{equation}
 a_k^{\rm sin}(t)=\mathrm{Re}\!\left[\frac{b_k\Delta\theta}{i\omega-\lambda_k}e^{i\omega t}\right].
 \label{eq:sinusoidal_response}
\end{equation}
For a real stable mode $\lambda_k=-1/\tau_k$ and real $b_k$, Eq.~\eqref{eq:sinusoidal_response} has amplitude $|b_k|\Delta\theta\tau_k/[1+(\omega\tau_k)^2]^{1/2}$ and phase lag $\tan^{-1}(\omega\tau_k)$. These are the step and sinusoidal forms used in the validation sections below.

\begin{figure}[tbp]
 \centering
 \includegraphics[width=314.88pt]{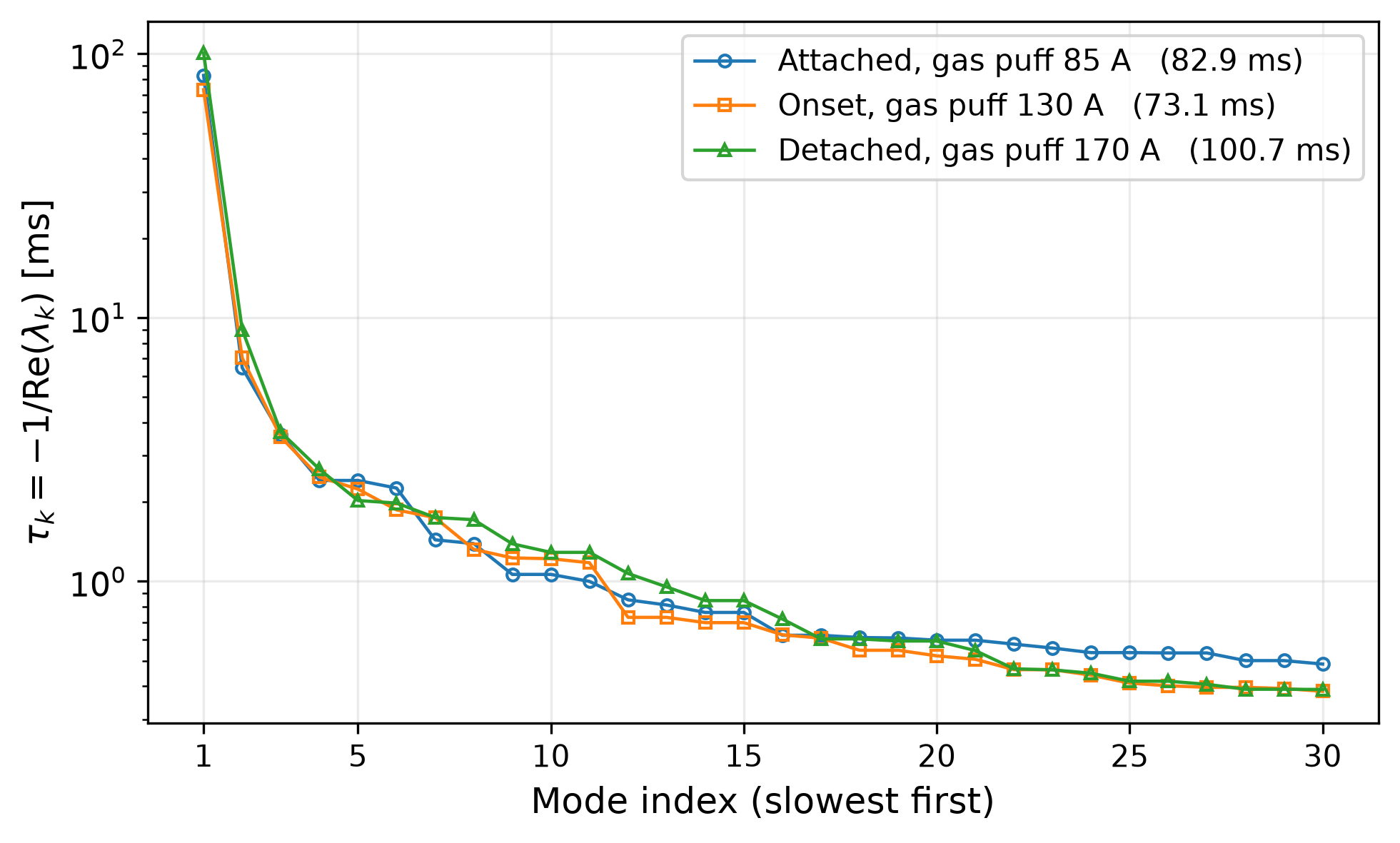}
 \caption{Jacobian eigenmode timescale spectrum for the first 30 computed modes in scan (i) at gas-puff rates of 85~A (attached), 130~A (onset) and 170~A (detached), expressed as equivalent particle currents. The ratio $\tau_1/\tau_2$ is 12.8 in the attached state, 10.4 at onset and 11.2 in the detached state. The legend gives $\tau_1$.}
 \label{fig:eigen_timescales_placeholder}
\end{figure}

The same responses can be written compactly as a modal transfer-function expansion~\cite{Antoulas2005}. For complex Laplace frequency $s$ and zero initial perturbation,
\begin{equation}
 \delta\mathbf U(s)=\sum_k\frac{\mathbf v_k\mathbf w_k^TB_\theta}{s-\lambda_k}\,\delta\theta(s).
 \label{eq:modal_response}
\end{equation}
The reduction to a single mode is an observed property of the UEDGE dynamics, not an assumption of the present model. Our previous work~\cite{SlowManifoldLetter} shows that, across attached, detachment-onset, and detached steady states, the slowest stable eigenvalue $\lambda_1$ is separated from the remainder of the spectrum by approximately an order of magnitude (Fig.~\ref{fig:eigen_timescales_placeholder}). Its associated mode, whose spatial structure is given by the right eigenvector $\mathbf v_1$, accounts for $97.7\%$ of the inventory sensitivity in the attached gas-puff example (Fig.~\ref{fig:modal_inventory_placeholder}). The one-mode reconstruction of the full-state sensitivity has a relative error of $10.4\%$ (Fig.~\ref{fig:ni_sensitivity}). Section~\ref{sec:tangent_agreement} tests the normalized directions for the other particle inputs. We therefore call it the \emph{dominant mode}: ``dominant'' refers to its leading contribution to the actuator-driven response, while ``spectrally isolated'' describes the separation of $\lambda_1$ from the faster eigenvalues. Both terms refer to the same mode-1 eigenpair $(\lambda_1,\mathbf v_1)$. Consequently, after the faster modes have decayed, Eq.~\eqref{eq:modal_response} reduces to
\begin{equation}
 \delta\mathbf U(s)\simeq\frac{\mathbf v_1\mathbf w_1^TB_\theta}{s-\lambda_1}\,\delta\theta(s),
 \label{eq:dominant_response}
\end{equation}
which contains one spatial response direction $\mathbf v_1$ and one temporal pole $\lambda_1$. Section~\ref{sec:timescale} tests this dominance independently using sinusoidal actuator modulations, actuator step changes, and local responses throughout the plasma domain.

\subsection{Total particle inventory as the dominant-mode coordinate}
\label{sec:inventory_coordinate}

The physical meaning of the dominant mode becomes apparent when the ion and neutral continuity equations are summed over the computational domain. Internal particle-conserving processes, including transport between cells and ionization--recombination exchange, cancel in this sum, leaving the total particle inventory
\begin{equation}
 N=\mathbf q^T\mathbf U,
 \label{eq:inventory}
\end{equation}
where $\mathbf q$ contains the finite-volume cell weights for the ion and neutral densities and zeros for the remaining fields. Taking a time derivative gives $\dot N=\mathbf q^T\dot{\mathbf U}$. To connect this state-space expression to the descriptor residual in Eq.~\eqref{eq:descriptor}, define $\boldsymbol\ell^T$ to sum the ion and neutral continuity equation rows, including their finite-volume normalization, such that $\boldsymbol\ell^TM=\mathbf q^T$. Then
\begin{equation}
 \dot N=\mathbf q^T\dot{\mathbf U}=\boldsymbol\ell^TM\dot{\mathbf U}=\boldsymbol\ell^T\mathbf R.
 \label{eq:inventory_residual}
\end{equation}
In this residual sum, transport fluxes between neighboring cells cancel pairwise, ionization and recombination cancel between the ion and neutral equations, and momentum and energy processes do not change the particle number. Only external particle sources and boundary losses due to incomplete recycling and pumping remain. Therefore,
\begin{equation}
 \dot N=\Gamma_{\rm src}(\boldsymbol\theta)-\Gamma_{\rm loss}(\mathbf U,\boldsymbol\theta),\qquad \Gamma_{\rm loss}=\Gamma_{\rm rec\,loss}+\Gamma_{\rm pump}.
 \label{eq:balance}
\end{equation}
Here $\Gamma_{\rm src}$ includes the gas-puff source and imposed core-interface particle flux, while $\Gamma_{\rm rec\,loss}$ is the rate at which ions reach the targets and walls without returning as recycled neutrals. Thus, $N$ is a distinguished global balance variable even before a modal approximation is made. Two profiles with the same $N$ can have different boundary fluxes and hence different $\dot N$.

\begin{figure}[tbp]
 \centering
 \includegraphics[width=384pt]{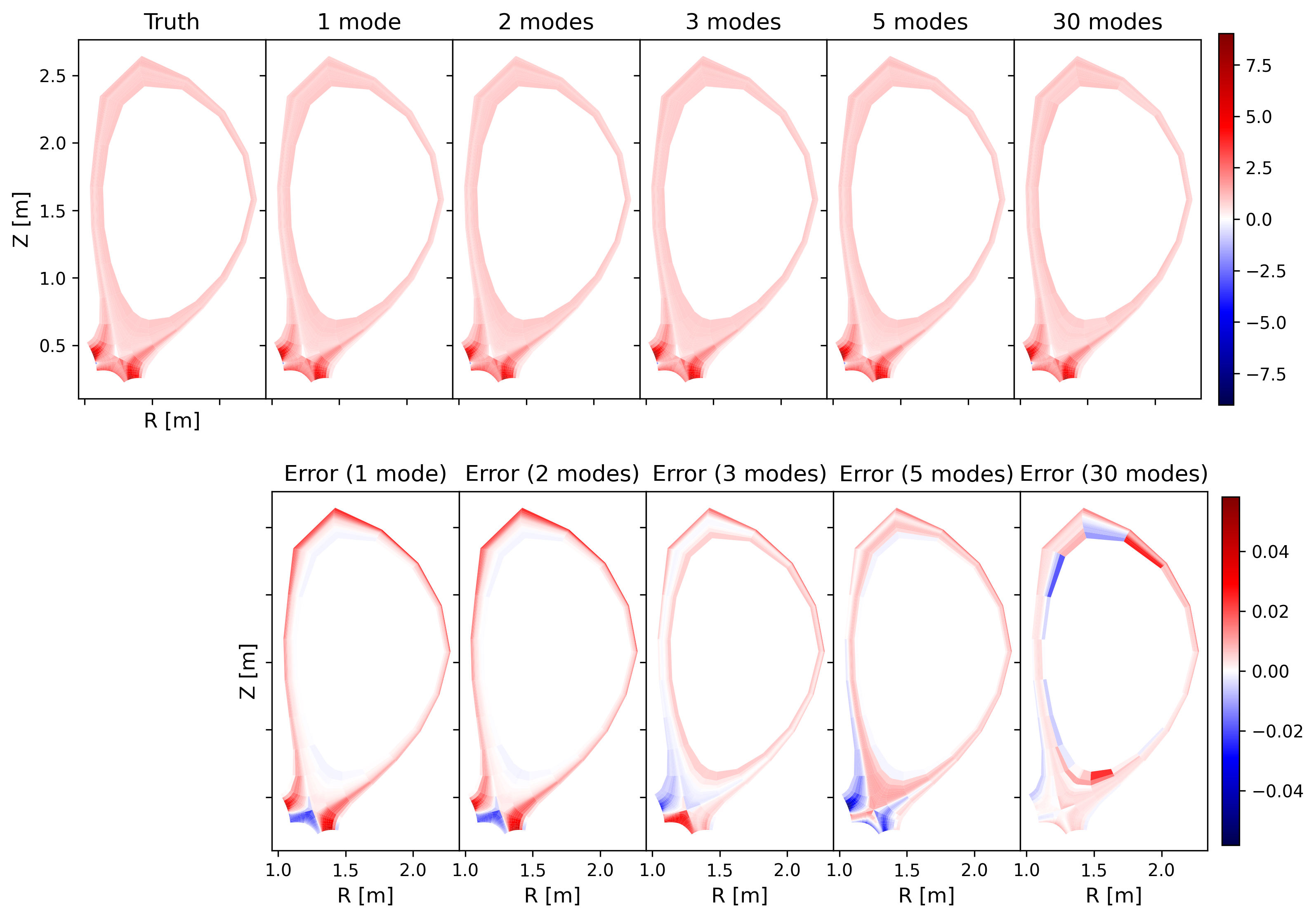}
 \caption{Spatial reconstruction of the normalized ion-density sensitivity $(dn_i/d\theta)/(n_i/\theta)$ using an increasing number of modes. Top: the UEDGE sensitivity field and reconstructions using 1, 2, 3, 5, and 30 modes. The single-mode reconstruction already captures the overall spatial pattern, including features near the divertor targets. Bottom: the signed error (UEDGE sensitivity minus modal reconstruction), normalized by the peak absolute value of the UEDGE field and shown on a finer color scale. The full-state relative reconstruction error decreases from $10.4\%$ with one mode to $0.9\%$ with 30 modes.~\ref{app:eigen_truncation} discusses the 30-mode truncation and the increasing conditioning sensitivity of the higher-rank reconstruction.}
 \label{fig:ni_sensitivity}
\end{figure}

\begin{figure}[tbp]
 \centering
 \includegraphics[width=384pt]{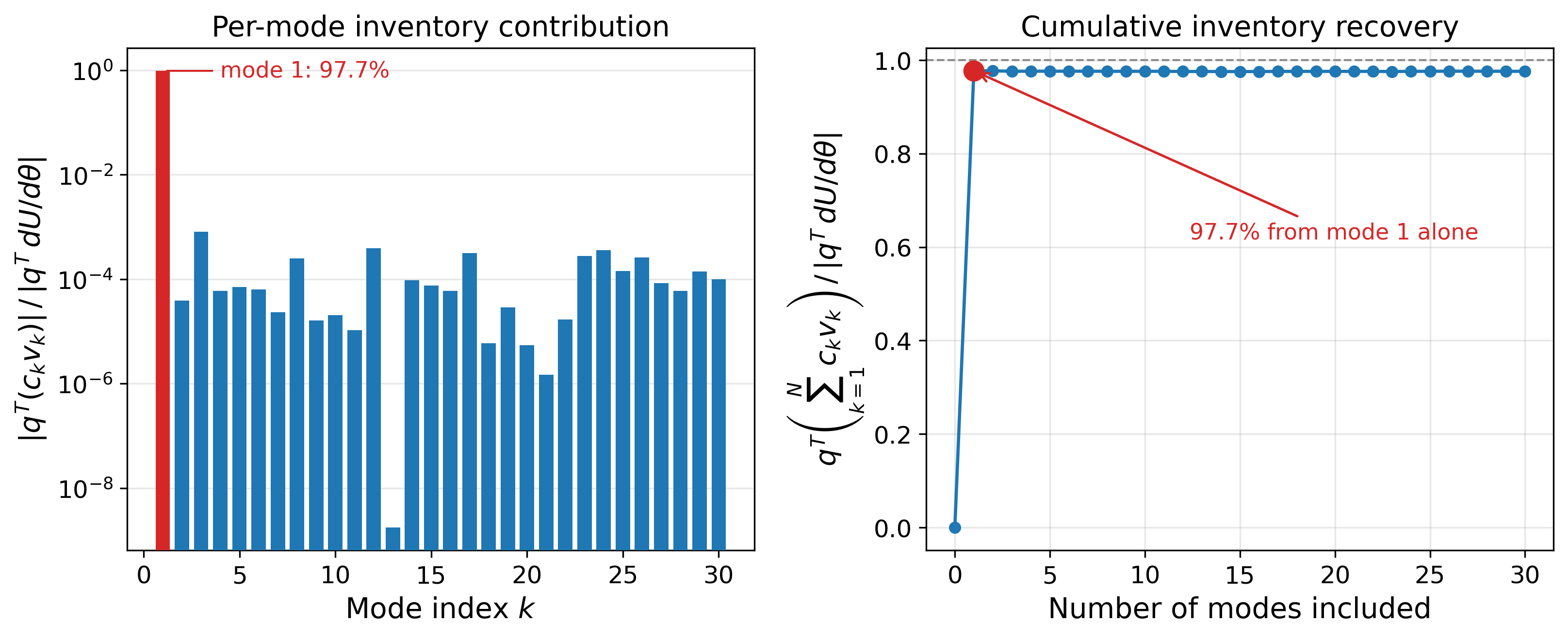}
 \caption{Modal decomposition of the particle-inventory response. Left: contribution $|\mathbf q^T(c_k\mathbf v_k)|$ from each mode, normalized by the total response. The dominant mode alone accounts for 97.7\%. Right: cumulative recovery as successive modes are added; the response is already near unity after the first mode.}
 \label{fig:modal_inventory_placeholder}
\end{figure}

For a modal perturbation $\delta\mathbf U=\sum_k a_k\mathbf v_k$, the associated inventory perturbation is
\begin{equation}
 \delta N=\mathbf q^T\delta\mathbf U=\sum_k a_k\mathbf q^T\mathbf v_k.
 \label{eq:modal_inventory}
\end{equation}
Our previous work evaluates these projections for gas puffing, recycling, pumping, and core particle flux~\cite{SlowManifoldLetter}. For gas puffing, the dominant mode $(\lambda_1,\mathbf v_1)$ carries nearly all of the inventory response. The same reduction is visible spatially: the dominant-mode reconstruction of the ion-density sensitivity $\partial n_i/\partial\theta$ captures the full UEDGE sensitivity pattern, including features near the divertor targets, and the residual decreases as additional modes are included (Fig.~\ref{fig:ni_sensitivity}). Figure~\ref{fig:modal_inventory_placeholder} shows the corresponding modal decomposition of the scalar inventory response. Combining this result with Eq.~\eqref{eq:dominant_response} gives $\delta\mathbf U\simeq a_1\mathbf v_1$ and $\delta N\simeq a_1\mathbf q^T\mathbf v_1$. Because $\mathbf q^T\mathbf v_1\ne0$, the inventory uniquely determines the modal amplitude, $a_1\simeq\delta N/(\mathbf q^T\mathbf v_1)$. The inventory-normalized dominant direction is therefore
\begin{equation}
 \mathbf t_N=\frac{\mathbf v_1}{\mathbf q^T\mathbf v_1},\qquad \mathbf q^T\mathbf t_N=1.
 \label{eq:tangent}
\end{equation}
This normalization makes $N$ the local coordinate along the dominant response: a change $\delta N$ corresponds to the state displacement $\delta\mathbf U\simeq\mathbf t_N\delta N$. Projecting Eq.~\eqref{eq:dominant_response} onto $N$ gives
\begin{equation}
 \delta N(s)=G_{N\theta}(s)\delta\theta(s),\qquad G_{N\theta}(s)=\frac{(\mathbf q^T\mathbf v_1)(\mathbf w_1^TB_\theta)}{s-\lambda_1}.
 \label{eq:inventory_tf}
\end{equation}
Equation~\eqref{eq:inventory_tf} has the standard pole--residue form~\cite{Antoulas2005}, $G_{N\theta}(s)=r_{N\theta}/(s-\lambda_1)$, with
\begin{equation*}
 r_{N\theta}\equiv(\mathbf q^T\mathbf v_1)(\mathbf w_1^TB_\theta)
 =\lim_{s\rightarrow\lambda_1}(s-\lambda_1)G_{N\theta}(s).
\end{equation*}
The quantity $r_{N\theta}$ is therefore called the \emph{modal residue}; physically, it measures the strength with which actuator $\theta$ drives the inventory mode. It is distinct from the zero-frequency or steady-state gain: for $\lambda_1=-1/\tau_1$, $G_{N\theta}(0)=-r_{N\theta}/\lambda_1=r_{N\theta}\tau_1$.
Substitution yields the central factorization
\begin{equation}
 \boxed{\delta\mathbf U(s)\simeq\mathbf t_N\,\delta N(s)=\mathbf t_NG_{N\theta}(s)\delta\theta(s).}
 \label{eq:factorization}
\end{equation}
This factorization separates \emph{when} from \emph{where}. The transfer function $G_{N\theta}$ maps the actuator perturbation $\delta\theta$ to the scalar inventory response and contains the actuator-dependent gain and phase together with the shared pole $\lambda_1$. The fixed direction $\mathbf t_N$ then maps that scalar response to the full spatial perturbation $\delta\mathbf U$, independent of the actuator that produced it. Thus, the actuator determines the scalar dynamics $G_{N\theta}$, whereas the steady state determines the common state reconstruction $\mathbf t_N$. For any observable $y=\mathbf c_y^T\mathbf U$,
\begin{equation}
 \delta y(s)\simeq\left(\mathbf c_y^T\mathbf t_N\right)G_{N\theta}(s)\delta\theta(s),
 \label{eq:observable}
\end{equation}
so different diagnostic observables share the same pole, while their gains and signs are determined by their projections onto the inventory tangent. Once Eq.~\eqref{eq:factorization} has reconstructed $\delta\mathbf U(s)$, the response of any diagnostic observable follows from the single inner product $\mathbf c_y^T\mathbf t_N$; the dynamics need not be recomputed for each observable. The adjoint projection instead enters through $G_{N\theta}$. Because $K$ is non-normal, $\mathbf v_1$ and $\mathbf w_1$ differ, and the excitation strength $b_1=\mathbf w_1^TB_\theta$ is obtained by projecting the actuator onto the left eigenvector. The rank-one factorization therefore reuses a single actuator--mode projection for all diagnostic observables.

At fixed particle input, linearizing Eq.~\eqref{eq:balance} along the inventory-normalized direction gives
\begin{equation}
 \delta\dot N=-\frac{d\Gamma_{\rm loss}}{dN}\delta N,\qquad \frac{d\Gamma_{\rm loss}}{dN}\simeq\nabla_{\mathbf U}\Gamma_{\rm loss}\cdot\mathbf t_N.
 \label{eq:linear_inventory_balance}
\end{equation}
Projecting the unforced dominant-mode dynamics of Sec.~\ref{sec:linear_dynamics} onto $N$ also gives $\delta\dot N=\lambda_1\delta N$. Specifically, for $\delta\theta=0$, Eq.~\eqref{eq:modal_time} gives $\dot a_1=\lambda_1a_1$. Because $\delta N\simeq a_1\mathbf q^T\mathbf v_1$, it follows that $\delta\dot N\simeq\lambda_1\delta N$. Comparing the two expressions yields
\begin{equation}
 \lambda_1=-\frac{d\Gamma_{\rm loss}}{dN},\qquad \tau_1=\tau_\mathrm{loss}\equiv\left(\frac{d\Gamma_{\rm loss}}{dN}\right)^{-1}.
 \label{eq:loss_time}
\end{equation}
In our previous work~\cite{SlowManifoldLetter}, we evaluated the two loss derivatives by perturbing each UEDGE steady state by $\pm 10^{-3}N\mathbf t_N$ and differencing the incomplete-recycling and pumping losses. Their sum was $12.04$, $13.69$ and $9.94~\mathrm{s}^{-1}$ in the attached, onset and detached cases, respectively. In each case the sum agreed with $|\lambda_1|$ to within $0.3\%$. The dominant pole of $G_{N\theta}$ thus measures how rapidly the boundary losses restore particle balance.

\subsection{From a local inventory direction to a nonlinear slow manifold}
\label{sec:nonlinear_manifold_framework}

Equations~\eqref{eq:tangent} and~\eqref{eq:factorization} define only a local line through one steady state. Section~\ref{sec:reconstruction} uses trajectories, steady scans and a fixed-parameter construction to test whether the relaxed states follow a common curved path in state space. Changes in power or transport can shift the family itself (Sec.~\ref{sec:transverse}).

We refer to this common curve as a \emph{slow manifold}: it is a one-parameter family of plasma profiles, one for each value of $N$~\cite{Fenichel1979,Jones1995,Kuehn2015,GorbanKarlin2005}. The separation of timescales is diagnosed directly from the full UEDGE dynamics rather than introduced through an explicit asymptotic parameter. Section~\ref{sec:fast_direction} illustrates the physical meaning of attraction to this family. At fixed background parameters $\mathbf p$, we write this family as
\begin{equation}
 \mathbf U=\mathbf F(N;\mathbf p),\qquad \mathbf t(N;\mathbf p)=\frac{\partial\mathbf F}{\partial N},\qquad \mathbf q^T\mathbf t=1.
 \label{eq:nonlinear_map}
\end{equation}
Evaluating the full particle balance~\eqref{eq:balance} on this family defines the scalar rate
\begin{equation*}
 g(N;\mathbf p)\equiv\Gamma_{\rm src}(\mathbf p)
 -\Gamma_{\rm loss}(\mathbf F(N;\mathbf p),\mathbf p).
\end{equation*}
Here $\mathbf p$ collects the fixed values of the controls and background parameters. Motion confined to this manifold satisfies $\dot N=g(N;\mathbf p)$ and $\dot{\mathbf U}=\mathbf t\,g$. Substitution into Eq.~\eqref{eq:descriptor} gives the invariance condition
\begin{equation}
 \mathbf R(\mathbf F,\mathbf p)-M(\mathbf F)\mathbf t(N;\mathbf p)g(N;\mathbf p)=0.
 \label{eq:invariance}
\end{equation}
Equations~\eqref{eq:factorization} and~\eqref{eq:invariance} provide, respectively, the local predictive model and its nonlinear fixed-parameter extension. Section~\ref{sec:manifold_construction} describes how this fixed-parameter manifold is constructed numerically in UEDGE and compares it with the practical proxy obtained from steady-state actuator scans.

\section{Dominant timescale: validation and physical origin}
\label{sec:timescale}

We test the robustness of the dominant timescale $\tau_1$ in four ways: First, we compare seven estimators at fixed physics (Sec.~\ref{sec:routes}). Second, we test the particle-balance interpretation and whether the fitted timescale remains spatially coherent in the extended-physics configuration (Sec.~\ref{sec:kstar_timescale}). Third, we compare gas-puff scans performed at different fixed recycling and pump-albedo settings to test the physical mechanism that determines $\tau_1$ (Sec.~\ref{sec:recycling_control}). Finally, we compare different actuators (Sec.~\ref{sec:actuator_independence_time}). Because $\tau_1$ is the relaxation time of the dominant mode, it is an intrinsic property of the operator $K$: the coupling $b_1=\mathbf w_1^TB_\theta$ determines how strongly an actuator excites the mode, but not how rapidly the mode decays. Agreement among these tests would therefore establish $\tau_1=-1/\lambda_1$ as a physically meaningful property of the steady state rather than an artifact of a particular identification method or actuator.

\subsection{Seven estimators of the dominant timescale}
\label{sec:routes}

Section~\ref{sec:framework} predicts a single dominant timescale $\tau_1=-1/\lambda_1$ that governs the inventory dynamics and, through Eq.~\eqref{eq:observable}, the response of every local observable. We obtain seven estimates from five computational sources. The Jacobian, the boundary-loss derivative and the steady-state scan provide a consistency check [routes (1)--(3)]. Sinusoidal and step simulations independently test the predicted timescale [routes (4)--(7)].

Two routes use the dominant eigenpair: (1) the isolated eigenvalue $\lambda_1$ of the Schur-reduced Jacobian $K$ (Sec.~\ref{sec:linear_dynamics}) and (2) the inverse boundary-loss slope $(d\Gamma_{\rm loss}/dN)^{-1}$ in Eq.~\eqref{eq:loss_time}, evaluated directly from the UEDGE residual without fitting a transient.

Route (3) requires neither the Jacobian nor an evaluation of the governing residual. It uses the finite-difference slope $dN/d\theta_{\rm puff}$ from pairs of independently converged steady states at neighboring gas-puff rates. Each converged state satisfies $\Gamma_{\rm src}=\Gamma_{\rm loss}$; consequently, $\Delta\Gamma_{\rm src}=\Delta\Gamma_{\rm loss}$ between neighboring states, and $\Delta\theta_{\rm puff}/\Delta N=\Delta\Gamma_{\rm loss}/\Delta N$. This ratio approximates $d\Gamma_{\rm loss}/dN$ using only steady-state particle balance. In the small-step limit, it becomes the local derivative of $\Gamma_{\rm loss}$ along the nonlinear-manifold tangent $\mathbf t(N;\mathbf p)$ in Eq.~\eqref{eq:nonlinear_map}. Because gas puffing moves the state almost entirely along $\mathbf t_N$, this derivative closely approximates the fixed-point directional derivative used in route (2). Route (3) thus provides a Jacobian-free estimate based solely on conventional converged steady states.

The remaining four routes combine two forcing protocols with two classes of observables. Routes (4) and (5) fit a first-order model to the sinusoidal frequency responses of, respectively, gain-weighted local fields ($n_i$ and $T_e$ in every grid cell) and the scalar inventory $N$. Routes (6) and (7) fit exponentials to independent step responses of the same two observable classes.~\ref{app:response_protocols} gives the harmonic, exponential, $1/e$, quality-screening, and gain-weighted aggregation procedures.

\begin{figure}[tbp]
 \centering
 \includegraphics[width=384pt]{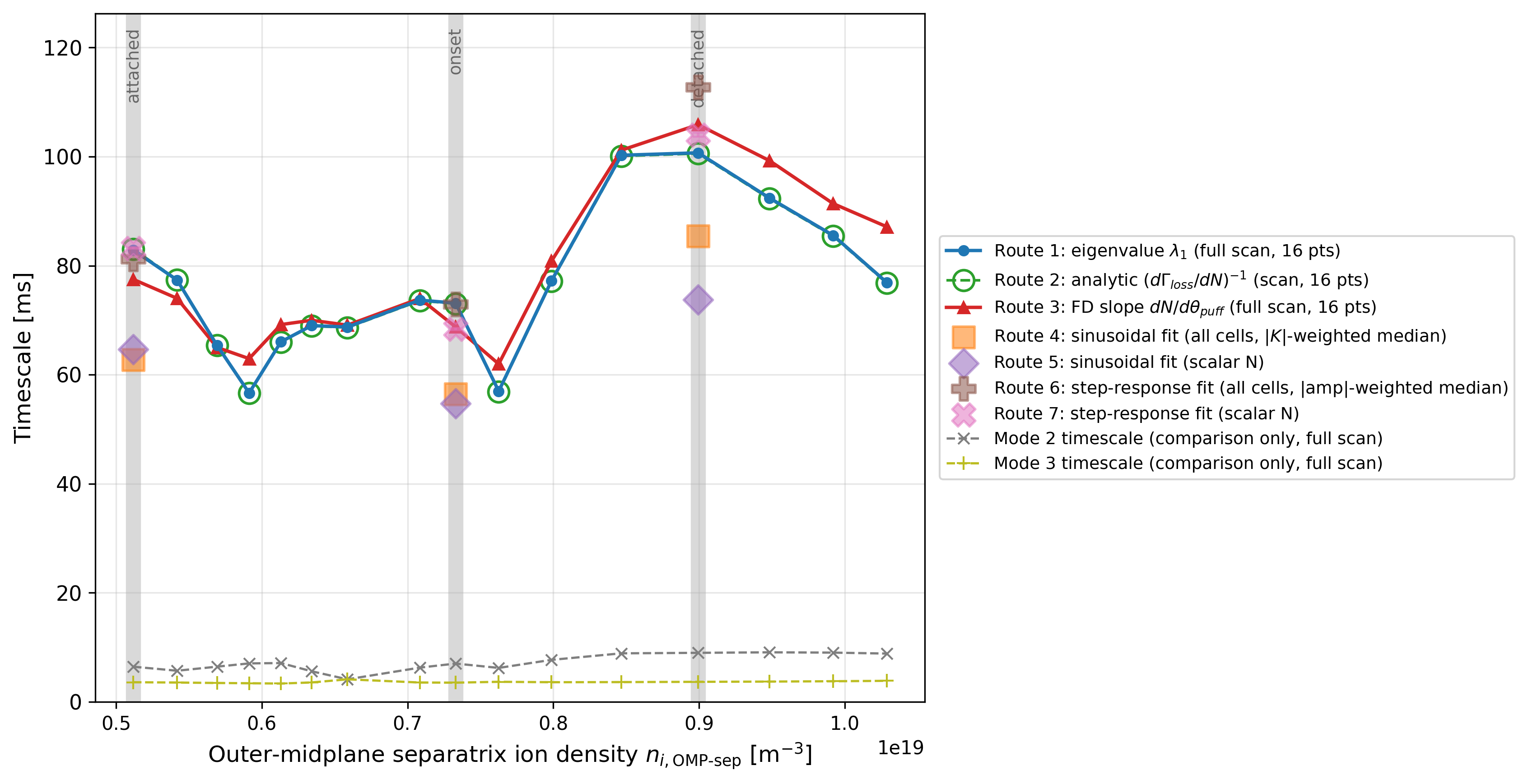}
 \caption{Dominant inventory timescale from seven estimators, plotted against the outer-midplane separatrix ion density $n_{i,\rm OMP\text{-}sep}$ over a $16$-point steady-state gas-puff scan (i) of the reference configuration, with fixed $\mathit{rec}=0.99$ and $\mathit{alb}=0.995$. Routes (1)--(3) cover all 16 scan points. The vertical bands mark the attached, onset and detached states used for routes (4)--(7). The Jacobian timescales of modes 2 and 3 are shorter than the dominant timescale by a factor of $6$--$25$ across the scan.}
 \label{fig:seven_routes_placeholder}
\end{figure}

Figure~\ref{fig:seven_routes_placeholder} compares the seven estimates along gas-puff scan (i). At the three selected operating points, all seven agree with the eigenvalue-based $\tau_1$ to within $26.7\%$. The five estimates from steady states and step responses agree to within $11.9\%$. The residual-based loss derivative (2), evaluated along the eigenvector direction, and the Jacobian-free gas-puff-scan slope (3) track route (1) almost exactly at all $16$ scan points. The sinusoidal routes are the largest outliers and underestimate $\tau_1$ systematically by $15$--$27\%$. In contrast, the step-response estimates scatter about the eigenvalue result without a comparable systematic offset. Routes (4) and (5) exhibit the same bias despite using distinct observables---a gain-weighted summary of all local fields and the scalar inventory, respectively---which implicates the sinusoidal estimator rather than the observable. This estimator weights the middle and upper portions of the frequency range most strongly and is therefore more sensitive to the small ($\sim2.3\%$) contribution from the faster modes $k\ge2$ noted in Sec.~\ref{sec:framework}.

The dominant timescale is nonmonotonic across the scan. Since $\tau_1=(d\Gamma_{\rm loss}/dN)^{-1}$, this behavior reflects the nonmonotonic variation of $d\Gamma_{\rm loss}/dN$ as the balance among transport, ionization, and recycling changes through the attached--onset--detached transition.

\subsection{Spatial coherence of the dominant timescale with extended physics}
\label{sec:kstar_timescale}

The response remains coherent in the KSTAR-based extended-physics simulations, which include cross-magnetic-field drifts and multi-charge-state impurity transport~\cite{ZhaoNF2026}. Here $N$ counts deuterium ions and neutrals. We evaluate the steady-state slope $e\,dN/d\mathit{igas}$ [route (3)] along a 17-point gas-puff scan. At 110, 210 and 450~A, corresponding to attached, onset and detached conditions, we also compute the slow eigenpair of the Schur-reduced Jacobian and evaluate the boundary-loss derivative along its inventory-normalized eigenvector. For this derivative we difference the net deuterium flux through physical boundary faces at fixed puff rate with displacements $\pm 10^{-4}N\mathbf t_N$ about each steady state.

\begin{figure}[tbp]
 \centering
 \includegraphics[width=337.92pt]{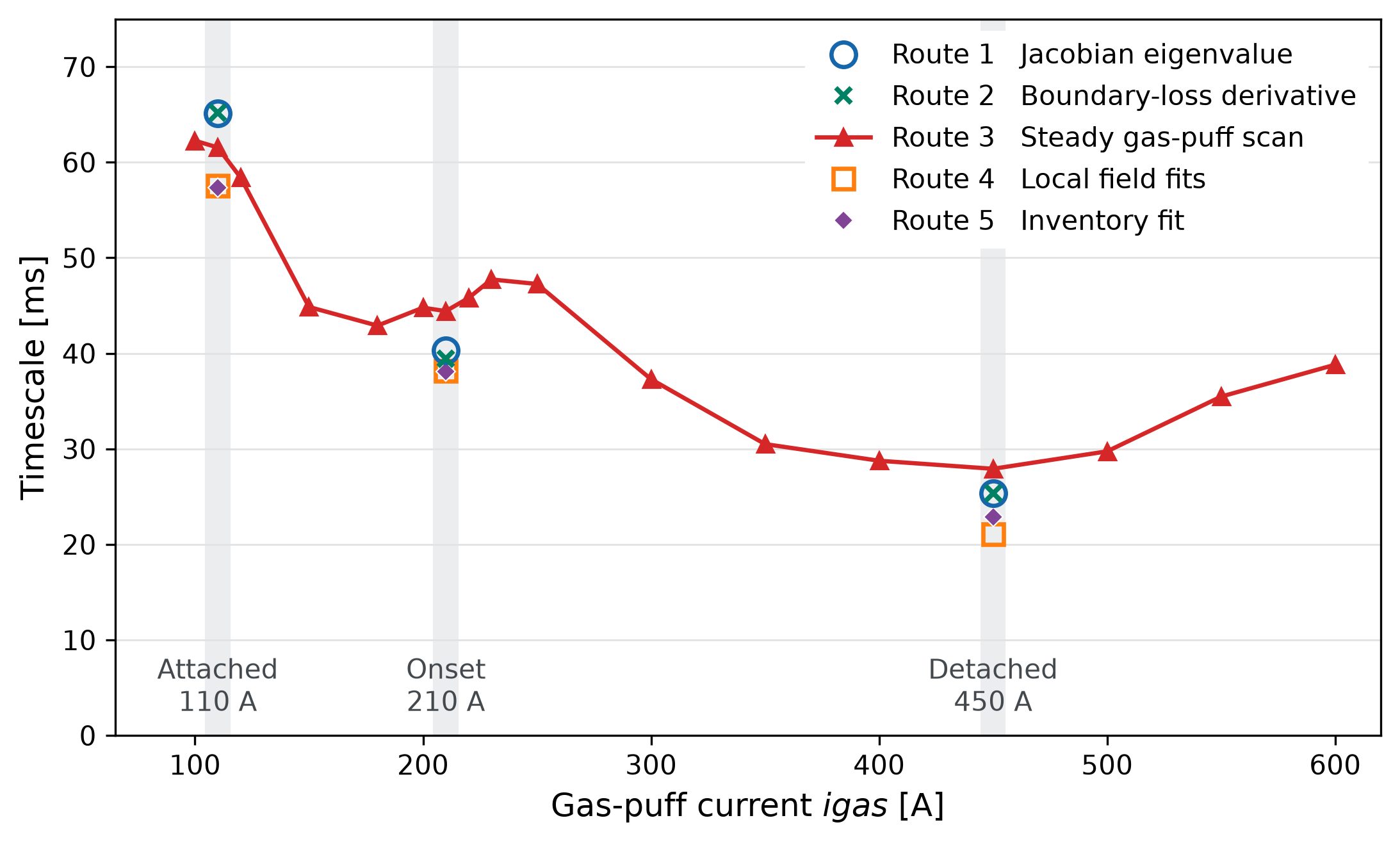}
 \caption{Timescale cross-check in the extended-physics, multi-charge-state-impurity configuration. The red triangles show the steady-state scan [route (3)]. At the three shaded operating points (110, 210 and 450~A), blue circles give the Jacobian timescale [route (1)] and green crosses the inverse boundary-loss slope along the same mode [route (2)]. Orange squares and purple diamonds show sinusoidal fits to the local fields [route (4)] and total deuterium inventory [route (5)], respectively.}
 \label{fig:kstar_timescale_placeholder}
\end{figure}

In attached, onset and detached order, the Jacobian timescales are 65.12, 40.29 and 25.35~ms. The inverse boundary-loss slopes give 65.16, 39.45 and 25.34~ms. Their agreement to within $2.2\%$ of the eigenvalue estimates supports the particle-balance interpretation of Eq.~\eqref{eq:loss_time} at all three states.

The scan slopes give 61.55, 44.42 and 27.92~ms. Relative to these values, the Jacobian timescale is $5.8\%$ higher in the attached state and $9.3\%$ and $9.2\%$ lower at onset and detachment, respectively. The scan measures the change in inventory between neighboring steady states, whereas route (2) probes an unforced displacement along the slow eigenvector. The present comparison cannot separate the effect of finite scan spacing from a difference between these directions.

\begin{figure}[tbp]
 \centering
 \includegraphics[width=326.4pt]{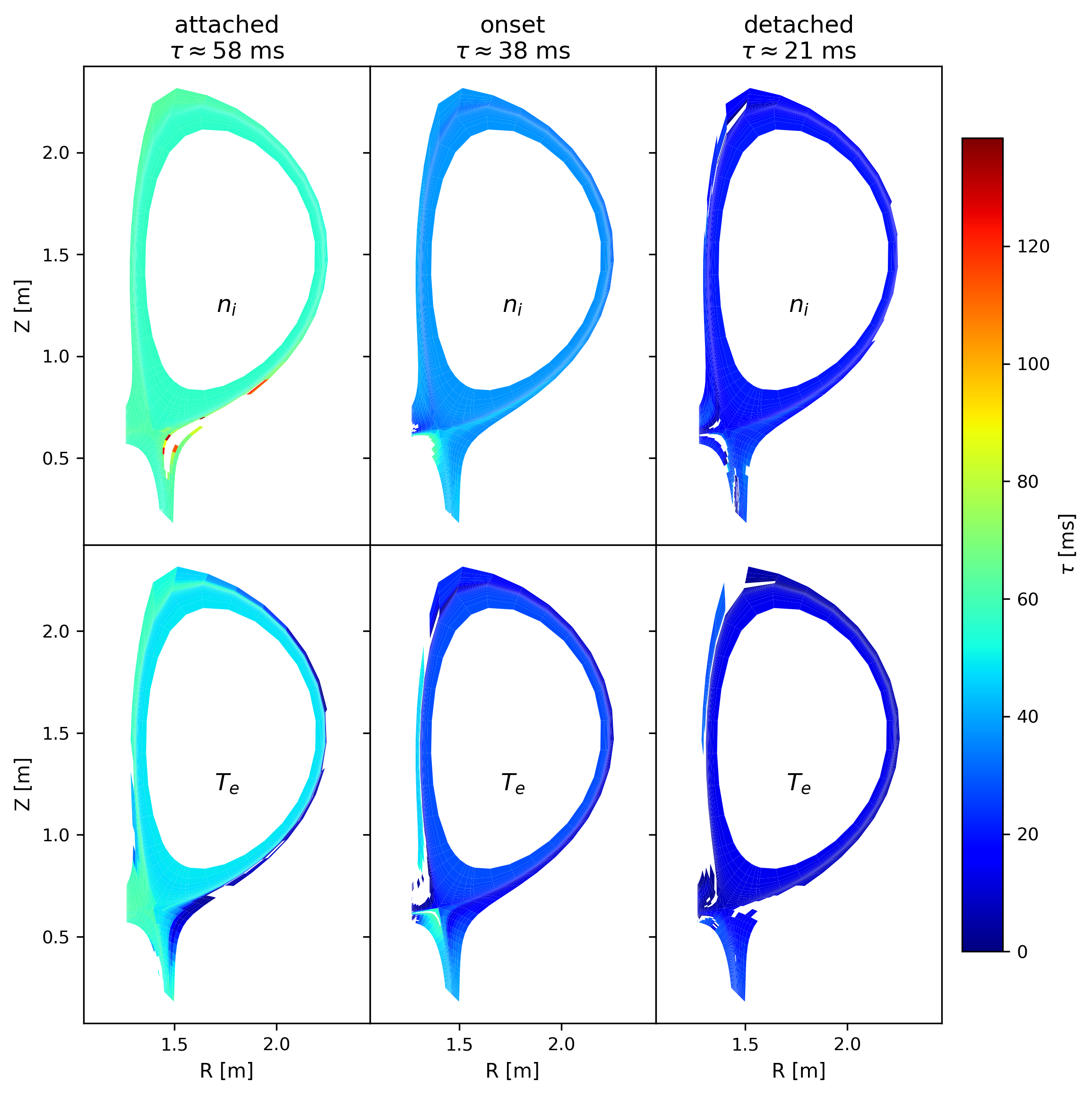}
 \caption{Bode-fitted local timescale at grid cells with accepted fits in the extended-physics configuration, for $n_i$ (top) and $T_e$ (bottom) across the attached, onset, and detached regimes (columns), on a single shared color scale. Annotated values are the gain-weighted, combined $n_i$/$T_e$ timescale for each regime (Fig.~\ref{fig:kstar_timescale_placeholder}, route (4)). White cells within the computational mesh indicate failed fits or fits that fall outside the accepted timescale range or exceed the magnitude or phase error limits (\ref{app:response_protocols}). A weak local response can make the timescale difficult to estimate reliably.}
 \label{fig:kstar_tau_map}
\end{figure}

For route (4) in the extended configuration, we pool the local $n_i$ and $T_e$ fits with $0<\tau<500$~ms over all physical cells and weight them by the absolute normalized gain. The resulting weighted means are 57.52, 38.16 and 21.08~ms, respectively (Figs.~\ref{fig:kstar_timescale_placeholder} and~\ref{fig:kstar_tau_map}). The inventory fits [route (5)] give 57.32, 38.11 and 22.87~ms. Both sets of fits lie approximately $6$--$25\%$ below the scan slope.

This coherence is not only a property of aggregate statistics but is visible directly in space. Figure~\ref{fig:kstar_tau_map} shows the Bode-fitted local timescale at grid cells with accepted fits for $n_i$ and $T_e$, across the same three regimes.

Although the local gains vary by orders of magnitude and change sign across the domain, the fitted \emph{timescale} is nearly uniform over most of the poloidal cross-section within each regime. The pooled means fall from 58~ms in the attached regime to 38~ms at onset and 21~ms in the detached regime. A small localized departure near the outer target in the attached $n_i$ panel passes the same fit-quality criteria applied elsewhere and is therefore retained, but it does not alter the overall spatial coherence. These maps provide the spatial counterpart of the all-cell, gain-weighted routes (4) and (6) in Sec.~\ref{sec:routes}, which reduce the cell-by-cell variation in the reference configuration to a single weighted statistic.

Accordingly, the present extended-physics comparison establishes the spatial coherence of the scalar timescale. Whether different actuators excite the same state direction in this configuration remains open.

\subsection{Recycling and pumping control of the dominant timescale}
\label{sec:recycling_control}

The relative contributions of the two loss channels in Eq.~\eqref{eq:loss_time} change with detachment. In our previous work~\cite{SlowManifoldLetter}, incomplete recycling accounted for $89.3\%$ of the restoring slope in the attached case, while pumping accounted for $93.6\%$ in the detached case.

We test this prediction by comparing three converged gas-puff scans, each performed with recycling and pump albedo held fixed at different values: (i) $\mathit{rec}=0.99$, $\mathit{alb}=0.995$; (ii) $\mathit{rec}=0.999$, $\mathit{alb}=0.995$; and (iii) $\mathit{rec}=0.999$, $\mathit{alb}=0.99$. Comparing scans (i) and (ii) isolates the effect of the fixed recycling level at constant albedo, whereas comparing scans (ii) and (iii) isolates the effect of the fixed pump albedo at constant recycling. Recycling and albedo are not perturbed within any individual scan; only the gas-puff rate is varied.

\begin{figure}[tbp]
 \centering
 \includegraphics[width=288pt]{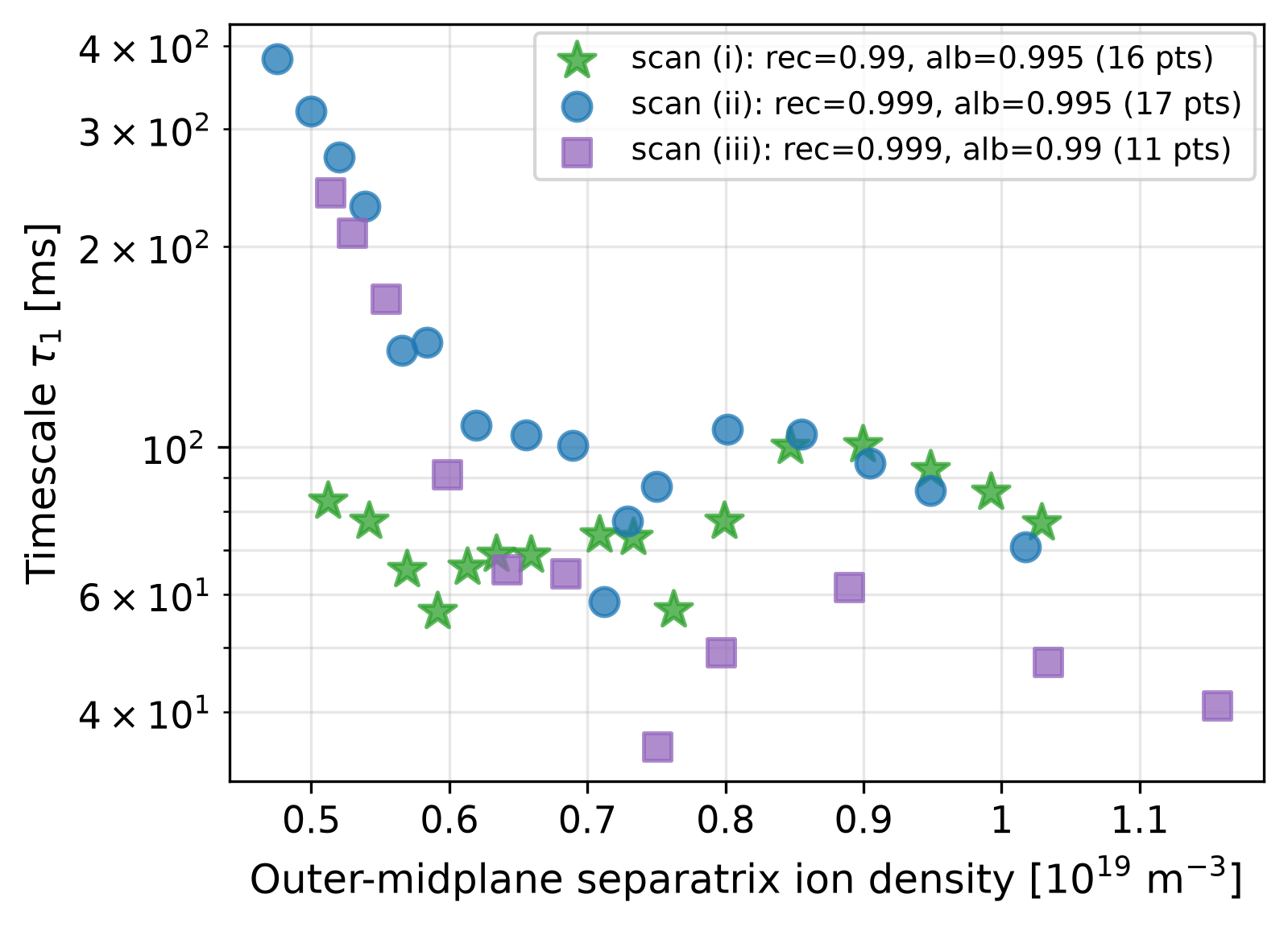}
 \caption{Eigenvalue timescale $\tau_1$ against outer-midplane separatrix ion density for the three $(\mathit{rec},\mathit{alb})$ gas-puff scans, each shown over its full converged range ($16$/$17$/$11$ points for scans (i)/(ii)/(iii)).}
 \label{fig:recycling_control_placeholder}
\end{figure}

When recycling is increased from $0.99$ to $0.999$ at fixed albedo [scans (i) and (ii)], the attached-branch timescale rises sharply from $82.83$ to $272.58$~ms ($+229\%$). The same change has little effect on the detached branch, where recycling no longer provides most of the restoring slope; accordingly, scans (i) and (ii) remain close in Fig.~\ref{fig:recycling_control_placeholder}. When the pump albedo is reduced from $0.995$ to $0.99$ at fixed recycling [scans (ii) and (iii)], the detached-branch timescale falls from $70.70$ to $49.17$~ms ($-30\%$). Stronger pumping increases the loss slope and shortens the relaxation time. Both trends agree with Eq.~\eqref{eq:loss_time}. Section~\ref{sec:process_scales} explains why the contributions to the restoring slope can differ from the corresponding shares of the steady particle loss.

\subsection{Actuator-independence of the dominant timescale}
\label{sec:actuator_independence_time}

The seven routes above test agreement among identification \emph{methods} for a fixed actuator. We now ask whether $\tau_1$ is also independent of the actuator used to excite the system. This property follows directly from the modal decomposition in Sec.~\ref{sec:framework}. Writing the dominant-mode step response in Eq.~\eqref{eq:step_response} as a state-space perturbation, with $\delta\mathbf U\simeq a_1\mathbf v_1$, gives
\begin{equation}
 \delta\mathbf U^{\rm step}(t)\simeq\mathbf v_1\,b_1\Delta\theta\,\tau_1\left(1-e^{-t/\tau_1}\right),\qquad b_1=\mathbf w_1^TB_\theta,
 \label{eq:actuator_step}
\end{equation}
All actuator-specific quantities---the perturbed channel, its coupling through $B_\theta$, and the step amplitude $\Delta\theta$---enter only through the prefactor $b_1\Delta\theta$. The decay rate $1/\tau_1=-\lambda_1$ is determined by $K$ and is independent of this prefactor; the same separation holds for the sinusoidal response in Eq.~\eqref{eq:sinusoidal_response}. Therefore, whenever the dominant mode controls the response, the measured decay time should be $\tau_1$ regardless of the actuator, although the response amplitude and sign may differ. We test this prediction on the attached branch of scan (ii) from Sec.~\ref{sec:recycling_control} ($\mathit{rec}=0.999$, $\mathit{alb}=0.995$, and eigenvalue $\tau_1=272.58$~ms). We independently perturb the gas-puff rate, pump albedo, and recycling coefficient and fit each sinusoidal response using the all-cell, gain-weighted procedure of route (4) in Sec.~\ref{sec:routes}.

\begin{figure}[tbp]
 \centering
 \includegraphics[width=288pt]{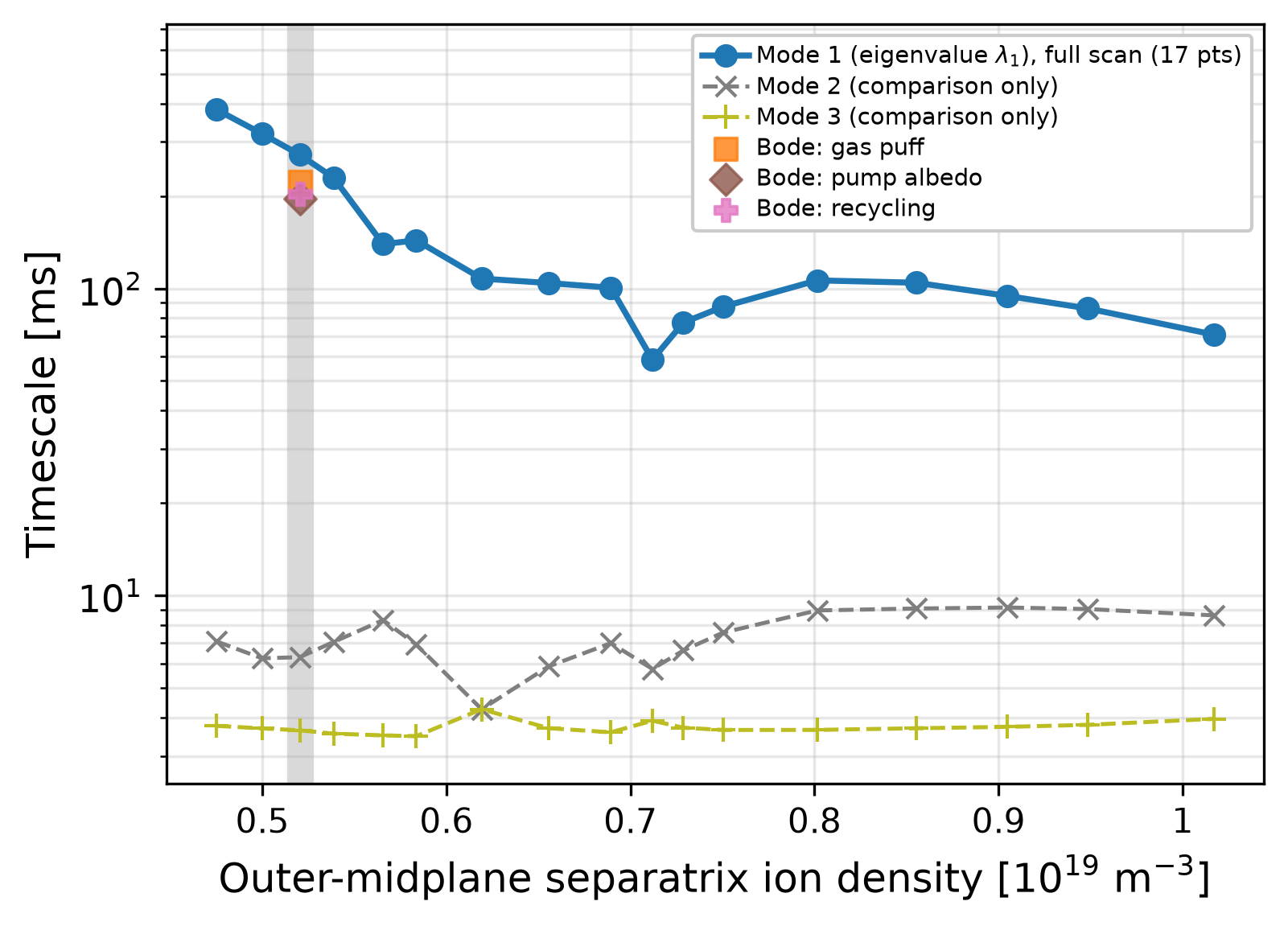}
 \caption{Bode-fit timescales for three independently perturbed actuators---gas-puff rate, pump albedo, and recycling coefficient---compared with the mode-1 eigenvalue curve at the parameters of scan (ii). The mode-2 and mode-3 eigenvalue timescales are shown for reference, as in Fig.~\ref{fig:seven_routes_placeholder}.}
 \label{fig:actuator_bode_placeholder}
\end{figure}

Figure~\ref{fig:actuator_bode_placeholder} compares the fitted times for the three particle-relevant actuators with the dominant eigenvalue timescale. The fitted values are $222.1$, $195.6$, and $203.1$~ms for gas puffing, pump albedo, and recycling, respectively. They agree with one another to within $13\%$, despite excitation through three distinct physical channels: a neutral-particle source imposed at a boundary surface, the albedo of the pumping surface, and the recycling coefficient of the plasma-facing surfaces. All three estimates are $19$--$28\%$ below the eigenvalue reference, consistent with the systematic low bias of the sinusoidal routes (4) and (5) in Sec.~\ref{sec:routes}.

These results support the interpretation of $\tau_1$ as a property of the steady state rather than of the probing actuator.

\section{Inventory-conditioned state direction: validation and nonlinear reconstruction}
\label{sec:reconstruction}

Section~\ref{sec:timescale} established that $\tau_1=-1/\lambda_1$ sets the characteristic timescale of $G_{N\theta}$, the factor in Eq.~\eqref{eq:factorization} that governs \emph{when} the inventory responds to a particle-relevant actuator. We now examine the second factor, the inventory-normalized tangent $\mathbf t_N$ in Eq.~\eqref{eq:tangent}, which determines \emph{where} a specified change in $N$ appears in the plasma state. The central prediction tested here is that, to leading order, the resulting state direction is independent of the actuator that changes $N$. Section~\ref{sec:fast_direction} explains how the fast processes select this direction.

We test this prediction from four complementary perspectives, progressing from local to global behavior and from linear to nonlinear dynamics. First, we compare empirical tangent estimates from four particle-relevant actuators at a single steady state (Sec.~\ref{sec:tangent_agreement}). Second, we test the same relationship along time-dependent nonlinear trajectories under sinusoidal forcing, without invoking the dominant-mode linearization (Sec.~\ref{sec:time_dependent_agreement}). Third, we extend the comparison over a substantially wider steady-state inventory range, where the nonlinear response departs from a fixed linear tangent (Sec.~\ref{sec:wide_range_scan}). Finally, by compensating the natural drift, we construct the nonlinear manifold directly rather than approximating it with an actuator scan (Sec.~\ref{sec:manifold_construction}).

\subsection{Cross-actuator validation of the state direction}
\label{sec:tangent_agreement}

Equation~\eqref{eq:factorization} predicts that particle-relevant actuators may drive the inventory differently through $G_{N\theta}$ while producing the same leading state-space direction $\mathbf t_N$. We test this prediction using independently converged scans of the gas-puff rate, recycling coefficient, pump albedo, and core-interface particle flux. The core-interface flux adds a second particle-source channel to the three actuators considered in Sec.~\ref{sec:actuator_independence_time}.

The factorization in Eq.~\eqref{eq:factorization} follows from the dominant-mode approximation $\delta\mathbf U\simeq a_1\mathbf v_1$. To account for deviations from this approximation, we write the steady response more generally as
\begin{equation}
 \frac{\partial\mathbf U}{\partial\theta}=\mathbf t_N\,\frac{\partial N}{\partial\theta}+\boldsymbol\delta_\theta^\perp,
 \label{eq:tangent_residual}
\end{equation}
where $\boldsymbol\delta_\theta^\perp$ is a small, actuator-specific residual carried by the faster modes $k\ge2$. Normalizing by the corresponding inventory response defines an empirical tangent for each actuator,
\begin{equation}
 \mathbf t_N^{(\theta)}\equiv\frac{\partial\mathbf U/\partial\theta}{\partial N/\partial\theta}
 =\mathbf t_N+\frac{\boldsymbol\delta_\theta^\perp}{\partial N/\partial\theta}
 \simeq\mathbf t_N.
 \label{eq:empirical_tangent}
\end{equation}
If the inventory coordinate captures the leading response, independently measured tangents should therefore be nearly identical, even though the actuators couple differently to subdominant modes through $B_\theta$. Differences among the $\mathbf t_N^{(\theta)}$ directly quantify the residual transverse response.

\begin{figure}[tbp]
 \centering
 \includegraphics[width=384pt]{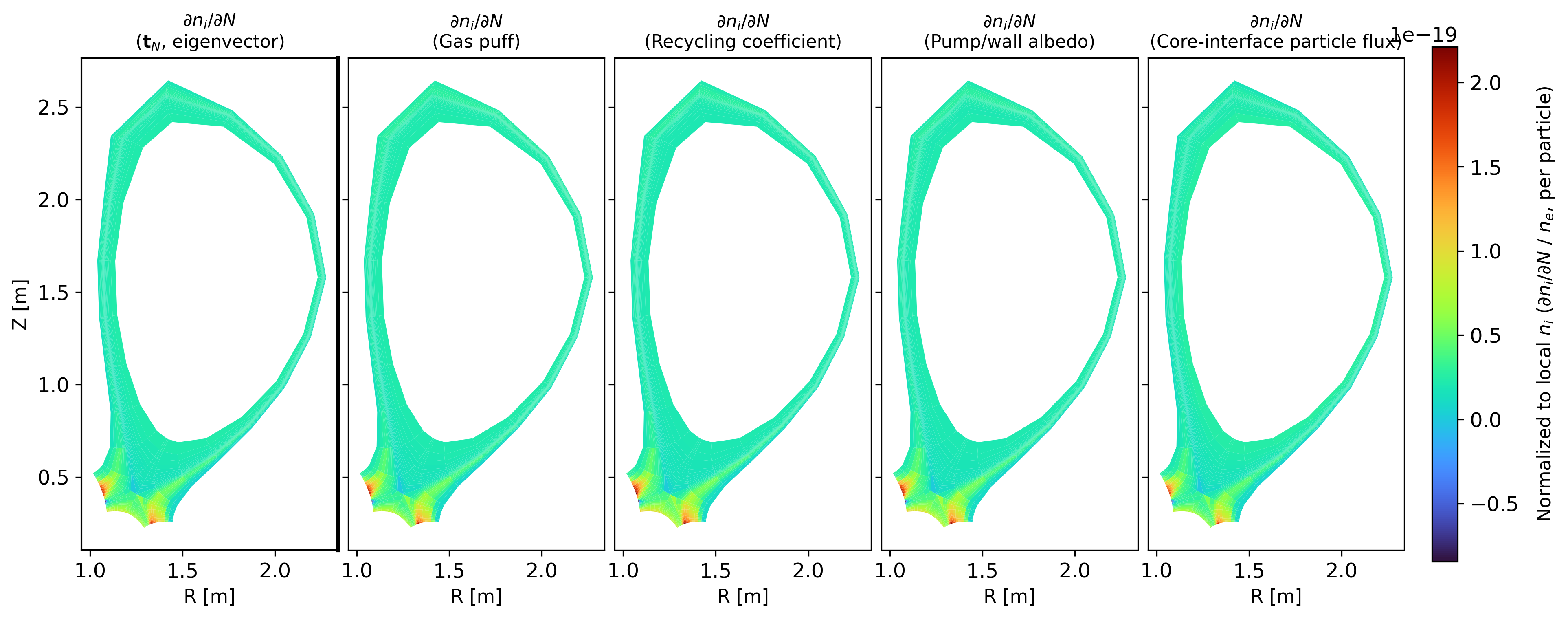}
 \caption{Inventory-normalized ion-density response at the attached reference steady state. The leftmost panel shows the theoretical tangent $\mathbf t_N=\mathbf v_1/(\mathbf q^T\mathbf v_1)$ computed from the dominant Jacobian eigenvector; the remaining panels show the empirical tangents obtained independently from gas puffing, recycling, pump or wall albedo, and core-interface particle flux. All panels display $(1/n_i)\partial n_i/\partial N$ on a common color scale.}
 \label{fig:ni_response_map}
\end{figure}

Figure~\ref{fig:ni_response_map} provides a spatial comparison. The first panel shows the ion-density component of the theoretical tangent $\mathbf t_N$, computed independently from the dominant Jacobian eigenvector using Eq.~\eqref{eq:tangent}; the remaining four panels show the empirical $\partial n_i/\partial N$ obtained from the actuator sensitivities. All five maps are nearly indistinguishable and exhibit the same localized structure near the divertor leg. Thus, despite acting through different physical channels, the four actuators recover essentially the same inventory-normalized spatial response as the independently computed eigenvector.

\begin{figure}[tbp]
 \centering
 \includegraphics[width=384pt]{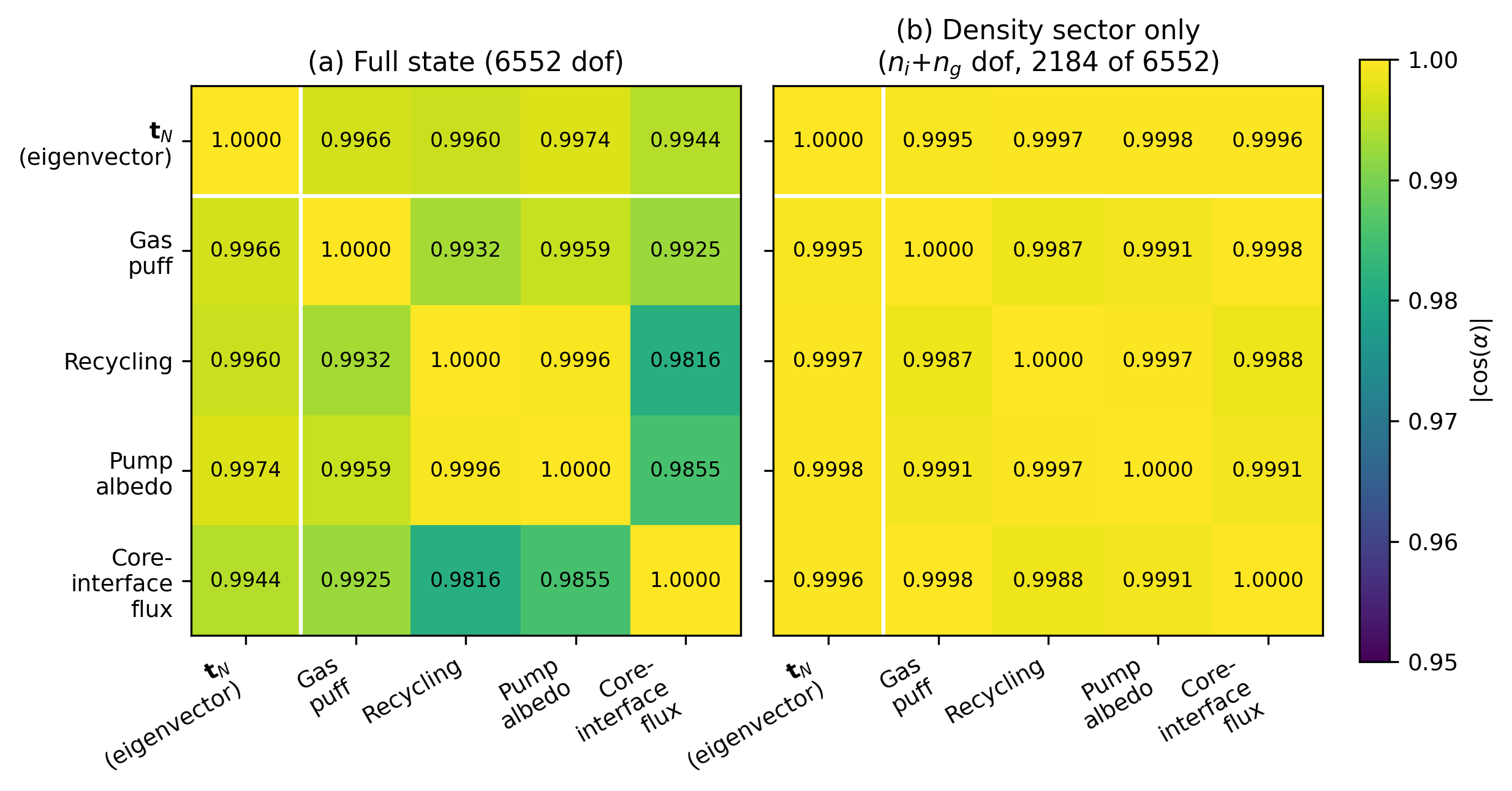}
 \caption{Pairwise cosine alignment among the theoretical eigenvector tangent $\mathbf t_N$ and the four empirical actuator tangents $\mathbf t_N^{(\theta)}$ at the attached reference steady state. The first row and column correspond to $\mathbf t_N$; the remaining entries compare tangents inferred from gas puffing, recycling, pump albedo, and core-interface particle flux. Results are shown for the full $6552$-dimensional state (left) and for the $2184$ ion- and neutral-density degrees of freedom (right).}
 \label{fig:dudn_alignment}
\end{figure}

We quantify this agreement using two complementary full-state metrics, detailed in~\ref{app:state_metric}. For the nonlinear steady-state scans, physical density, velocity, temperature, and potential fields are nondimensionalized and volume weighted before comparison. In this physical feature space, a pooled local principal-component analysis near the common steady state gives $\sigma_2/\sigma_1\simeq0.093$, and the leading principal direction has a cosine similarity of $0.999991$ with the four-actuator consensus tangent. Over the wider common inventory interval, the median actuator-to-consensus cosine similarity remains between $0.986$ and $0.996$, while the independently computed eigenvector tangent in Eq.~\eqref{eq:tangent}, expressed in the same feature space, has a cosine similarity of $0.9971$ with the empirical consensus tangent. Figure~\ref{fig:dudn_alignment} provides a separate local comparison using the scaled state variables employed internally by UEDGE's nonlinear solver. In this representation, each field is normalized by its solver scaling before the Jacobian eigenvectors and steady-state sensitivities are compared. The first row and column correspond to $\mathbf t_N$ and therefore compare the theoretical eigenvector tangent directly with each empirical actuator tangent. The four empirical actuator tangents form $\binom{4}{2}=6$ distinct actuator--actuator pairs. For every one of these six pairwise comparisons, the cosine similarity exceeds $0.98$ in the complete $6552$-component solver state and $0.998$ in its particle-density sector. In addition, each of the four actuator tangents agrees with the independently computed $\mathbf t_N$ to a cosine similarity of at least $0.994$.

Individual observables show the same agreement. When plotted against $N$, the ion density and electron temperature at the outer midplane, X-point, outer strike point, and core interface follow approximately common curves. Derived quantities constructed from these fields inherit the same inventory parameterization, provided their dependence on $N$ remains single-valued over the interval considered. Most of the residual cross-actuator variation occurs in the neutral density, while temperature differences become more important at high inventory. Thus, the inventory parameterization captures the leading response shared across the particle-relevant actuators, while the residual variations quantify the transverse corrections that become more important farther from the reference steady state.

\subsection{Time-dependent validation of the state direction}
\label{sec:time_dependent_agreement}

The comparisons above use local, static sensitivities to test the tangent direction $\mathbf t_N$. We next ask whether the same relationship holds along time-dependent nonlinear trajectories, without invoking a linearization. Each of the four particle-relevant actuators is perturbed sinusoidally at $1$~Hz about a second steady state of the reference configuration ($\mathit{igas}=55\,\mathrm{A}$, $\mathit{rec}=0.999$, and $\mathit{alb}=0.995$), the same base point used in Sec.~\ref{sec:actuator_independence_time}. We then compare the local $\delta n_i(t)$ and $\delta T_e(t)$ with $\delta N(t)$ at the same four probe locations.

\begin{figure}[tbp]
 \centering
 \includegraphics[width=384pt]{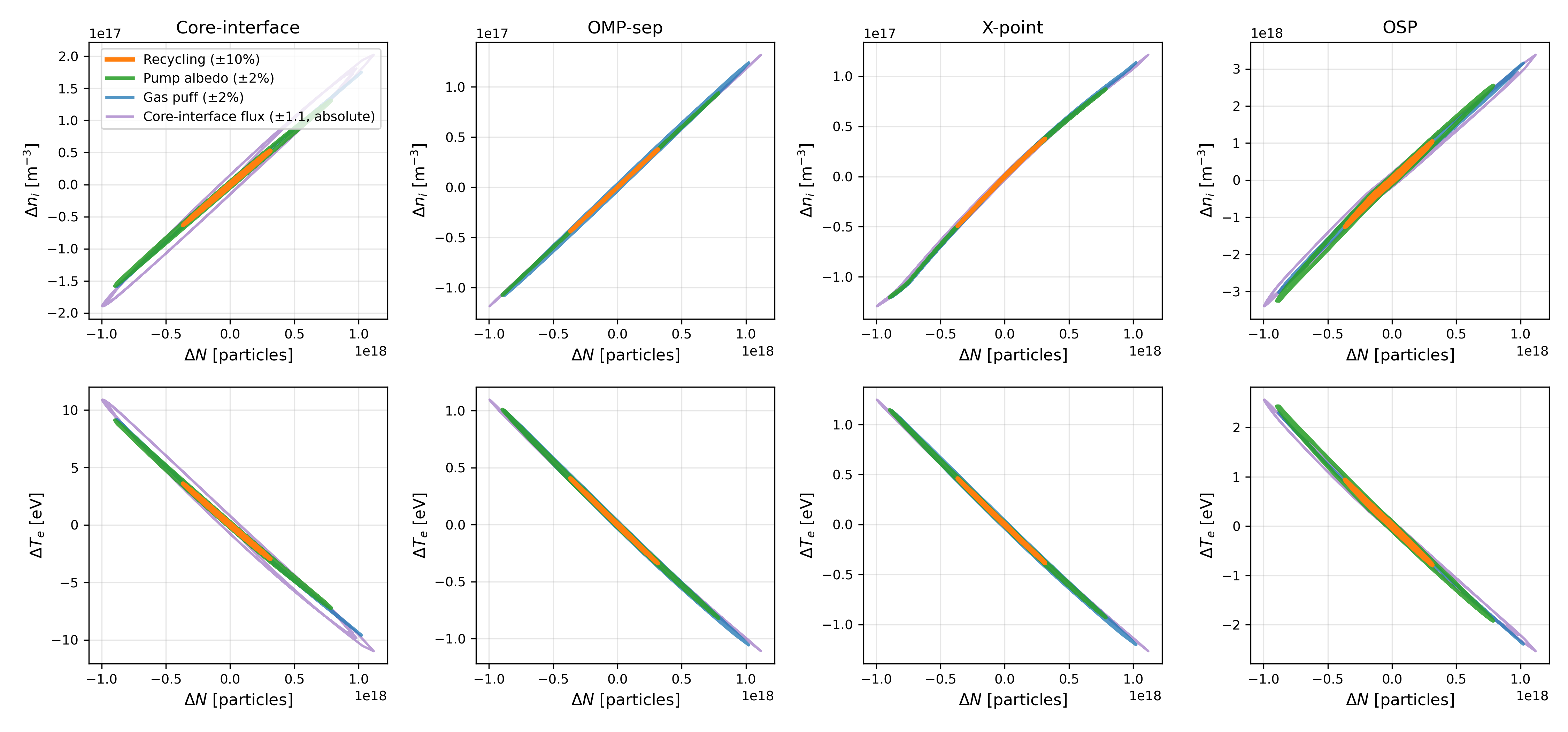}
 \caption{Time-dependent trajectories under $1$~Hz sinusoidal forcing of each of the four particle-relevant actuators, shown as $\delta n_i$ (top) and $\delta T_e$ (bottom) against $\delta N$ at four probe locations (columns), at a reference-configuration steady state ($\mathit{igas}=55\,\mathrm{A}$, $\mathit{rec}=0.999$, $\mathit{alb}=0.995$).}
 \label{fig:sinusoidal_trajectory}
\end{figure}

Figure~\ref{fig:sinusoidal_trajectory} shows that all four actuators trace nearly indistinguishable trajectories in the $(\delta N,\delta n_i)$ and $(\delta N,\delta T_e)$ planes at every probe location, despite acting through distinct physical channels and having different absolute amplitudes. These trajectories are obtained from time-dependent UEDGE solutions rather than linear reconstructions. Their collapse therefore provides a direct nonlinear test of the inventory-organized state relation throughout the forcing cycle. At some locations, the core-interface-flux trajectory forms a modestly wider loop than the other three. This difference is consistent with its larger absolute perturbation exciting the small transverse residual $\boldsymbol\delta_\theta^\perp$ in Eq.~\eqref{eq:tangent_residual} more strongly.

\subsection{Nonlinear reconstruction over an extended inventory range}
\label{sec:wide_range_scan}

Sections~\ref{sec:tangent_agreement} and~\ref{sec:time_dependent_agreement} test the shared tangent $\mathbf t_N$ locally, either at a fixed steady state or under small-amplitude forcing about it. We now consider independently converged, single-actuator steady-state scans over a substantially wider range of $N$. In each scan, the other three actuators are held at the common reference values $\mathit{igas}=95\,\mathrm{A}$, $\mathit{rec}=0.99$, $\mathit{alb}=0.995$, and zero core-interface flux.

\begin{figure}[tbp]
 \centering
 \includegraphics[width=384pt]{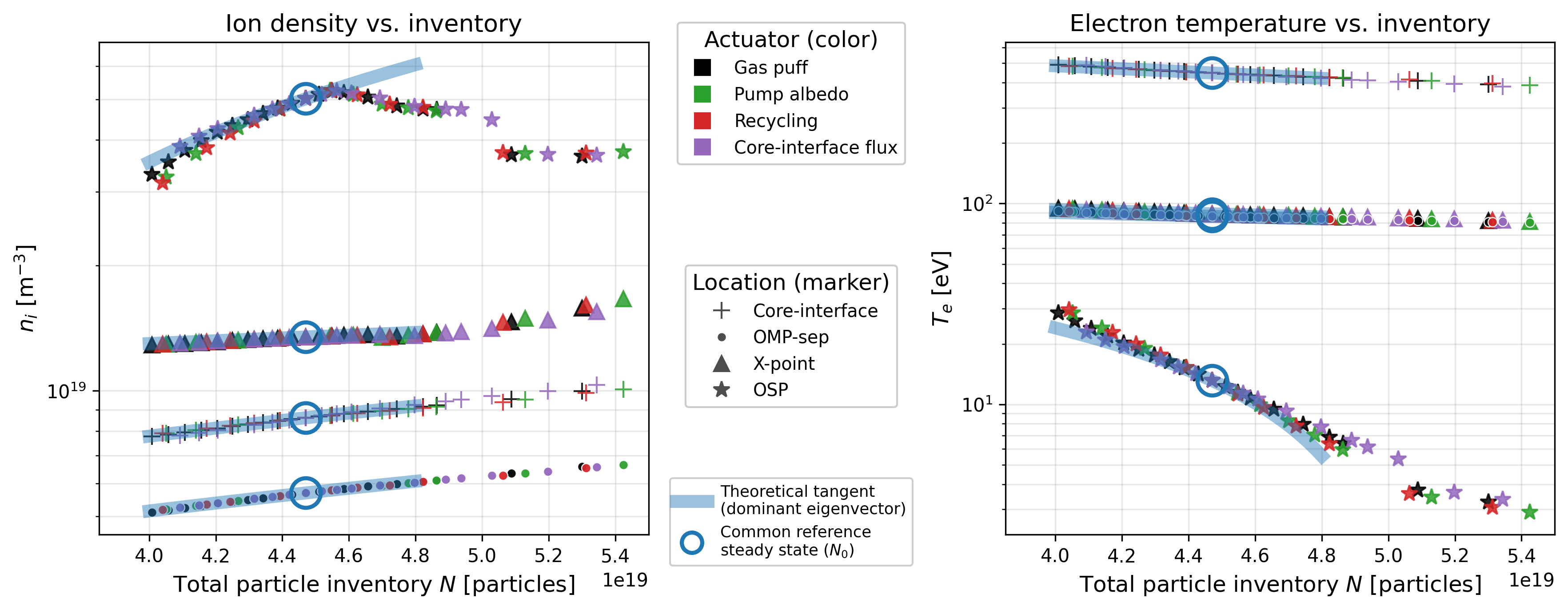}
 \caption{Ion density (left) and electron temperature (right) at four probe locations against total particle inventory $N$, for independently converged steady-state scans in each of the four particle-relevant actuators over an extended range, with the dominant-eigenvector tangent (blue) overlaid at the common reference steady state (ring marker).}
 \label{fig:steadystate_scan_wide}
\end{figure}

Figure~\ref{fig:steadystate_scan_wide} plots $n_i$ and $T_e$ against $N$ at the four probe locations for all four actuator scans. The curves remain closely aligned over the full range at every location, well beyond the local neighborhoods examined in Secs.~\ref{sec:tangent_agreement} and~\ref{sec:time_dependent_agreement}. This agreement is consistent with the median actuator-to-consensus cosine similarities of $0.986$--$0.996$ reported in Sec.~\ref{sec:tangent_agreement} for the same interval. The dominant-eigenvector tangent from Eq.~\eqref{eq:tangent}, evaluated once at the common reference steady state and then held fixed, is overlaid at each location. It agrees closely near the reference point but departs from the data farther away. The discrepancy is most apparent at the outer strike point, where $n_i$ develops a local maximum while $T_e$ continues to decrease. This departure is the nonlinear curvature anticipated in Sec.~\ref{sec:framework}: the fixed tangent is a local approximation to the nonlinear manifold $\mathbf F(N;\mathbf p)$ in Eq.~\eqref{eq:nonlinear_map}. Section~\ref{sec:control_physics} discusses the consequences for inferring inventory from these signals.

\subsection{Fixed-parameter reconstruction of the nonlinear manifold}
\label{sec:manifold_construction}

Section~\ref{sec:nonlinear_manifold_framework} defines $\mathbf U=\mathbf F(N;\mathbf p)$ at fixed background controls $\mathbf p$. At those controls, only the inventory selected by global particle balance is a fixed point (a steady state satisfying $\mathbf R=0$); other points on the manifold drift with $\dot N=g$ and satisfy the invariance condition $\mathbf R-M\mathbf t g=0$. They therefore cannot be obtained directly with a steady-state solver that seeks $\mathbf R=0$.

A gas-puff scan nevertheless provides a practical proxy: changing the puff shifts the steady-state inventory predominantly along the manifold, although the control parameter is not strictly fixed~\cite{SlowManifoldLetter}. To test this proxy independently, we construct a fixed-parameter approximation through chained auxiliary fixed points. At each link, compensating sources derived from the local dominant tangent preserve the fast transverse relaxation during reconvergence; the sources are then removed and the unforced tangent is recomputed. Direct continuation and uncorrected tangent integration were unsuccessful. The construction, its verification, and these failed alternatives are detailed in~\ref{app:manifold_construction}.

\begin{figure}[tbp]
 \centering
 \includegraphics[width=384pt]{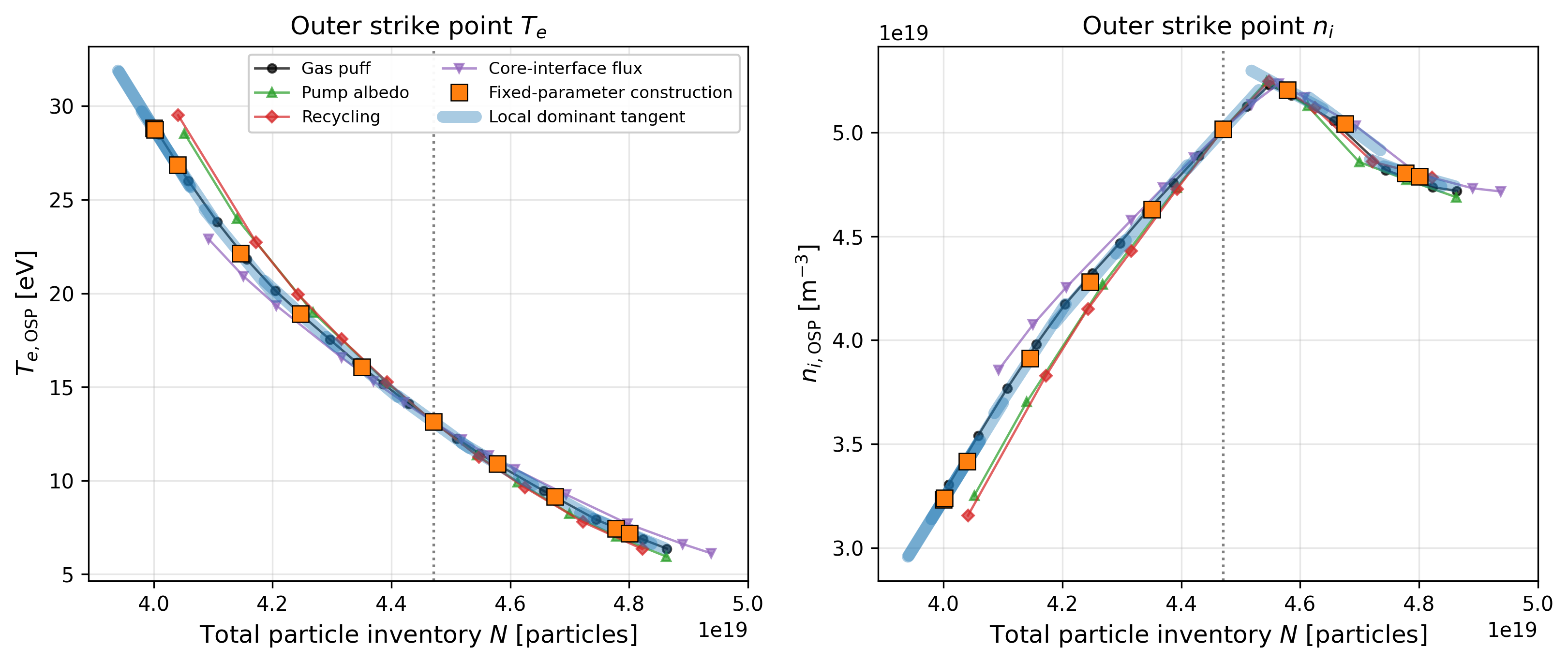}
 \caption{Outer-strike-point electron temperature (left) and ion density (right) against total particle inventory $N$. The fixed-parameter manifold approximation obtained by chained corrected-source solves (orange squares) is compared with independently converged scans in gas puff, pump albedo, recycling, and core-interface particle flux. Thick translucent blue segments show the local dominant-tangent direction evaluated at each constructed point; the vertical dotted line marks the common reference inventory $N_0$.}
 \label{fig:manifold_osp_comparison}
\end{figure}

Figure~\ref{fig:manifold_osp_comparison} compares the construction with four independently converged particle-relevant actuator scans. The constructed points remain within their narrow common family and reproduce the local maximum in $n_{i,\rm OSP}$ near $N\approx4.55\times10^{19}$, including the reversal of the local slope. We compare each nonreference constructed point with the shape-preserving piecewise cubic interpolant of each scan at the same $N$, without extrapolation. In gas-puff, pump-albedo, recycling and core-flux order, the overlap contains 8, 7, 7 and 7 points. The root-mean-square differences are respectively 0.043, 0.760, 0.857 and 0.574~eV for $T_{e,\rm OSP}$ and $(0.285,0.950,0.987,0.704)\times10^{18}~\mathrm{m}^{-3}$ for $n_{i,\rm OSP}$. Gas puffing gives the closest agreement in both projections. These differences include interpolation error and assess only the two plotted quantities. They do not establish full-state invariance.

The rotating tangent also shows why a linear reconstruction about one steady state is valid only locally. Finite-amplitude prediction instead requires an inventory-dependent tangent or interpolation along a validated representation of $\mathbf F(N;\mathbf p)$.

\section{Predictive applications}
\label{sec:applications}

Sections~\ref{sec:framework}--\ref{sec:reconstruction} separate the dominant response into a temporal pole, an actuator-dependent inventory gain, and an inventory-conditioned state direction. We now use this structure in two ways: to predict the time-dependent full state after an actuator change and to solve the inverse problem of choosing an actuator setting for a desired divertor state.

\subsection{Predicting actuator-driven full-state dynamics from steady-state information}
\label{sec:full_state_prediction}

A central application of the framework is to predict the actuator-driven evolution of the full plasma state without fitting a time-dependent simulation. Consider a converged steady state $\mathbf U_0=\mathbf U_{\rm ss}(\theta_0)$ and a subsequent actuator waveform $\theta_0+\delta\theta(t)$. Direct prediction would require advancing the nonlinear model for that waveform. The reduced description instead uses information evaluated at, or between, steady states to predict the transient response.

In addition to $\mathbf U_0$, the minimal inputs are (i) the dominant relaxation time $\tau_1$ and (ii) the steady full-state gain $S_{U\theta}=d\mathbf U_{\rm ss}/d\theta$. The framework resolves the latter into the inventory-conditioned direction $\mathbf t_N$ and one actuator-specific scalar gain $S_{N\theta}=dN_{\rm ss}/d\theta$. The relaxation time $\tau_1$ and direction $\mathbf t_N$ follow from the dominant eigenvalue and its right eigenvector in the steady-state Jacobian analysis, while the gain can be obtained from a steady-state sensitivity solve or neighboring converged states; Sec.~\ref{sec:timescale} also showed how $\tau_1$ can be estimated from steady-state particle balance. Thus, the predictor can be assembled entirely from quantities evaluated at steady states, with no transient trajectories used for calibration. The value of $\mathbf U_{\rm ss}(\theta_0)$ at one steady state is not sufficient by itself, because it does not supply the required actuator derivative.

We restrict this construction to a particle-relevant actuator $\theta$ for which the dominant mode controls the leading response. Equation~\eqref{eq:factorization} then gives $\delta\mathbf U(s)\simeq\mathbf t_NG_{N\theta}(s)\delta\theta(s)$, which is a complete predictor if both $\mathbf t_N$ and the full scalar transfer function $G_{N\theta}$ are known. The biorthogonal eigenmode analysis of Eq.~\eqref{eq:biorthogonal} provides the normalized direction $\mathbf t_N$ and the pole $\lambda_1=-1/\tau_1$. It therefore determines the spatial structure and characteristic time of the response, but not the entire $G_{N\theta}$. In particular, Eq.~\eqref{eq:inventory_tf} shows that the numerator, or modal residue $r_{N\theta}$, contains the actuator coupling $\mathbf w_1^TB_\theta$, which is not specified by the unforced eigenmode alone. Equivalently, the pole fixes the frequency dependence of the one-pole response but not its actuator-dependent static amplitude. The missing information can be supplied by one scalar: the change in steady-state inventory per unit change in the actuator.

This scalar is defined by the family of steady states computed by UEDGE. Let $\mathbf U_{\rm ss}(\theta)$ denote the converged solution at fixed $\theta$, and let $N_{\rm ss}(\theta)=\mathbf q^T\mathbf U_{\rm ss}(\theta)$. When a constant actuator perturbation has fully relaxed, the zero-frequency inventory gain must equal the slope of this steady-state branch,
\begin{equation*}
 G_{N\theta}(0)=\frac{dN_{\rm ss}}{d\theta}\equiv S_{N\theta}.
\end{equation*}
Under the one-pole approximation, this fixes the entire scalar transfer function as $G_{N\theta}(s)\simeq S_{N\theta}/(1+s\tau_1)$. Thus, the steady-state slope supplies the actuator-dependent amplitude that is not contained in $\tau_1$ or $\mathbf t_N$.

The corresponding full-state steady gain factorizes as
\begin{equation}
 S_{U\theta}\equiv\frac{d\mathbf U_{\rm ss}}{d\theta}
 \simeq \mathbf t_N S_{N\theta},\qquad
 S_{N\theta}\equiv\frac{dN_{\rm ss}}{d\theta}.
 \label{eq:steady_gain_factorization}
\end{equation}
Equation~\eqref{eq:steady_gain_factorization} makes two equivalent implementations explicit. If the scalar inventory sensitivity $S_{N\theta}$ is available, $\mathbf t_NS_{N\theta}$ reconstructs the full-state steady gain. Alternatively, $S_{U\theta}$ can be supplied directly, in which case $S_{N\theta}=\mathbf q^TS_{U\theta}$ and the factorization states that its dominant component lies along $\mathbf t_N$.

We obtain this derivative by either of two steady-state routes. First, differentiating the steady-state condition $\mathbf R(\mathbf U_{\rm ss},\theta)=0$ gives
\begin{equation}
 J_{\rm full}S_{U\theta}=-\frac{\partial\mathbf R}{\partial\theta},
 \qquad J_{\rm full}\equiv\frac{\partial\mathbf R}{\partial\mathbf U},
 \label{eq:steady_sensitivity_solve}
\end{equation}
so one linear solve yields $S_{U\theta}$ and hence $S_{N\theta}=\mathbf q^TS_{U\theta}$. We use this capability here only as a source of the steady gain; its implementation and the broader steady and dynamic sensitivity formulation will be reported separately. Second, two converged steady states provide the finite-difference estimate
\begin{equation}
 S_{U\theta}\simeq
 \frac{\mathbf U_{\rm ss}(\theta_1)-\mathbf U_{\rm ss}(\theta_0)}{\theta_1-\theta_0},
 \qquad
 S_{N\theta}\simeq
 \frac{N_{\rm ss}(\theta_1)-N_{\rm ss}(\theta_0)}{\theta_1-\theta_0}.
 \label{eq:steady_secant_gain}
\end{equation}
For closely spaced steady states this is a local derivative. For a wider interval it should instead be interpreted as an effective secant gain; it can remain useful when the response follows a smooth one-dimensional manifold, but it averages the nonlinear variation of the tangent and gain over that interval.

Combining the steady-state gain with the dominant timescale gives the \emph{dominant-mode predictor}
\begin{equation}
 \tau_1\,\delta\dot{\mathbf U}+\delta\mathbf U
 \simeq S_{U\theta}\,\delta\theta(t)
 \simeq \mathbf t_N S_{N\theta}\,\delta\theta(t).
 \label{eq:practical_predictor}
\end{equation}
This equation converts a prescribed actuator waveform directly into a time-dependent prediction of the full state. It is one-coordinate in its state description, one-pole in time, and rank one in its leading input-to-state gain. Equivalently, $\delta\mathbf U(s)/\delta\theta(s)\simeq S_{U\theta}/(1+s\tau_1)$. The single time $\tau_1$ supplies the common temporal response, while the vector $S_{U\theta}$ predicts every state component and any derived linear observable. For $y=\mathbf c_y^T\mathbf U$, for example, $S_{y\theta}=\mathbf c_y^TS_{U\theta}$.

For a step $\delta\theta(t)=\Delta\theta H(t)$ applied to the reference steady state, Eq.~\eqref{eq:practical_predictor} becomes
\begin{equation}
 \delta\mathbf U(t)\simeq
 S_{U\theta}\Delta\theta\left(1-e^{-t/\tau_1}\right).
 \label{eq:practical_step_prediction}
\end{equation}

We test these steady-state-based predictions against independent time-dependent UEDGE simulations about the attached reference steady state. The actuator coordinate is the fractional gas-puff change, $\epsilon=(\theta_{\rm puff}-\theta_{\rm puff,0})/\theta_{\rm puff,0}$, and the eigenvalue at that steady state gives $\tau_1=82.9$~ms. No temporal response is fitted. Section~\ref{sec:sinusoidal_prediction_application} tests the differential steady gain across three frequencies, probing the frequency range of the one-pole approximation. Section~\ref{sec:step_prediction_application} compares differential and finite-difference gains for progressively larger steps, probing the finite-amplitude limit and the effect of manifold curvature.

\subsubsection{Sinusoidal actuation: frequency-range validation}
\label{sec:sinusoidal_prediction_application}

\begin{figure}[tbp]
 \centering
 \includegraphics[width=384pt]{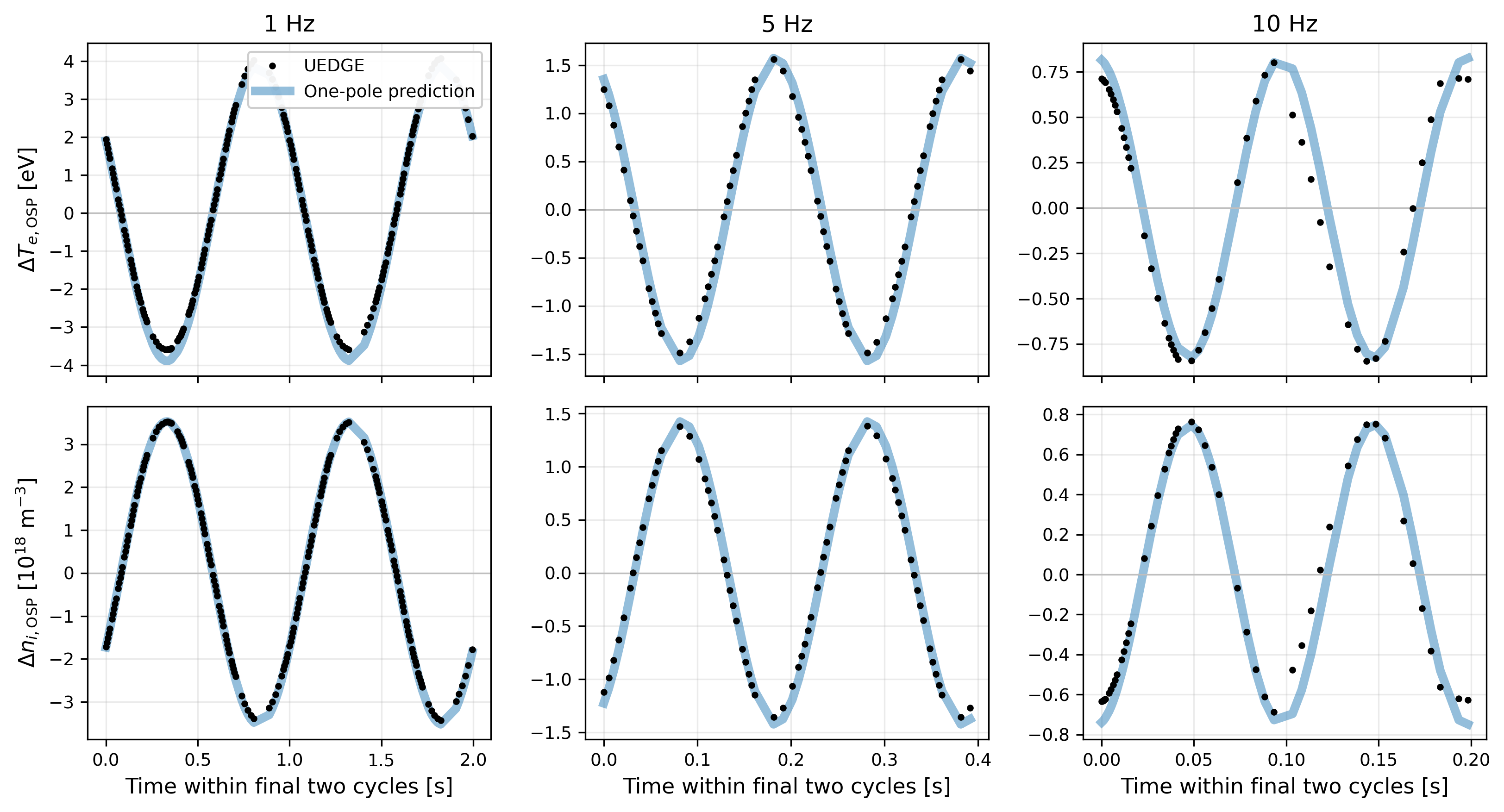}
 \caption{Validation of the dominant-mode predictor for a $\pm2\%$ sinusoidal modulation of the gas-puff rate at 1, 5, and 10~Hz. Rows show perturbations of the outer-strike-point electron temperature and ion density. Black points are nonlinear UEDGE simulations, and thick translucent blue curves are predictions using the differential steady gain and the single eigenvalue timescale $\tau_1=82.9$~ms. The final two cycles are shown at each frequency.}
 \label{fig:sinusoidal_prediction}
\end{figure}

We first use the differential steady sensitivity from Eq.~\eqref{eq:steady_sensitivity_solve} and impose $\epsilon(t)=0.02\sin(2\pi f t)$ at $f=1$, $5$, and $10$~Hz. Figure~\ref{fig:sinusoidal_prediction} compares two representative components of the resulting full-state prediction, $T_{e,\rm OSP}$ and $n_{i,\rm OSP}$, with the nonlinear UEDGE histories over the final two forcing cycles. A single steady gain and the independently computed $\tau_1$ capture the leading attenuation and phase lag across the three frequencies, with the clearest deviation appearing at 10~Hz. The normalized root-mean-square errors for $T_{e,\rm OSP}$ are $1.7\%$, $4.5\%$, and $7.8\%$ at 1, 5, and 10~Hz, respectively; the corresponding errors for $n_{i,\rm OSP}$ are $0.7\%$, $3.0\%$, and $6.4\%$. Here the root-mean-square error is normalized by the peak-to-peak UEDGE response over the displayed interval.

The frequency dependence of this discrepancy follows directly from the multimode transfer function in Eq.~\eqref{eq:modal_response}. Relative to its own steady contribution, mode $k$ is multiplied at frequency $\omega$ by $[1+i\omega\tau_k]^{-1}$. At 10~Hz, $\omega\tau_1\simeq5.2$, so the dominant mode is reduced to approximately $0.19$ of its steady amplitude and has a phase lag of about $79^\circ$. By comparison, the next mode has $\tau_2\simeq6.5$~ms (Fig.~\ref{fig:eigen_timescales_placeholder}), giving $\omega\tau_2\simeq0.41$, an amplitude factor of approximately $0.93$, and a phase lag of only $22^\circ$. These factors are normalized to the steady contribution of each mode and therefore do not imply that the second mode becomes larger than the first. The dominant mode remains the leading contribution at 10~Hz, but its margin of dominance is reduced: the faster-mode corrections are attenuated less strongly and consequently produce a more visible shift in the total amplitude and phase. Thus, higher frequency need not couple more strongly to the higher modes through the actuator; rather, it increases their \emph{relative} importance and makes the response less purely single-mode.

\subsubsection{Step actuation: finite-amplitude validation}
\label{sec:step_prediction_application}

\begin{figure}[tbp]
 \centering
 \includegraphics[width=384pt]{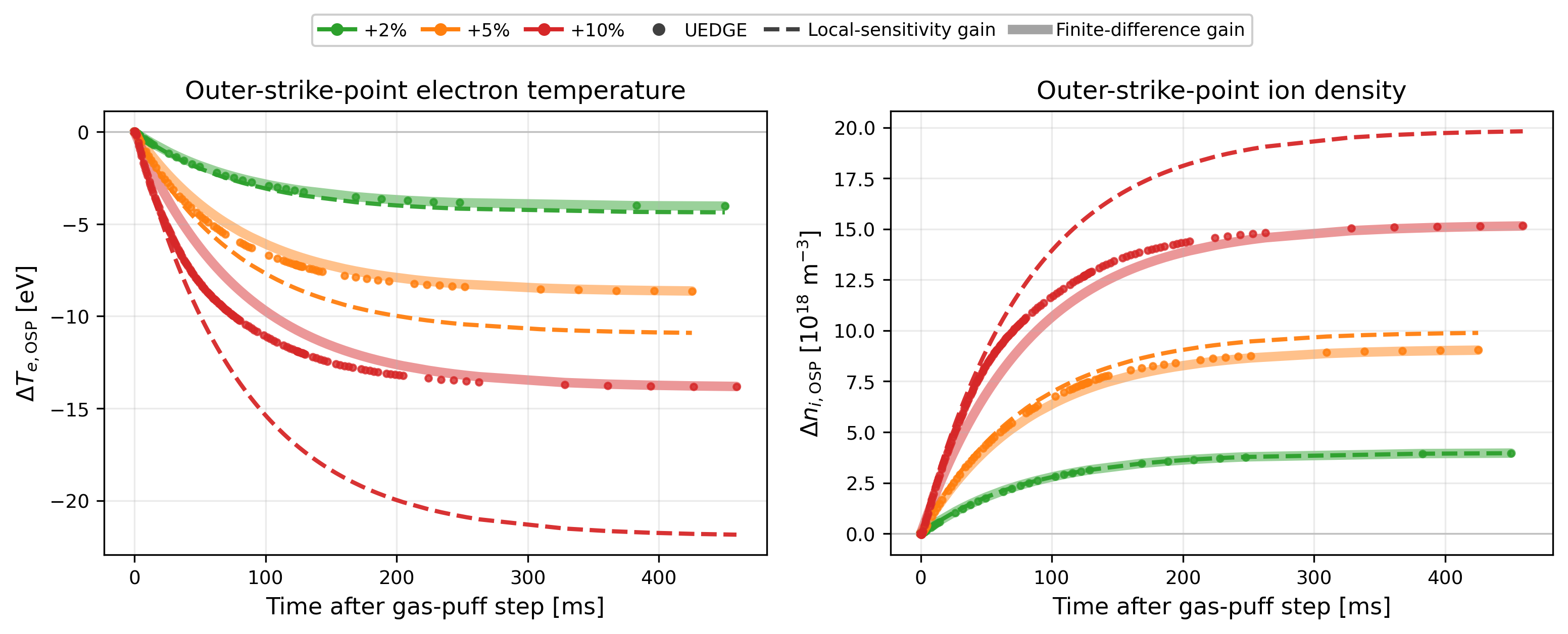}
 \caption{Validation of the dominant-mode predictor following $+2\%$, $+5\%$, and $+10\%$ gas-puff steps. Points are nonlinear UEDGE simulations. Dashed curves use the local differential sensitivity evaluated at the common reference steady state; thick translucent curves use the finite-difference gain between the initial and fully relaxed final steady states. All predictions use the same eigenvalue timescale $\tau_1=82.9$~ms. For the largest step, the local gain better represents the beginning of the response, whereas the secant gain captures the landing state and provides the better late-time prediction.}
 \label{fig:step_prediction}
\end{figure}

We next compare the two steady-gain constructions directly for gas-puff increases of $2\%$, $5\%$, and $10\%$. The dashed curves in Fig.~\ref{fig:step_prediction} use the same differential sensitivity at the common reference steady state for all three amplitudes. The thick translucent curves instead use Eq.~\eqref{eq:steady_secant_gain}, with $S_{U\epsilon}$ evaluated between the common initial steady state and the fully relaxed final steady state for each step. For Fig.~\ref{fig:step_prediction}, we estimate the endpoint change from the mean of the last five samples of each UEDGE trace minus the pre-step mean. Both predictions use the same $82.9$~ms timescale. The two gain estimates are nearly equivalent for the $2\%$ perturbation, but separate progressively as the interval grows.

This behavior has a direct geometric interpretation. Along the nonlinear steady-state branch, the finite state change is
\begin{equation*}
 \mathbf U_{\rm ss}(\epsilon_0+\Delta\epsilon)-\mathbf U_{\rm ss}(\epsilon_0)
 =\int_0^{\Delta\epsilon}S_{U\epsilon}(\epsilon_0+\xi)\,d\xi
 \equiv \overline S_{U\epsilon}\Delta\epsilon,
\end{equation*}
where $\overline S_{U\epsilon}$ is precisely the secant gain. At the beginning of the $10\%$ transient, the state remains close to the reference steady state, and the UEDGE response initially follows the local-sensitivity prediction more closely. As the displacement accumulates, however, the tangent and gain change along the curved branch. Extrapolating the initial derivative across the entire interval then overpredicts both the temperature decrease and the density increase. The secant averages the steady gain over the input interval. It can be less representative of the earliest part of the motion, but it captures the landing state and consequently gives the better late-time prediction. The first few milliseconds may additionally contain faster-mode transients, so the early agreement should be interpreted as consistency with the local geometry rather than as an exact consequence of the steady sensitivity alone.

For a smooth steady branch, the first term omitted by the local gain is $\tfrac12\mathbf U_{\rm ss}''(0)a^2$, where $a=\Delta\epsilon$ is the fractional puff step. Differentiating the steady residual twice gives
\[
 J_{\rm full}\mathbf U_{\rm ss}''(0)=-\mathbf g''(0),\qquad
 \mathbf g(h)=\mathbf R(\mathbf U_0+hS_{U\epsilon}(0),\theta_{\rm puff,0}(1+h)).
\]
This calculation reuses the Jacobian in Eq.~\eqref{eq:steady_sensitivity_solve} but also requires the residual curvature along the combined state and input direction. A centered second difference can amplify residual evaluation errors by a factor of order $h^{-2}$. A reliable curvature estimate therefore requires an accurate first-order tangent and a check of convergence with respect to $h$.

The secant provides a direct measure of the total contribution of the omitted terms to the endpoint displacement. For $T_{e,\rm OSP}$, the local gain overpredicts the temperature drop by 0.34, 2.28 and 8.07~eV for the $2\%$, $5\%$ and $10\%$ steps. Dividing the unrounded differences by $a^2$ gives 852, 914 and 807~eV, respectively, consistent with approximately quadratic growth over this range. This comparison includes all higher orders and does not isolate the local second derivative. The transient errors also include changes in the relaxation rate and excitation of faster modes.

Over the first six timescales after each step, the root-mean-square errors normalized by the final state change are $3.7\%$, $12.2\%$, and $26.1\%$ for the local-sensitivity prediction of $T_{e,\rm OSP}$, compared with $1.0\%$, $4.6\%$, and $9.4\%$ using the finite-difference gain. For $n_{i,\rm OSP}$, the corresponding errors are $0.9\%$, $3.7\%$, and $12.9\%$ for the local sensitivity and $0.9\%$, $2.4\%$, and $6.0\%$ for the finite difference. Thus, the differential sensitivity is appropriate in the local limit, while the finite-difference gain is more robust for a finite actuator change that traverses appreciable manifold curvature. With the endpoint amplitude supplied, the dynamic test is whether the independently computed $\tau_1$ predicts the approach to that endpoint. For still larger excursions, a gain-scheduled predictor could update the local gain, $\tau_1$, and $\mathbf t_N$ as $N$ evolves, thereby resolving their variation along the trajectory instead of using either one fixed local derivative or one end-to-end secant. Section~\ref{sec:surrogate_control} outlines how such a predictor could be assembled from a database of steady states and local Jacobians, with the nonlinear reconstruction $\mathbf F(N;\mathbf p)$ replacing the fixed linear direction where necessary.

\subsection{Accelerated steady-state construction and inverse targeting}
\label{sec:inverse_targeting}

The fast--slow organization established in Sec.~\ref{sec:nonlinear_manifold_framework} provides two practical tools for constructing UEDGE steady states. First, the global particle balance can be used to obtain a physically reasonable initial steady state without waiting for every trial choice of gas puff to converge fully. Second, once such a steady state is available, the dominant timescale and manifold direction can guide a shooting iteration toward a prescribed diagnostic observable, such as the outer-strike-point electron temperature.

\subsubsection{Particle-balance correction for steady-state initialization}
\label{sec:reasonable_equilibrium}

Initializing a two-dimensional edge-transport calculation is difficult when no nearby converged case or actuator scan is available. The controls must be chosen before the physically relevant inventory is known, and an uninformed gas-puff setting can lie far from a useful steady-state branch. The initial profile adjustment can also change the boundary losses substantially at nearly fixed inventory (Sec.~\ref{sec:fast_direction}).

Starting from a trial gas-puff setting $\theta_0$, we advance the model for a short interval $t_f$ long enough for the fast transient in the boundary fluxes to subside but short compared with the inventory relaxation time. At the resulting state $\mathbf U_f$, Eq.~\eqref{eq:balance} gives
\begin{equation}
 \dot N_f=\Gamma_{\rm puff}(\theta_0)+\Gamma_{\rm fixed}
 -\Gamma_{\rm loss}(\mathbf U_f,\theta_0),
 \label{eq:initial_particle_imbalance}
\end{equation}
where $\Gamma_{\rm fixed}$ collects particle sources not being adjusted, including the imposed core-interface flux. Rather than waiting for this slow inventory drift to run to completion, we choose a new gas-puff setting $\theta_1$ by balancing the puff source against the particle loss diagnosed at the end of the short trial:
\begin{equation}
 \Gamma_{\rm puff}(\theta_1)
 =\Gamma_{\rm loss}(\mathbf U_f,\theta_0)-\Gamma_{\rm fixed}.
 \label{eq:initial_gaspuff_balance}
\end{equation}
For a puff parameter proportional to the injected particle rate, Eq.~\eqref{eq:initial_gaspuff_balance} gives $\theta_1$ directly; otherwise the calibrated source map $\Gamma_{\rm puff}(\theta)$ can be inverted.

The simulation is continued from $\mathbf U_f$ using $\theta_1$. Because the fast transverse components have largely relaxed and the leading inventory drift has been cancelled, this continuation begins closer to a self-consistent steady state; the balance update can be repeated if the loss rate changes during the remaining adjustment. The procedure requires only global particle-source and loss diagnostics, not a Jacobian, sensitivity, or tabulated steady-state branch.

\begin{figure}[tbp]
 \centering
 \includegraphics[width=384pt]{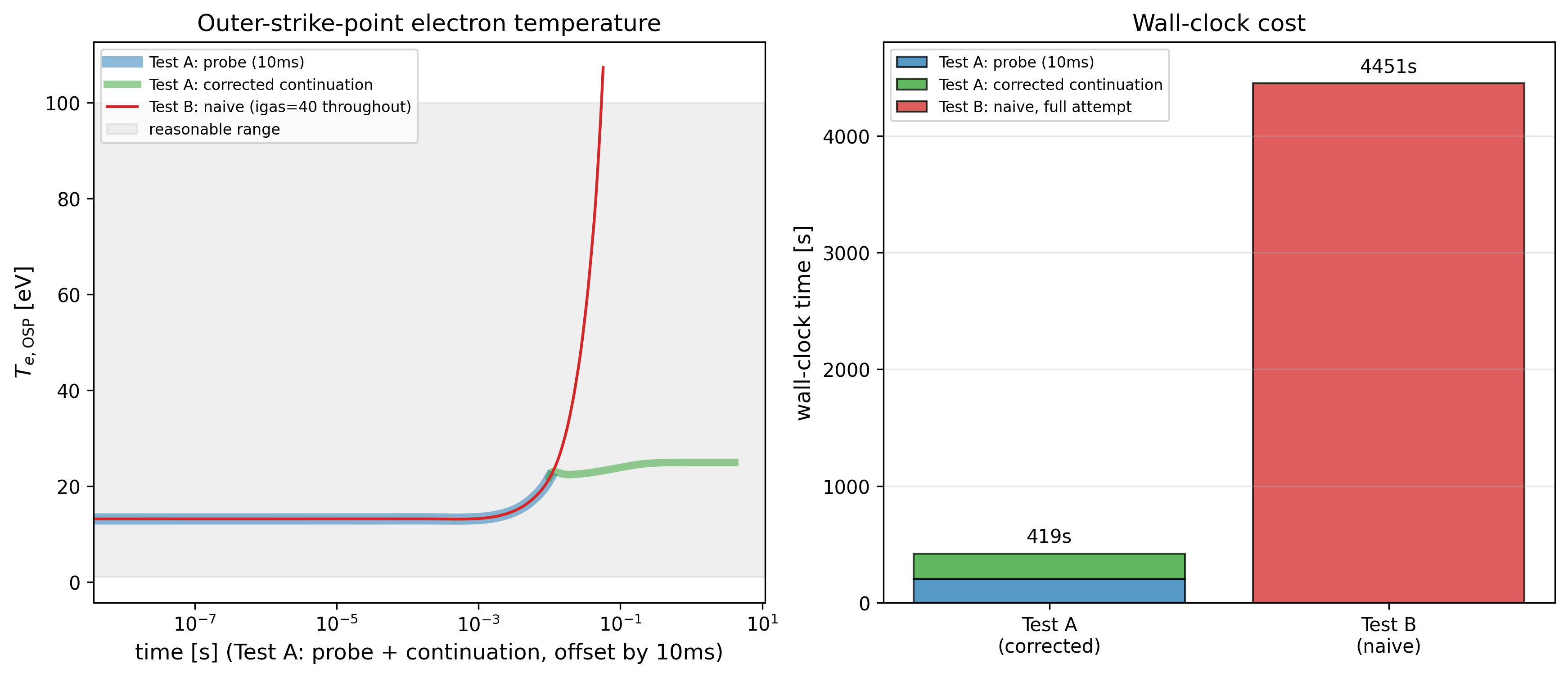}
 \caption{Cold-start test of the particle-balance correction. Both cases begin from the same restart and switch immediately to the uninformed setting $\mathit{igas}=40\,\mathrm{A}$. Left: outer-strike-point electron temperature on a logarithmic time axis. Test A uses a 10~ms probe (blue), updates the puff setting to $\mathit{igas}=86.47\,\mathrm{A}$ from the diagnosed particle-loss flux, and continues smoothly to steady state (green). The uncorrected test B (red) leaves the $1$--$100$~eV screening interval and becomes numerically stuck. The shaded interval is a practical bound adopted for this test, not a universal physical criterion. Right: wall-clock cost of the probe and corrected continuation compared with the uncorrected attempt.}
 \label{fig:cold_start}
\end{figure}

Figure~\ref{fig:cold_start} demonstrates the procedure using a deliberately uninformed gas-puff guess, $\mathit{igas}=40\,\mathrm{A}$, well outside the $80$--$115$~A interval used in the preceding scans. Both tests begin from the same baseline restart and immediately apply this guess. In test A, a 10~ms probe gives $T_{e,\rm OSP}=21.91$~eV and a diagnosed recycling-plus-pumping loss equivalent to $\mathit{igas}=86.47\,\mathrm{A}$. Continuing the same trajectory with this balanced source produces a smooth approach to a converged $T_{e,\rm OSP}=24.93$~eV in 419~s of wall-clock time. In test B, the uncorrected $\mathit{igas}=40\,\mathrm{A}$ case is instead advanced directly in an attempt to reach full convergence. It consumes 4451~s, reaches only $57$~ms of simulated time because the time step collapses to approximately $10^{-11}$~s, and becomes numerically frozen at $T_{e,\rm OSP}=107.37$~eV. Although UEDGE returns its nominal convergence flag for test B, the collapsed time step, frozen state, and violation of the screening range show that it is not a physically useful steady state. In this example, the 10~ms particle-balance probe therefore reduces the wall-clock cost by a factor of 10.6 while also avoiding a misleading numerical termination.

This single test does not guarantee that the balance correction will locate an acceptable steady state for every initialization, device, or set of physics assumptions.

\subsubsection{Slow-manifold-guided inverse targeting}
\label{sec:target_shooting}

Once a physically reasonable steady state has been obtained, the predictor can be used in reverse to find the gas-puff setting that produces a desired value $y_\ast$ of a diagnostic observable. We compare two approaches to this inverse problem.

\paragraph{Traditional fully converged search.}
The traditional method treats UEDGE as a black-box steady-state map $\theta\mapsto y_{\rm ss}$. Each trial gas-puff setting is advanced to full convergence, and two successive converged pairs $(\theta_k,y_{{\rm ss},k})$ define the secant update
\begin{equation}
 \theta_{k+1}=\theta_k+
 \frac{y_\ast-y_{{\rm ss},k}}
 {y_{{\rm ss},k}-y_{{\rm ss},k-1}}
 (\theta_k-\theta_{k-1}).
 \label{eq:shooting_control_update}
\end{equation}
This procedure uses no information about the direction or timescale of the intervening state evolution.

\paragraph{Manifold-informed short-trial search.}
The manifold-informed method uses the structure developed in Secs.~\ref{sec:framework}--\ref{sec:reconstruction}. Each trial is advanced long enough for the fast transverse processes to relax but remains short compared with $\tau_1$. The tangent $\mathbf t_N$ then moves the complete state toward the target along the inventory manifold, and particle balance selects a gas puff consistent with that state. Intermediate trials therefore need not reach steady state.

For a short trial at gas-puff setting $\theta_k$, let $y_{k,\rm end}$ and $\dot y_{k,\rm end}$ be the diagnostic observable and its time derivative at the end of the trial. Once the fast transient has decayed sufficiently, the dominant-mode predictor estimates the fully relaxed value as
\begin{equation}
 \widehat y_{\infty,k}=y_{k,\rm end}+\tau_{1,k}\dot y_{k,\rm end}.
 \label{eq:short_trial_extrapolation}
\end{equation}
Rather than updating only $\theta$, the manifold-informed method uses the state-space information in the short trial and moves the complete state toward the target along the local manifold tangent. For a locally linear diagnostic observable $y\simeq y_k+\mathbf c_y^T(\mathbf U-\mathbf U_k)$, the inferred inventory correction and injected state are
\begin{equation}
 \Delta N_k\simeq
 \frac{y_\ast-y_{k,\rm end}}{\mathbf c_y^T\mathbf t_{N,k}},
 \qquad
 \mathbf U_{k+1}^{\rm init}=\mathbf U_{k,\rm end}
 +\alpha_k\mathbf t_{N,k}\Delta N_k,\qquad 0<\alpha_k\leq1.
 \label{eq:shooting_state_injection}
\end{equation}
Here $\alpha_k=1$ gives full state injection, whereas $\alpha_k<1$ damps a large extrapolation when local linearity is uncertain. For a particle-source actuator, the control update can be obtained directly from physics rather than from the traditional steady-state secant in Eq.~\eqref{eq:shooting_control_update}. Evaluating the particle loss at the injected state gives
\begin{equation}
 \Gamma_{\rm puff}(\theta_{k+1})
 =\Gamma_{\rm loss}(\mathbf U_{k+1}^{\rm init})-\Gamma_{\rm fixed}.
 \label{eq:shooting_particle_balance}
\end{equation}
The next short trial starts from $\mathbf U_{k+1}^{\rm init}$ at this balanced actuator setting. Re-evaluating $\tau_1$ and $\mathbf t_N$ along the sequence provides a piecewise-local approximation to the curved manifold without requiring that manifold to be constructed in advance. Equation~\eqref{eq:short_trial_extrapolation} supplies the stopping estimate, Eq.~\eqref{eq:shooting_state_injection} advances the full state, and Eq.~\eqref{eq:shooting_particle_balance} selects the gas puff without requiring two preliminary control trials.

\paragraph{Comparison.}

\begin{figure}[!htbp]
 \centering
 \includegraphics[width=384pt]{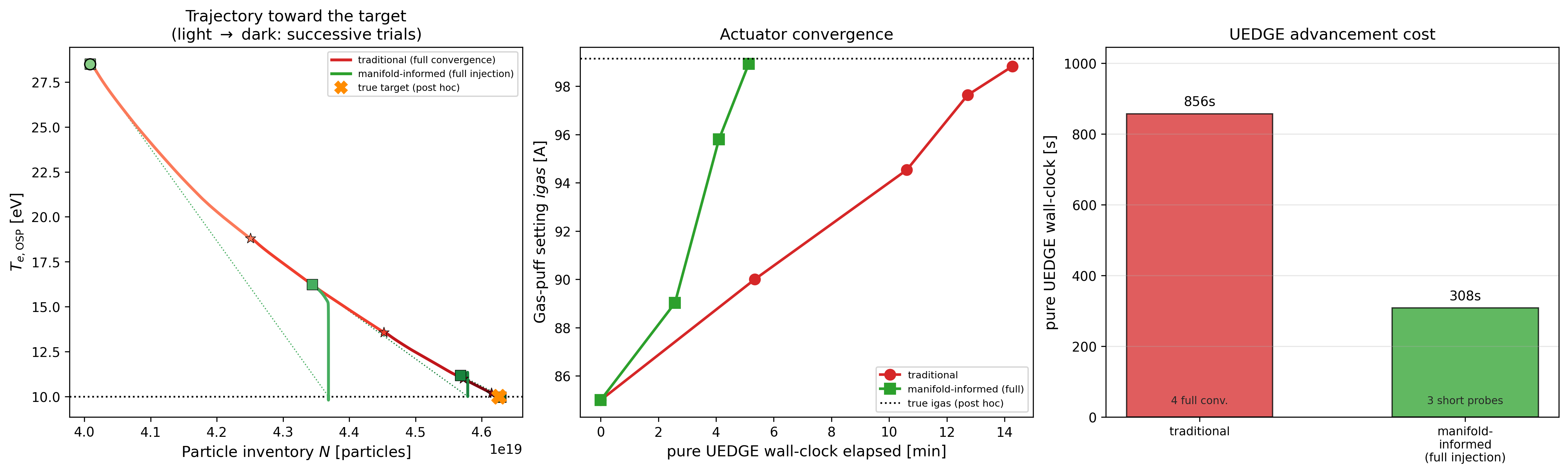}
 \caption{Traditional and slow-manifold-guided searches for $T_{e,\rm OSP}=10$~eV from the same converged $\mathit{igas}=85\,\mathrm{A}$ steady state. Left: paths in the $(N,T_{e,\rm OSP})$ plane; solid segments are UEDGE evolution and dotted segments are state-injection jumps. Center: gas-puff setting versus accumulated UEDGE advancement time; the dotted line is the post hoc target value from a converged gas-puff scan. Right: cumulative UEDGE advancement time and the required number of full convergences or 10~ms probes. The traditional secant method requires four fully converged trials, whereas the manifold-informed full-injection method uses three short probes and no full convergence during the search.}
 \label{fig:shooting}
\end{figure}

We test this strategy by targeting $T_{e,\rm OSP}=10$~eV from the same converged $\mathit{igas}=85\,\mathrm{A}$ steady state, for which $T_{e,\rm OSP}=28.49$~eV. Figure~\ref{fig:shooting} compares two searches using a common $5\%$ stopping tolerance. The traditional method advances every trial to genuine full convergence and then applies a secant update to the converged $(\mathit{igas},T_{e,\rm OSP})$ pairs. It requires four full-convergence legs and 856.5~s of UEDGE advancement, reaching $\mathit{igas}=98.83\,\mathrm{A}$ and a fully converged $T_{e,\rm OSP}=10.19$~eV. The manifold-informed method instead uses the particle-balance update in Eq.~\eqref{eq:shooting_particle_balance} and truncates every dynamic probe after 10~ms. Because the initial steady state is already converged, its first evaluation acts only as a priming step; no initial fast-relaxation probe is required.

With full injection ($\alpha_k=1$), the manifold-informed method reaches the stopping criterion after three short probes, at $\mathit{igas}=98.92\,\mathrm{A}$, using 307.8~s of UEDGE advancement---a factor of 2.78 below the traditional method. An adaptively damped variant reached the consistent value $\mathit{igas}=98.86\,\mathrm{A}$, but required seven probes and 599.2~s, nearly twice the full-injection cost, and is therefore omitted from Fig.~\ref{fig:shooting}.

The manifold-informed search is deliberately stopped after its final 10~ms probe rather than advanced to steady state. Its inferred gas-puff setting differs by less than $0.1$~A from the fully converged traditional result, confirming that both methods identify essentially the same target while the former avoids repeated long relaxations. Because the comparison covers only one diagnostic observable, one actuator, and one trajectory, it demonstrates feasibility rather than a general-purpose optimizer.

\FloatBarrier
\subsection{Further applications and future directions}
\label{sec:candidate_applications}

Beyond the demonstrations in Secs.~\ref{sec:full_state_prediction} and~\ref{sec:inverse_targeting}, the framework suggests four further applications requiring systematic validation.

\subsubsection{Cross-actuator prediction}

Because the state direction and dominant timescale are approximately actuator independent, information identified using one particle actuator can be transferred to another. For a small step in a new actuator $\theta_j$, only its scalar inventory gain is additionally required:
\begin{equation}
 \Delta\mathbf U_j(t)\simeq
 \mathbf t_N S_{N\theta_j}\Delta\theta_j
 \left(1-e^{-t/\tau_1}\right),\qquad
 S_{N\theta_j}\equiv
 \left.\frac{dN_{\rm ss}}{d\theta_j}\right|_{\theta_{j,0}}.
 \label{eq:cross_actuator_step_prediction}
\end{equation}
The new gain follows from a steady-state sensitivity or two nearby steady states. Validation would compare the resulting prediction with independent step simulations for an actuator not used to identify $\mathbf t_N$ and $\tau_1$.

\subsubsection{Diagnostic inference and consistency}

If a diagnostic observable $y_r$ has a calibrated dependence on inventory,
\begin{equation}
 h_r(N;\mathbf p)=y_r[\mathbf F(N;\mathbf p)],\qquad
 \widehat N_r=h_r^{-1}(y_r^{\rm meas}),\qquad
 \widehat y_s=h_s(\widehat N_r;\mathbf p),
 \label{eq:virtual_diagnostic}
\end{equation}
where $h_r$ maps inventory to diagnostic observable $r$. If this map is invertible and sufficiently sensitive, one measured signal can estimate $N$ and predict another, unmeasured quantity. Agreement among estimates from several diagnostic observables tests consistency with the calibrated manifold, whereas disagreement can indicate noise, sensor failure, transverse dynamics, or changed background parameters. A joint common-pole fit to modulated experimental signals would provide a related test of the predicted temporal coherence.

\subsubsection{Acceleration of UEDGE calculations}

The same manifold geometry suggests two distinct accelerators, one for continuation between steady states and one for time-dependent integration:
\begin{equation}
 \begin{aligned}
 \mathbf U_{{\rm ss},k+1}^{\rm init}
 &\simeq \mathbf U_{{\rm ss},k}
 +\mathbf t_N S_{N\theta,k}\Delta\theta,
 &&\text{steady-state continuation},\\
 \mathbf U_{n+1}^{\rm pred}
 &\simeq \mathbf U_n
 +\mathbf t_N(N_n)g(N_n,\theta_n)\Delta t,
 &&\text{time-step prediction}.
 \end{aligned}
 \label{eq:equilibrium_acceleration}
\end{equation}
The first update initializes a neighboring steady-state solve using the actuator-induced inventory change; the second initializes the next implicit time step using the particle-balance rate $g$. In both cases, the full UEDGE residual corrects the predicted state, retaining the nonlinear and transverse dynamics. These initial guesses leave the governing equations unchanged and require positivity bounds and checks of proximity to the calibrated manifold.

\subsubsection{Surrogate modeling and control}
\label{sec:surrogate_control}

Reference~\cite{Csala2026} used an autoregressive transformer trained on time-dependent SOLPS-ITER simulations to predict complete two-dimensional density, temperature, and radiation fields, achieving rapid inference but requiring expensive training trajectories and showing degraded predictions in an untrained physical regime. Reference~\cite{Lore2023} used SINDy to learn a low-dimensional gas-puff response model and demonstrate model-predictive control, with a state comprising the outboard-midplane separatrix density and outer-divertor electron temperature. Both approaches depend on representative time-dependent training data, which can limit transfer across operating regimes or actuators.

The present framework combines low-dimensional evolution with full-state reconstruction by identifying the coordinate and modal structure from the physical model. A surrogate would learn their variation across a database of steady states and local Jacobians:
\begin{equation}
 \mathcal S_{\rm eq}:(\boldsymbol\theta,\mathbf p)\longmapsto
 \left\{\mathbf U_{\rm ss},\,N_{\rm ss},\,\tau_1,\,
 \mathbf t_N,\,\frac{\partial N_{\rm ss}}{\partial\boldsymbol\theta}\right\},
 \label{eq:equilibrium_dynamic_surrogate}
\end{equation}
where the inventory gain follows from sensitivities or finite differences. The fields $\mathbf U_{\rm ss}$ and $\mathbf t_N$ retain full-state information, while additional steady states and Jacobian analyses extend the training coverage.

Updating these quantities along a trajectory motivates a gain-scheduled model, following the general principle of varying local descriptions with operating conditions~\cite{RughShamma2000}:
\begin{equation}
 \dot N\simeq-\frac{N-N_{\rm ss}(\boldsymbol\theta,\mathbf p)}
 {\tau_1(N,\boldsymbol\theta,\mathbf p)},\qquad
 \mathbf U=\mathbf F(N;\mathbf p),\qquad
 \mathbf y=\mathbf h(N;\mathbf p).
 \label{eq:inventory_structured_surrogate}
\end{equation}
This extends the fixed-gain predictions in Sec.~\ref{sec:step_prediction_application} by updating the local response as inventory evolves; the particle balance $g(N,\boldsymbol\theta,\mathbf p)$ can also replace the approximate first-order equation.

Experimental demonstrations of divertor feedback control motivate models that connect actuator commands to measured exhaust quantities~\cite{eldon2017,ravensbergen2021,eldon2022,eldon2021nme,gupta2026}. Within the present framework, an invertible diagnostic-observable map $y=h(N;\mathbf p)$ converts a desired observable trajectory $y_d(t)$ into an inventory trajectory $N_d(t)$. Substituting this trajectory into the particle balance $\dot N=\Gamma_{\rm src}-\Gamma_{\rm loss}$ gives the feedforward source
\begin{equation}
 \Gamma_{\rm src}(t)\simeq
 \dot N_d(t)+
 \Gamma_{\rm loss}[\mathbf F(N_d;\mathbf p),\boldsymbol\theta(t)].
 \label{eq:inventory_feedforward}
\end{equation}
Equation~\eqref{eq:inventory_feedforward} specifies the nominal source needed to follow the desired trajectory. Feedback would use the inventory estimate inferred from diagnostic observables in Eq.~\eqref{eq:virtual_diagnostic} to correct deviations from $N_d$, while the scalar gains could guide allocation among available particle actuators. Power or transport-coefficient actuation would additionally require the transverse modal information of Sec.~\ref{sec:transverse}. Time-dependent validation of the surrogate and closed-loop tests remain future work.

\section{Extending the inventory-coordinate framework with fast transverse modes}
\label{sec:transverse}

\subsection{Transverse responses to power and transport actuation}

The one-coordinate description assumes that an actuator changes the state primarily by moving it along the existing inventory-conditioned manifold: locally, $\delta\mathbf U\simeq\mathbf t_N\delta N$, with the tangent $\mathbf t_N$ obtained from the dominant eigenmode. Gas puffing and other particle-relevant actuators closely satisfy this condition, as established by the steady-state scans in Sec.~\ref{sec:reconstruction} and the step responses in Sec.~\ref{sec:step_prediction_application}. Input power and the cross-magnetic-field transport coefficients play a different role. Here, $D$ denotes the perpendicular particle diffusivity and controls cross-magnetic-field particle transport, whereas $\chi$ denotes the perpendicular thermal diffusivity and controls cross-magnetic-field heat transport. Changes in power, $D$, or $\chi$ modify the background energy or transport balance and can therefore deform the inventory-conditioned state at fixed $N$ by exciting faster modes, moving the plasma between neighboring steady-state families as well as along the inventory direction. The steady-state scans first determine whether these actuator-induced displacements contain a component transverse to the inventory manifold, without assuming any model for their temporal evolution. The subsequent switch simulations then show how that transverse component relaxes. This sequence distinguishes a limitation of the one-coordinate state reconstruction from an error in an assumed one-pole time dependence.

All comparisons are anchored to one common steady state with $\mathit{igas}=95\,\mathrm{A}$, $P_e=P_i=0.5$~MW, $D=0.2~\mathrm{m^2\,s^{-1}}$, and $\chi_e=\chi_i=0.8~\mathrm{m^2\,s^{-1}}$; the recycling coefficient, pump albedo, and core-interface particle flux remain fixed at $\mathit{rec}=0.99$, $\mathit{alb}=0.995$, and zero, respectively. In the notation below, $P$ denotes the power supplied to each species, $P_e=P_i=P$, so the common total input power is $P_e+P_i=1.0$~MW.

\subsubsection{Transverse structure in steady-state actuator scans}

\begin{figure}[tbp]
 \centering
 \includegraphics[width=230.4pt]{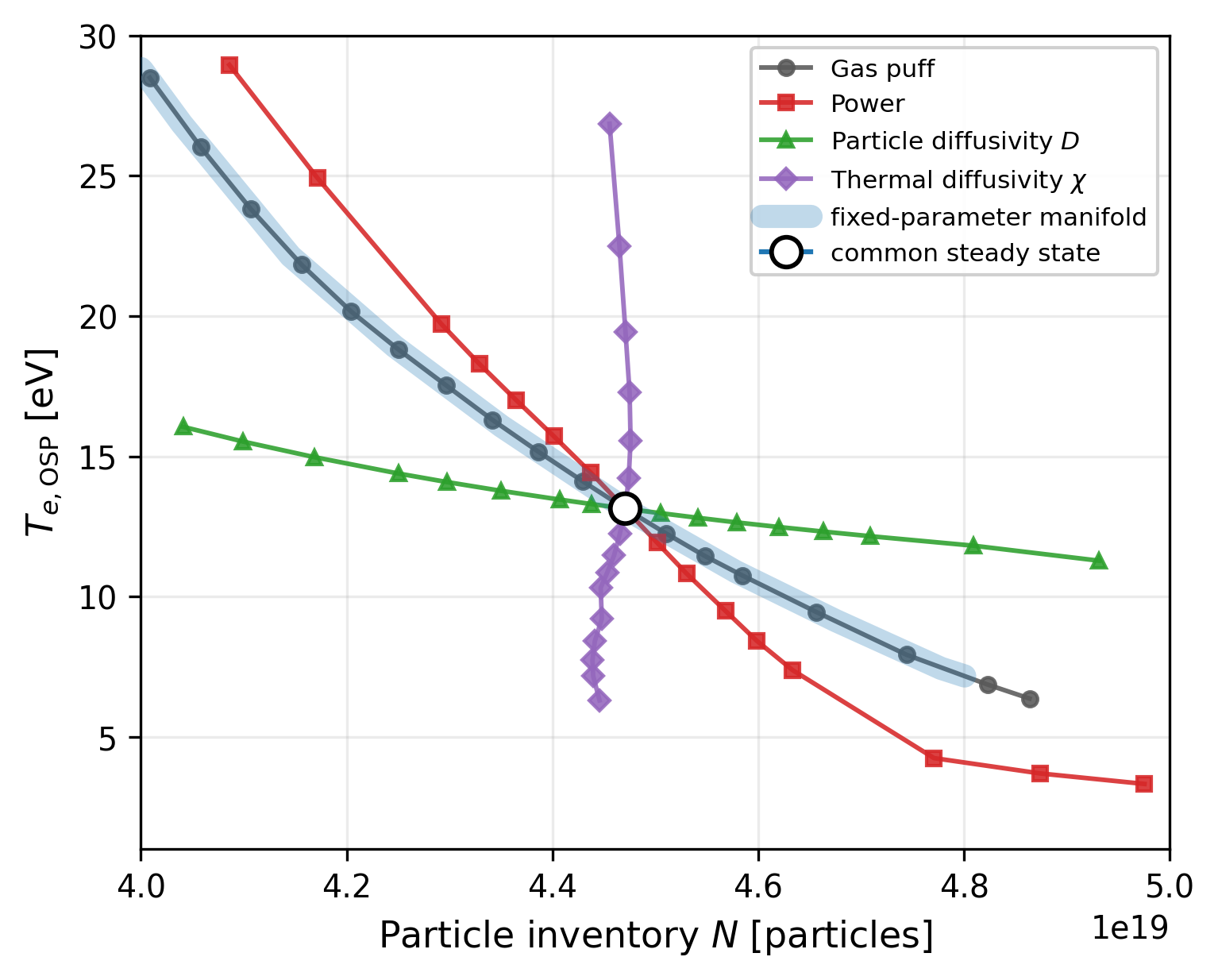}
 \caption{Steady-state solutions near the common steady state in the $(N,T_{e,\rm OSP})$ plane. Independently converged scans in gas puff, input power, particle diffusivity $D$, and thermal diffusivity $\chi$ are compared with the fixed-parameter manifold constructed in Sec.~\ref{sec:reconstruction} (thick translucent blue curve). The open circle marks the common steady state. Gas puffing closely follows the reference manifold; power and $D$ contain appreciable transverse components; and the nearly vertical $\chi$ branch changes $T_{e,\rm OSP}$ with little change in inventory.}
 \label{fig:transverse_steady_scans}
\end{figure}

Figure~\ref{fig:transverse_steady_scans} compares four one-at-a-time steady-state scans in the $(N,T_{e,\rm OSP})$ plane. Starting from the common case above, each scan varies only its named actuator while holding all other settings fixed: $\mathit{igas}=85$--$115\,\mathrm{A}$, $P=0.35$--$0.60$~MW per species, $D=0.10$--$0.40~\mathrm{m^2\,s^{-1}}$ at fixed $\chi_e=\chi_i=0.8~\mathrm{m^2\,s^{-1}}$, or $\chi_e=\chi_i=0.4$--$1.6~\mathrm{m^2\,s^{-1}}$ at fixed $D=0.2~\mathrm{m^2\,s^{-1}}$. The independently constructed fixed-parameter manifold from Sec.~\ref{sec:reconstruction} supplies the reference curve. The gas-puff scan remains close to this curve, consistent with gas puffing changing the state mainly through $N$. The power scan crosses the reference at the common state but departs progressively on either side, revealing a substantial transverse component associated with the changed energy balance. The $D$ scan contains both inventory-parallel and transverse components, whereas the nearly vertical $\chi$ scan changes $T_{e,\rm OSP}$ strongly while perturbing $N$ only weakly.

\subsubsection{Fast transverse dynamics after actuator switches}

\begin{figure}[tbp]
 \centering
 \includegraphics[width=230.4pt]{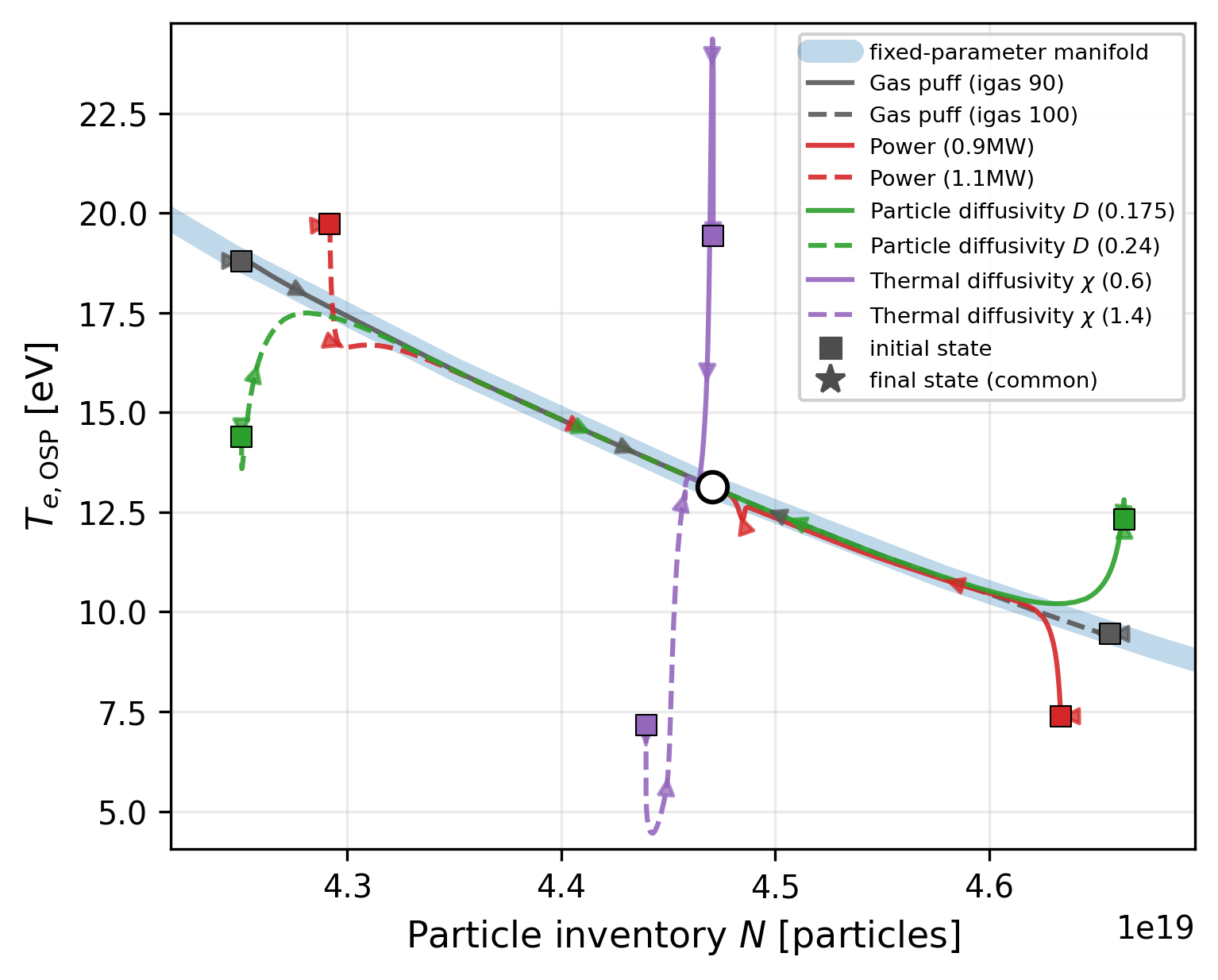}
 \caption{Switch trajectories toward the common steady state in the $(N,T_{e,\rm OSP})$ plane. Squares mark initial states, arrowheads indicate increasing time, and the open circle marks the common final state. The gas-puff trajectories remain close to the fixed-parameter manifold. Power and $D$ switches first traverse a transverse direction and subsequently approach the manifold, whereas $\chi$ switches produce an almost vertical response with comparatively little inventory displacement. Solid and dashed curves denote switches from the lower and upper actuator settings, respectively.}
 \label{fig:transverse_switch_geometry}
\end{figure}

The time-dependent trajectories in Fig.~\ref{fig:transverse_switch_geometry} use the same common case as their final state. Each simulation begins from a converged steady state obtained by changing only one actuator. At the first time step, that actuator is switched to its common value and held there, so every subsequent trajectory evolves with the same parameter set, slow manifold, and local eigenmode spectrum; only the initial states differ. The displayed switches are $\mathit{igas}=90$ or $100\,\mathrm{A}$ to $95\,\mathrm{A}$, total power $0.9$ or $1.1$~MW to $1.0$~MW, $D=0.175$ or $0.24~\mathrm{m^2\,s^{-1}}$ to $0.2~\mathrm{m^2\,s^{-1}}$, and $\chi_e=\chi_i=0.6$ or $1.4~\mathrm{m^2\,s^{-1}}$ to $0.8~\mathrm{m^2\,s^{-1}}$. Gas-puff trajectories remain close to the final-case manifold. Power and $D$ first move substantially transverse to it before bending toward it, while the nearly vertical $\chi$ trajectories provide the clearest example of predominantly transverse actuation.

\begin{figure}[tbp]
 \centering
 \includegraphics[width=384pt]{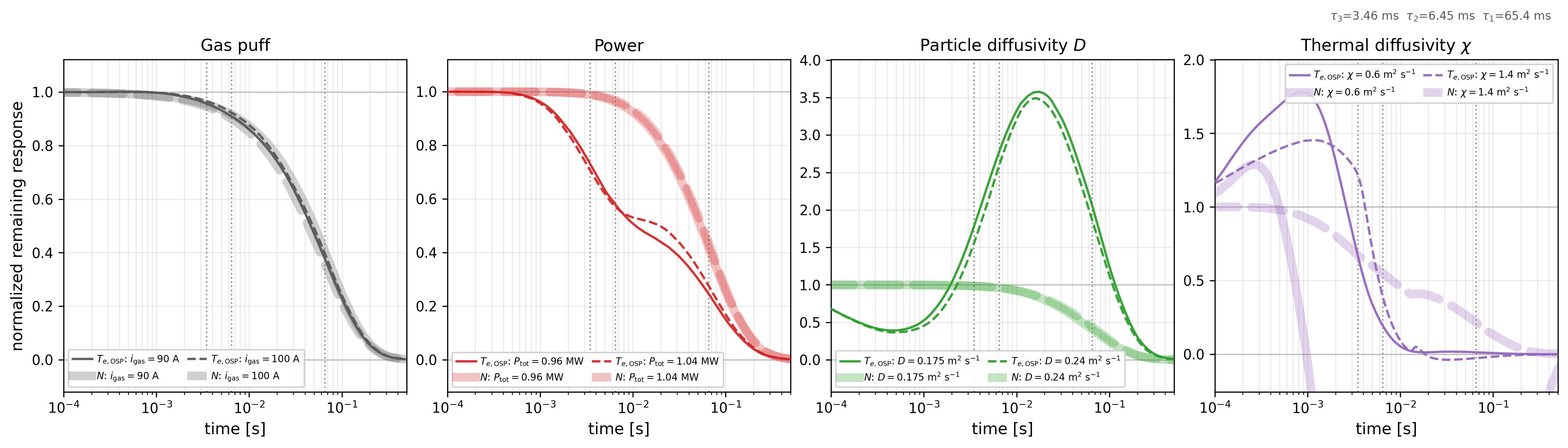}
 \caption{Normalized remaining responses of particle inventory $N$ (thick translucent curves) and outer-strike-point electron temperature $T_{e,\rm OSP}$ (thin curves) after switches toward the common steady state. Solid and dashed curves correspond to initial actuator values below and above the final value. The gas-puff responses nearly collapse onto one slow relaxation. Power and $D$ exhibit distinct fast temperature motion followed by slower inventory evolution, while the $\chi$ response is predominantly fast and transverse. Vertical dotted lines mark the times at the common steady state: $\tau_3=3.46$~ms, $\tau_2=6.45$~ms, and $\tau_1=65.4$~ms.}
 \label{fig:transverse_switch_time}
\end{figure}

The normalized time traces in Fig.~\ref{fig:transverse_switch_time} expose the associated timescale separation. This figure uses the same gas-puff, $D$, and $\chi$ switches listed above; its power traces use total input powers $P_{\rm tot}=P_e+P_i=0.96$ and $1.04$~MW switched to $1.00$~MW. For each variable $y$, the plotted remaining response is $[y(t)-y_f]/[y(0)-y_f]$; the thin curves show $T_{e,\rm OSP}$ and the thick translucent curves show $N$. Under gas-puff switching, the two normalized responses nearly collapse and relax on the inventory timescale, as expected for motion along one manifold coordinate. For a power switch, $T_{e,\rm OSP}$ develops an early several-millisecond component while $N$ retains the slower relaxation. The $D$ switches show an even stronger nonmonotonic temperature excursion in the early few milliseconds, followed by the slow inventory-controlled tail. For $\chi$, most of the temperature response occurs within a few milliseconds and is only weakly connected to inventory motion. Because the absolute $\Delta N$ of the $\chi$ switches is extremely small, its normalized $N$ curve is sensitive to the small denominator and should not be interpreted as a dynamically important inventory response; the absolute displacement is more directly conveyed by the nearly vertical trajectories in Fig.~\ref{fig:transverse_switch_geometry}.

At the common steady state, the leading times are $\tau_1=65.4$~ms, $\tau_2=6.45$~ms, and $\tau_3=3.46$~ms, shown by the vertical dotted lines in Fig.~\ref{fig:transverse_switch_time}. The finite $D$ switches change $N$ by approximately $4$--$5\%$ and retain a clean $70$--$74$~ms inventory tail. By contrast, the examined $\chi$ switches change $N$ by less than $10^{-4}$ fractionally for the $0.6\leftrightarrow0.8$ pair and by approximately $7\times10^{-3}$ for the $1.4\leftrightarrow0.8$ pair. The early-time nonmonotonic features of the $T_{e,\rm OSP}$ responses to $D$ and $\chi$ switches persist as the switch amplitude is reduced, supporting interference among linear fast modes rather than nonlinear saturation. A monotonic double-exponential fit is therefore not used to assign a separate timescale to these overshoots. After the fast transverse components decay, the trajectories approach the final-case manifold: the $D$ response then continues along it through the slow inventory-controlled tail, whereas the $\chi$ response has little remaining motion because its inventory displacement is small.

\subsection{Slow-plus-transverse multimode prediction}
\label{sec:transverse_prediction}

The preceding comparisons identify the information missing from the dominant-mode predictor. Define the inventory-orthogonal part of each faster eigenvector as $\boldsymbol\phi_k=\mathbf v_k-\mathbf t_N(\mathbf q^T\mathbf v_k)$, so that $\mathbf q^T\boldsymbol\phi_k=0$. Locally, the inventory coordinate can then be augmented by $r-1$ transverse amplitudes,
\begin{align}
 \delta\mathbf U(t)&\simeq \mathbf t_N\,\delta N(t)
 +\sum_{k=2}^{r}a_k(t)\boldsymbol\phi_k, \nonumber\\
 \delta\dot N&\simeq\lambda_1\delta N+r_{N\theta}\delta\theta(t),
 &\dot a_k&=\lambda_k a_k+b_{k\theta}\delta\theta(t),
 \qquad k=2,\ldots,r,
 \label{eq:three_mode}
\end{align}
where $r_{N\theta}=(\mathbf q^T\mathbf v_1)(\mathbf w_1^T\mathbf B_\theta)$ is the inventory residue defined below Eq.~\eqref{eq:inventory_tf}, and $b_{k\theta}=\mathbf w_k^T\mathbf B_\theta$ are the transverse actuator projections. In the equation for $\delta N$, we retain only the contribution of the dominant mode. The computed faster modes carry negligible total particle inventory, so they are retained in the full-state reconstruction through $a_k\boldsymbol\phi_k$ but omitted from the inventory evolution. The dominant-mode predictor is recovered when their actuator projections and initial amplitudes are negligible. For a power or transport-coefficient switch, the nonzero $a_k$ describe the rapid processes approaching the final steady-state family, after which the remaining motion is governed mainly by $\delta N$.

Here we test the lowest-order transverse extension $r=3$, referred to as the \emph{three-mode predictor}, which retains the dominant inventory mode and two faster modes. For the diagnostic observables and switches examined here, $\boldsymbol\phi_2$ is a divertor-localized, relatively density-like direction that couples strongly to $D$, whereas $\boldsymbol\phi_3$ is spatially broader, relatively more thermal, and couples to both $D$ and $\chi$. These are empirical characterizations of coupled eigenmodes, not identifications with pure particle- and heat-transport processes. Nor does the present test establish that three modes are generally sufficient: the number required to resolve transverse dynamics may depend on the actuator, observable, steady state, and perturbation amplitude. Determining that number requires systematic mode-count convergence tests and is left for future work.

Equation~\eqref{eq:three_mode} therefore defines a practical prediction hierarchy. The dominant-mode predictor retains only the inventory coordinate $N$ and provides the baseline prediction. The \emph{three-mode predictor} adds the two leading fast modes; their initial amplitudes are determined from the initial inventory and two initial OSP observables. In the comparisons below, the modal rates and directions are evaluated once at the common final steady state and then held fixed.

\begin{figure}[tbp]
 \centering
 \includegraphics[width=384pt]{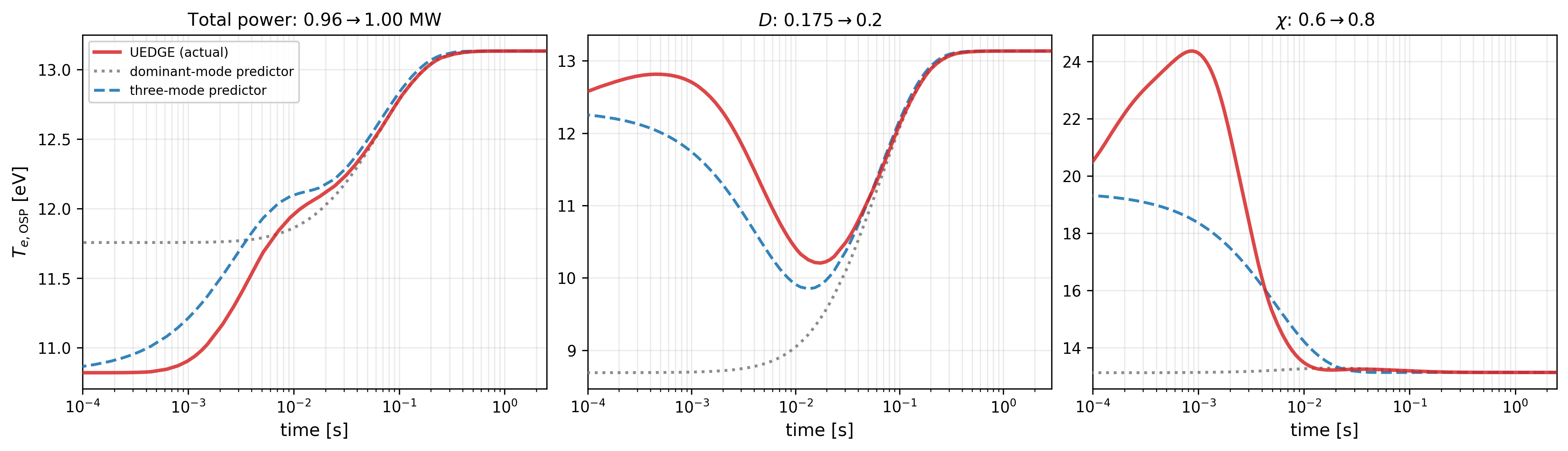}
 \caption{Prediction hierarchy for $T_{e,\rm OSP}$ following representative total-power, $D$, and $\chi$ switches. UEDGE trajectories are compared with the dominant-mode predictor and the three-mode predictor (amplitude recipe in~\ref{app:three_mode_recipe}). Both use eigenvalues and corresponding right eigenvectors computed independently at the final steady state, and neither is fitted to the plotted trajectory: the dominant-mode amplitude is fixed by the initial inventory deviation, while the three-mode predictor additionally uses the initial $T_{e,\rm OSP}$ and $n_{i,\rm OSP}$ deviations.}
 \label{fig:transverse_prediction}
\end{figure}

Figure~\ref{fig:transverse_prediction} applies these two levels of prediction to representative total-power, $D$, and $\chi$ switches and compares them with the corresponding UEDGE trajectories.~\ref{app:three_mode_recipe} gives the complete amplitude-determination recipe: the inventory-mode amplitude is fixed exactly by the initial inventory deviation, and the two fast-mode amplitudes are obtained by solving a small linear system using the initial $T_{e,\rm OSP}$ and $n_{i,\rm OSP}$ deviations, with no fit to the subsequent trajectory. For the power switch, the three-mode predictor captures both the early transverse adjustment and the later slow approach. For the $D$ switch, it reproduces the nonmonotonic temperature evolution and subsequent recovery, although it falls below UEDGE at the earliest displayed positive times and slightly overestimates the depth of the minimum. For the $\chi$ switch, it captures the late relaxation but not the large early overshoot. The dominant-mode predictor misses these early temperature responses because they occur predominantly transverse to the inventory manifold. The exact agreement imposed at $t=0$ is not visible on the logarithmic time axis, whose left boundary is $10^{-4}$~s.

The corresponding prediction of $n_{i,\rm OSP}$ is not shown. For this observable, retaining only two fast modes does not consistently reproduce the early nonmonotonic response, particularly for $D$ and $\chi$ switches. This likely reflects contributions from still faster modes, together with variation of the retained mode shapes along a finite transition. In separate work, we are investigating a trajectory piecewise-linear (TPWL) model~\cite{RewienskiWhite2003} that combines local models at several operating points so that the transverse modes can vary along the trajectory.

The resulting hierarchy is conditional on the forcing and timescale of interest. A scalar inventory coordinate describes long-time particle-actuator response; the nonlinear map $\mathbf F(N;\mathbf p)$ extends this description over finite inventory changes; and transverse modes are required for power- or transport-like forcing and for millisecond-scale transients. Section~\ref{sec:control_physics} discusses the implications of the early temperature response for detachment control.

\subsection{Does the inventory description extend to other codes?}
\label{sec:cross_code}

Preliminary simulations with SOLPS-ITER~\cite{Wiesen2015} and Hermes-3~\cite{Dudson2024} suggest a rapid adjustment of the strike-point temperature followed by slower relaxation, as seen after a change in heating power in UEDGE (Fig.~\ref{fig:transverse_switch_time}). The three codes differ in their numerical methods and physical models. For example, the reference UEDGE calculation treats neutrals as a fluid, whereas the SOLPS-ITER calculation couples B2.5 to EIRENE for a quasi-steady kinetic Monte Carlo treatment of neutrals.

Comparing the codes under matched conditions would test whether, in each code, trajectories from different initial states approach a slow manifold parameterized by the total particle inventory. This quantitative comparison is beyond the scope of the present study and will be pursued in separate work.

\section{A physical picture of fast and slow edge-plasma dynamics}
\label{sec:discussion}

In the UEDGE simulations, the outer strike-point electron temperature and the total particle inventory relax on nearly the same timescale after a change in gas puffing. After a change in heating power, the temperature responds within a few milliseconds, before the inventory changes appreciably (Figs.~\ref{fig:transverse_switch_geometry} and \ref{fig:transverse_switch_time}).
Heating changes the energy balance directly, so the temperature can adjust at nearly fixed inventory. In the gas-puff cases, the temperature changes mainly as particles accumulate or are lost.

The profiles adjust through plasma transport parallel and perpendicular to the magnetic field, neutral transport, atomic reactions, electron--ion energy exchange and impurity radiation. The boundary conditions also shape this adjustment through sheath energy losses at the divertor plates and prompt recycling at the plates and walls. We refer to these mechanisms collectively as the \emph{fast processes}. In the cases studied here, they establish a quasi-steady profile at nearly fixed inventory. The imbalance between particle sources and losses then determines how rapidly the plasma moves along this family of profiles.
We illustrate this separation of timescales with two connected pools and estimates for the attached 85~A case. Our previous work~\cite{SlowManifoldLetter} gives the detailed derivation and numerical tests of the slow mode direction and decay rate.

\subsection{How fast processes select the slow direction}
\label{sec:fast_direction}

\begin{figure}[!htbp]
\centering
\includegraphics[width=368.64pt]{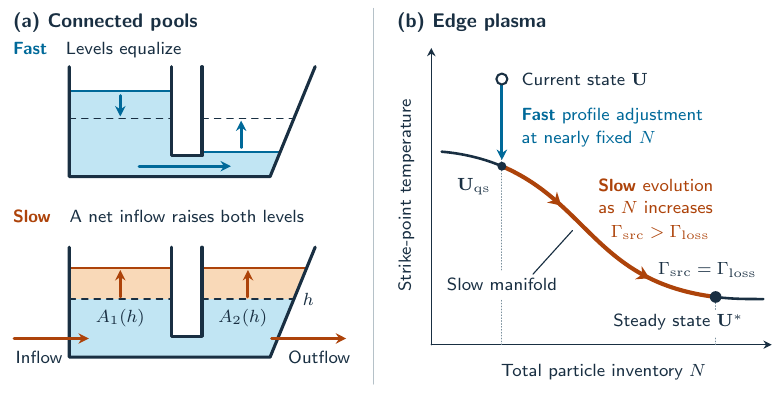}
\caption{Schematic of the analogy between connected pools and edge-plasma dynamics. Blue arrows indicate fast redistribution and orange arrows indicate slow accumulation. (a) Water flows between the pools until their levels nearly equalize at $h$ (dashed line). A small net inflow then raises both levels together. The surface areas $A_1(h)$ and $A_2(h)$ determine how the pools share the added water. (b) Total particle inventory $N$ plays the role of total water volume. Fast processes establish a quasi-steady profile $\mathbf U_{\rm qs}$ at nearly fixed $N$ and constrain how the profiles change as $N$ increases. The excess of particle input over losses drives motion along the slow manifold toward the steady state $\mathbf U^*$, where input and losses balance.}
\label{fig:inventory_pools}
\end{figure}

Water flows rapidly between two pools connected by a wide channel (Fig.~\ref{fig:inventory_pools}a). A difference in water level drives flow through the channel until the levels nearly equalize. A small net inflow then raises both levels together. If one level rises faster, the resulting flow redistributes the added water. Even if all the added water enters one pool, the surface areas $A_j(h)$ of \emph{both} pools determine the partition. A rise $dh$ adds $A_j(h)\,dh$ to pool $j$.

The arrows in Fig.~\ref{fig:inventory_pools}b show the corresponding plasma motion projected onto inventory and strike-point temperature. At fixed controls $\boldsymbol\theta$, the nonlinear right-hand side $\mathbf R(\mathbf U,\boldsymbol\theta)$ of Eq.~\eqref{eq:descriptor}, together with the mass matrix and boundary constraints, determines the instantaneous motion $\dot{\mathbf U}$. The path to the attracting steady state $\mathbf U^*$ on the chosen branch, where $\mathbf R(\mathbf U^*,\boldsymbol\theta)=0$, can bend or overshoot.
The plasma counterpart of equalizing the water levels is the rapid approach to a quasi-steady profile $\mathbf U_{\rm qs}=\mathbf F(N;\mathbf p)$ at nearly fixed inventory.

Consider a small increase in gas puffing. Ionization of the added neutrals supplies ions and cools the electrons. If only the ion density changed, the altered pressure gradients and energy losses would generally upset the local momentum and energy balances. Parallel flows, cross-field transport and recycling then redistribute particles, while heat transport and energy exchange adjust the temperatures. Much as flow through the channel reduces a difference in water level, these fast processes relax local imbalances. In the attached 85~A case, the inventory relaxation time is nearly 13 times that of the next slowest mode (82.9~ms versus 6.46~ms). This separation of timescales allows the profiles to readjust before $N$ changes appreciably (see Sec.~\ref{sec:process_scales} for a comparison of the individual physical processes). The slow direction is therefore the coordinated change in density, flow and temperature that preserves these balances to leading order as $N$ changes.
This constraint explains why gas puffing and particle input through the core boundary produce nearly the same ion-density change per added particle near the divertor leg, even though the particles enter at different locations (Fig.~\ref{fig:ni_response_map}). The change between neighboring relaxed profiles per added particle gives the local tangent $\partial\mathbf F/\partial N$. Equations~\eqref{eq:balance} and \eqref{eq:nonlinear_map} then give
\begin{equation*}
 \dot{\mathbf U}\simeq
 \underbrace{\frac{\partial\mathbf F}{\partial N}}_{\text{profile change per particle}}\,
 \underbrace{\vphantom{\frac{\partial\mathbf F}{\partial N}}(\Gamma_{\rm src}-\Gamma_{\rm loss})}_{\text{net particle input}} .
\end{equation*}
The same nonlinear operator drives both stages. Once the fast adjustment subsides, the motion is nearly tangent to the manifold. In Fig.~\ref{fig:inventory_pools}b fueling exceeds losses, so $N$ rises and the strike-point temperature falls. Excess losses would drive $N$ down. On the manifold, particle balance marks the steady state $\mathbf U^*$. Away from it, profiles can still evolve rapidly at $\dot N=0$.
The operator test in Ref.~\cite{SlowManifoldLetter} isolates the role of fast redistribution. In the attached case, removing incomplete recycling and pumping from the linearized operator reduces the slow decay rate by $99.68\%$, yet the remaining near-null direction differs from the full slow eigenvector by only $5.5^\circ$.

\subsection{Why does the particle inventory relax slowly?}
\label{sec:process_scales}

The fast processes in Sec.~\ref{sec:fast_direction} determine how the profiles change as particles are added. In the attached 85~A case, the inventory itself relaxes on the dominant Jacobian timescale $\tau_1=82.9$~ms. To identify the physical origin of this slow mode, we compare $\tau_1$ with the characteristic times of transport, atomic reactions, recycling, energy balance and net particle loss (Table~\ref{tab:process_scales}).

\begin{table}[!htbp]
\caption{Comparison of physical timescales with the Jacobian decay times in the attached 85~A case. The incident ion rate $\Gamma_{i,\rm inc}$ includes both targets, the outer wall and the inner boundary of the private flux region (PFR). The last group compares the inverse loss slope from Sec.~\ref{sec:inventory_coordinate} with the decay times in Fig.~\ref{fig:eigen_timescales_placeholder}.}
\label{tab:process_scales}
\centering
\small
\setlength{\tabcolsep}{4pt}
\renewcommand{\arraystretch}{1.13}
\begin{tabular*}{\linewidth}{@{\extracolsep{\fill}}llr@{}}
\hline
Process & Estimate & Time (ms)\\
\hline
\multicolumn{3}{l}{\emph{Transport on the reference mesh}}\\
Parallel sound transit & $\int_{\rm midplane}^{\rm target}d\ell_\parallel/c_s$ & 0.638\\
Particle diffusion across the SOL & $L_{\rm SOL}^2/D$ & 1.02\\
Thermal diffusion across the SOL & $L_{\rm SOL}^2/\chi$ & 0.254\\
Particle diffusion across the full width & $L_\perp^2/D$ & 10.1\\
Thermal diffusion across the full width & $L_\perp^2/\chi$ & 2.53\\
\hline
\multicolumn{3}{l}{\emph{Particle exchange and energy balance}}\\
Charge exchange & $N_g/\mathcal R_{\rm cx}$ & 0.00957\\
Ionization & $N_g/\mathcal R_{\rm ion}$ & 0.0148\\
Neutral supply from recycling & $N_g/(R\Gamma_{i,\rm inc})$ & 0.0150\\
Ion arrival at targets and walls & $N/\Gamma_{i,\rm inc}$ & 1.82\\
Plasma thermal energy & $W_{\rm th}/(P_e+P_i)$ & 4.43\\
\hline
\multicolumn{3}{l}{\emph{Particle inventory divided by steady loss rate}}\\
Incomplete recycling alone & $N/[(1-R)\Gamma_{i,\rm inc}]$ & 182\\
Neutral pumping alone & $N/\Gamma_{\rm pump}$ & 129\\
Total particle loss at steady state & $N/\Gamma_{\rm loss}=N/\Gamma_{\rm puff}$ & 75.6\\
\hline
\multicolumn{3}{l}{\emph{Relaxation of small perturbations}}\\
Relaxation from the loss slope & $(d\Gamma_{\rm loss}/dN)^{-1}$ & 83.1\\
Inventory mode & $\tau_1$ & 82.9\\
Next two modes & $\tau_2$, $\tau_3$ & 6.46, 3.61\\
\hline
\end{tabular*}
\end{table}

\emph{Fast redistribution.} The parallel sound transit takes 0.638~ms along the first open flux tube. We integrate $d\ell_\parallel/c_s$ from the outer midplane to the outer target over a connection length of 50.4~m, using the local sound speed $c_s=[(T_e+T_i)/m_D]^{1/2}$. At the outer midplane, the scrape-off layer width $L_{\rm SOL}=14.25$~mm gives diffusion times of 1.02~ms for particles and 0.254~ms for heat. Even across the full radial width $L_\perp=45.0$~mm, the estimates are only 10.1 and 2.53~ms. Dividing the plasma thermal energy $W_{\rm th}\simeq\tfrac32\int n_i(T_e+T_i)\,dV$ by the 1~MW input power gives 4.43~ms.
The neutral inventory cycles through recycling and ionization on a much shorter timescale. In the simulation, the targets and walls return a fraction $R=0.99$ of incident ions as neutrals with no surface residence time. At this rate, recycling replenishes the neutral inventory $N_g$ in $15.0~\mu$s. Dividing $N_g$ by the volume-integrated ionization and charge-exchange rates gives $14.8$ and $9.57~\mu$s, respectively. An ion can return as a neutral and be ionized many times. This explains how the ionization rate can reach 41.5 times the puff rate without changing the total deuterium inventory $N=N_i+N_g$.
Even the longest of these estimates is about eight times shorter than $\tau_1$. The diffusion and thermal energy estimates are closer to $\tau_2=6.46$~ms and $\tau_3=3.61$~ms, although this comparison alone cannot assign either mode to a single process.

\emph{Net particle loss.} Only an imbalance between particle sources and losses changes $N$ [Eq.~\eqref{eq:balance}]. Dividing $N$ by the rate $\Gamma_{i,\rm inc}$ at which ions strike the targets and walls gives $N/\Gamma_{i,\rm inc}=1.82$~ms. The outer wall receives $1.3\%$ of these ions, the PFR wall receives a negligible fraction, and the rest reach the divertor targets. Since only $1\%$ of incident ions are lost through incomplete recycling, the corresponding loss time is 100 times longer, or 182~ms.
Neutral pumping removes $1.50\times10^{20}$ particles per second at the outer wall and $1.60\times10^{20}$ at the PFR wall, giving $N/\Gamma_{\rm pump}=129$~ms. Incomplete recycling and pumping remove particles from the same inventory. Adding their loss rates gives
\begin{equation*}
 \frac{\Gamma_{\rm loss}}{N}
 =\frac{(1-R)\Gamma_{i,\rm inc}}{N}+\frac{\Gamma_{\rm pump}}{N}
 \simeq\frac{1}{182~\mathrm{ms}}+\frac{1}{129~\mathrm{ms}}.
\end{equation*}
Combining the two loss channels gives $N/\Gamma_{\rm loss}=75.6$~ms, already close to $\tau_1=82.9$~ms. This comparison points to global particle balance as the origin of the slow mode.

\emph{How particle balance is restored.} The estimate $N/\Gamma_{\rm loss}$ uses the loss rate at steady state. Relaxation depends on how that rate changes as particles are added. To see why, consider two systems with the same initial inventory and the same steady loss rate. In each, increase the puff by the same small, constant amount $\Delta\Gamma_{\rm puff}$.
If the added particles remain confined away from the targets and pumps, the loss rate can remain unchanged. In this limit, $d\Gamma_{\rm loss}/dN=0$ and the inventory grows as $N(t)-N(0)=\Delta\Gamma_{\rm puff}\,t$. As long as the loss stays fixed, the system cannot restore particle balance and the relaxation time is infinite.
In the opposite limit, $d\Gamma_{\rm loss}/dN\to+\infty$, a vanishingly small increase in $N$ raises the loss rate enough to balance the extra puff. The scalar model then gives $\tau_{\rm loss}\to0$. In practice, once this time approaches the profile adjustment time, the inventory ceases to be a separate slow variable.

Both systems have the same initial $N/\Gamma_{\rm loss}$, yet their relaxation times range from infinity to zero in the scalar model. The difference is the \emph{increase in loss rate per added particle} along the slow manifold. The weaker this increase, the longer the inventory takes to relax, as expressed by $1/\tau_1=d\Gamma_{\rm loss}/dN$ [Eq.~\eqref{eq:loss_time}].
In the attached case, pumping accounts for $58.5\%$ of the steady loss but only $10.7\%$ of the increase in loss rate per added particle. Incomplete recycling supplies the remaining $89.3\%$ of this increase (Sec.~\ref{sec:recycling_control}). The two loss derivatives sum to $12.04~\mathrm{s}^{-1}$ (Sec.~\ref{sec:inventory_coordinate}), giving 83.1~ms, in close agreement with $\tau_1=82.9$~ms. Thus the fast processes determine how the profiles adjust to a change in inventory, while the response of the boundary losses determines how slowly particle balance is restored.

\subsection{Implications for detachment control}
\label{sec:control_physics}

The feedforward calculation in Sec.~\ref{sec:surrogate_control} uses the relation $y=h(N;\mathbf p)$ to convert a desired diagnostic signal into a target inventory on the slow manifold. For feedback, the multimode description in Sec.~\ref{sec:transverse_prediction} raises a complementary question. How much of a measured change in $y$ comes from slow motion along the manifold, and how much from fast profile adjustment at nearly fixed $N$?

The loss slope sets the inventory relaxation rate. The diagnostic slope $dy/dN$ sets the sensitivity to inventory. Near the density maximum in Fig.~\ref{fig:manifold_osp_comparison}, the denominator $\mathbf c_y^T\mathbf t_N=dy/dN$ in Eq.~\eqref{eq:shooting_state_injection} approaches zero for $y=n_{i,\rm OSP}$, amplifying errors in the inventory correction. The same density can occur on either side of the maximum, making the inverse in Eq.~\eqref{eq:virtual_diagnostic} ambiguous.
Strike-point temperature retains a nonzero slope and distinguishes the two sides on the calibrated branch. During a fast power transient, however, temperature can change substantially at nearly fixed $N$ (Figs.~\ref{fig:transverse_switch_geometry} and \ref{fig:transverse_switch_time}). Inferring inventory from temperature alone therefore requires checking proximity to the calibrated profile family.

A further consideration for detachment control is the possible existence of multiple steady-state branches~\cite{Krasheninnikov2017Ultimate,Poels2023DIV1D}. Experiments have shown abrupt drops in target electron temperature in DIII-D~\cite{eldon2017,Jaervinen2018Cliff} and ASDEX Upgrade~\cite{Scotti2024Cliff}, and in target particle flux in KSTAR L-mode plasmas~\cite{Park2023KSTAR}. SOLPS~\cite{Du2020SOLPS,Ma2022Bifurcation} and UEDGE~\cite{Zhao2024PSICliff} simulations have reproduced abrupt temperature transitions. In particular, UEDGE density scans have revealed multiple steady states and hysteresis under some conditions~\cite{Zhao2026NFCliff}.
The present framework assumes that the plasma evolves in the vicinity of a smooth, attracting branch. As a fold bifurcation is approached along the stable branch, a real eigenvalue of the dynamical Jacobian approaches zero, leading to an increasingly long relaxation time. A positive real part of an eigenvalue indicates that the corresponding steady state is linearly unstable. In the present calculations, we follow the branch connected to the initial steady state by using each converged solution to initialize the next calculation. When multiple stable branches coexist, the physically accessible state depends on the initial conditions and actuator history. A systematic investigation of branch transitions and hysteresis would require additional continuation, stability and time-dependent analyses.

\FloatBarrier
\section{Summary}
\label{sec:conclusions}

We have developed a physics-based reduced framework for actuator-driven edge-plasma dynamics. For particle-relevant actuation, the leading response factorizes into an actuator-to-inventory transfer function $G_{N\theta}$ and an inventory-conditioned state reconstruction $\mathbf U=\mathbf F(N;\mathbf p)$, with local direction $\mathbf t_N=\partial\mathbf F/\partial N$.

In the reference configuration, seven estimates of the dominant timescale---from the Jacobian, particle balance, neighboring steady states, and sinusoidal and step responses---agree across attached, onset, and detached conditions. Four particle-relevant actuators also produce closely aligned inventory-normalized state directions that agree with the dominant eigenmode. Steady-state scans and the corrected-source construction further show that the tangent varies with inventory along a curved family of profiles. In the extended-physics configuration, the inverse deuterium loss slope along the slow eigenvector reproduces the Jacobian timescale within $2.2\%$ at three operating points. The Jacobian timescale differs from the steady-scan estimate by less than $10\%$ at each of these points. Tests of alignment across actuators, nonlinear manifold reconstruction and full-state prediction remain confined to the reference configuration.

This organization enables dynamic prediction using information evaluated at steady states rather than a fitted library of time-dependent trajectories. A steady-state sensitivity or a pair of neighboring steady states supplies the actuator gain, while the dominant eigenvalue and corresponding right eigenvector of the steady-state Jacobian supply the relaxation time $\tau_1$ and inventory-normalized state direction $\mathbf t_N$, respectively. Their combination predicts sinusoidal and step responses. Differential gains are accurate locally, whereas finite-difference gains better represent finite motion along a curved branch. In the initialization test the corrected calculation converged in 419~s of wall-clock time. The uncorrected attempt stalled after 4451~s, a cost ratio of $10.6$. In the inverse-targeting test the short trials reduced UEDGE advancement time by a factor of $2.78$. These cost comparisons apply to the specific tests reported here.

One inventory coordinate is sufficient only when the forcing projects predominantly onto the particle-balance direction and the long-time response is of interest. Power and particle-transport perturbations also excite transverse components, while the thermal-transport perturbations examined here are predominantly transverse. A reduced model for general actuation must therefore augment the inventory coordinate with faster modes. Retaining two such modes substantially improves $T_{e,\rm OSP}$ prediction for representative total-power, $D$, and $\chi$ switches without fitting the predicted trajectories, although additional modes are needed for some early density responses. In this reduced-order picture, the plasma rapidly approaches the slow manifold for the new control settings and then moves slowly along it toward the corresponding steady state as particle balance is restored. The manifold describes how the profiles vary with $N$ at fixed controls, and a steady-state gas-puff scan provides a close approximation in the reference case.

The physical picture of fast profile adjustment and slow inventory evolution provides a general framework for developing increasingly sophisticated reduced-order models. For larger excursions, the model can retain the nonlinear dependence of profiles and particle losses on $N$. To resolve short transients, it can also include the fast modes excited by the actuator.

A limitation of the present study is that neither configuration tests independent impurity seeding. The reference configuration assumes a fixed carbon fraction, while the extended configuration evolves the carbon charge states with a source determined by sputtering. In future work, we will vary the impurity injection rate independently and evolve the charge-state densities of the seeded species self-consistently. This will allow us to test whether the impurity inventory introduces an additional slow mode and whether the actuators excite it strongly enough to require a second slow coordinate.

\section*{Acknowledgments}

This work was performed under the auspices of the U.S. Department of Energy by Lawrence Livermore National Laboratory under Contract No. DE-AC52-07NA27344 (LLNL-JRNL-2024963), and supported by the U.S. Department of Energy, Office of Fusion Energy Sciences, using the DIII-D National Fusion Facility, a DOE Office of Science user facility, under Award(s) DE-FC02-04ER54698 and DE-SC0023400.

\noindent\textbf{Disclaimer}: This report was prepared as an account of work sponsored by an agency of the United States Government. Neither the United States Government nor any agency thereof, nor any of their employees, makes any warranty, express or implied, or assumes any legal liability or responsibility for the accuracy, completeness, or usefulness of any information, apparatus, product, or process disclosed, or represents that its use would not infringe privately owned rights. Reference herein to any specific commercial product, process, or service by trade name, trademark, manufacturer, or otherwise does not necessarily constitute or imply its endorsement, recommendation, or favoring by the United States Government or any agency thereof. The views and opinions of authors expressed herein do not necessarily state or reflect those of the United States Government or any agency thereof.

\appendix

\section{State scaling, modal truncation, and numerical conditioning}
\label{app:modal_numerics}

\subsection{Metrics for full-state directional comparisons}
\label{app:state_metric}

The purpose of the state metric is only to compare directions or distances in a heterogeneous state vector; it does not modify the UEDGE equations, Jacobian, eigenvalues, or reduced predictions. A direct Euclidean norm of dimensional fields would be dominated by variables with the largest numerical units and would give a small and a large finite-volume cell equal weight. We therefore use a physically scaled feature vector for comparisons among the nonlinear steady-state scans.

Let subscript $0$ denote the common reference steady state, let $V_c$ be the volume of cell $c$, and define $w_c=(V_c/\sum_cV_c)^{1/2}$. The physical feature displacement is
\begin{equation}
 \begin{split}
 \mathbf z(\mathbf U;\mathbf U_0)=\operatorname{vec}\!\bigg[&
 w_c\ln\!\frac{n_{i,c}}{n_{i0,c}},\;
 w_c\ln\!\frac{n_{g,c}}{n_{g0,c}},\;
 w_c\frac{u_{\parallel i,c}-u_{\parallel i0,c}}{c_{s0,c}},\\
 &w_c\frac{u_{\parallel g,c}-u_{\parallel g0,c}}{c_{s0,c}},\;
 w_c\ln\!\frac{T_{e,c}}{T_{e0,c}},\;
 w_c\ln\!\frac{T_{i,c}}{T_{i0,c}},\\
 &w_c\frac{\phi_c-\phi_{0,c}}{T_{e0,c}/e}
 \bigg],
 \end{split}
 \label{eq:physical_state_metric}
\end{equation}
where $c_{s0,c}=(T_{e0,c}/m_D)^{1/2}$. Here $n_g$ denotes the inertial-neutral density stored as the second density species in these UEDGE restarts. Small positive density and temperature floors are applied before taking logarithms, solely to prevent undefined features in nearly empty cells. The square-root volume factor makes the squared Euclidean norm of each block a finite-volume integral of a dimensionless fractional perturbation; because $\sum_cw_c^2=1$, no field receives a larger weight merely from its units or number of cells.

Each steady-state branch is interpolated as a function of inventory in this feature space. Its tangent is $\mathbf t_z^{(j)}=d\mathbf z^{(j)}/dN$, and two actuator directions are compared using
\begin{equation}
 \mathcal C_{ij}=
 \frac{\left|\mathbf t_z^{(i)T}\mathbf t_z^{(j)}\right|}
 {\lVert\mathbf t_z^{(i)}\rVert_2\lVert\mathbf t_z^{(j)}\rVert_2}.
 \label{eq:state_metric_cosine}
\end{equation}
The absolute value removes the arbitrary orientation of a tangent or eigenvector. The principal-component ratios, consensus directions, and the median cosine values $0.986$--$0.996$ reported in Sec.~\ref{sec:tangent_agreement} use this physical metric. Field-block norms are also examined separately so that a high aggregate cosine cannot be attributed to one field alone.

The local sensitivity comparison in Fig.~\ref{fig:dudn_alignment} uses a different but internally consistent representation. Both $d\mathbf U/d\theta$ and the Jacobian eigenvectors are first obtained in UEDGE's normalized $6552$-component solver coordinates. After inventory normalization,
\begin{equation}
 \mathbf t_N^{(\theta)}=
 \frac{d\mathbf U/d\theta}{\mathbf q^T(d\mathbf U/d\theta)},
 \label{eq:app_actuator_tangent}
\end{equation}
their ordinary Euclidean cosines are evaluated in that same solver-coordinate basis. The density-sector panel retains only the $2184$ entries on which $\mathbf q$ is nonzero. This local calculation is kept separate from Eq.~\eqref{eq:physical_state_metric}: the two metrics provide complementary robustness checks, but their numerical cosine values should not be interpreted as identical measurements.

For the common gas-puff reference, the numerical floors are $2.47\times10^8$~m$^{-3}$ for density and $2.37\times10^{-7}$~eV for temperature. The retained blocks are main-ion density, inertial-neutral density, main-ion parallel velocity, inertial-neutral parallel velocity, electron temperature, ion temperature, and electrostatic potential; zero-volume guard cells consequently carry zero weight. Each actuator branch is represented by a shape-preserving piecewise-cubic Hermite interpolant (PCHIP) in $N$, with extrapolation disabled, and its tangent is obtained by differentiating that interpolant. The reported local principal-component result uses nine center inventories over $N=4.1$--$4.8\times10^{19}$, with a half-width $5\times10^{17}$ particles. At each center, the ensemble contains the four actuator branches evaluated at the center and at the two endpoints of this local interval, for 12 state samples in total.

\subsection{Computed eigenspectrum and the 30-mode truncation}
\label{app:eigen_truncation}

The reduced dynamical Jacobian $K$ has $5712$ differential degrees of freedom, but the analysis in Figs.~\ref{fig:eigen_timescales_placeholder}--\ref{fig:modal_inventory_placeholder} computes only the 30 eigenpairs closest to the origin using shift--invert with zero shift. After ordering by decreasing real part, these are the 30 slowest stable modes. This truncation is deliberate: the purpose is to resolve the long-time subspace and its separation from the faster spectrum, not to claim a complete decomposition of $K$. The conclusions about the dominant pole and the inventory direction rely primarily on modes 1--3; the 30-mode result is used as a convergence check for the steady sensitivity reconstruction.

Because $K$ is non-normal, its right eigenvectors are not mutually orthogonal. For the attached case used in Figs.~\ref{fig:eigen_timescales_placeholder}--\ref{fig:modal_inventory_placeholder}, the condition number of the matrix formed by the first $r$ normalized right eigenvectors increases from $1.50$ at $r=2$ to $7.63$, $14.45$, $94.50$, and $437.79$ at $r=5$, 10, 20, and 30, respectively. The largest pairwise cosine within the 30-mode set is $0.973$ (between modes 28 and 29). Thus, individual coefficients at high rank can be sensitive to perturbations and can contain cancellations even when the reconstructed field is accurate. This is why physical interpretation is confined to the isolated leading modes and why higher modes are used collectively only to assess reconstruction convergence. The full-state relative errors for the 1-, 2-, 3-, 5-, and 30-mode reconstructions in Fig.~\ref{fig:ni_sensitivity} are $10.4\%$, $10.4\%$, $6.1\%$, $5.8\%$, and $0.9\%$, respectively.

For actuator excitation, modal coefficients are defined by the biorthogonal left--right pairing in Eq.~\eqref{eq:biorthogonal}, rather than by Euclidean projection onto the right eigenvectors. Modes whose left--right overlap is too small are numerically ill conditioned and are not assigned an independent physical forcing amplitude. The slow-mode statements in this paper are insensitive to this screening because the dominant eigenpair is spectrally isolated and well conditioned relative to the high-rank cluster.

Right eigenpairs are computed with \texttt{scipy.sparse.linalg.eigs} using $k=30$, shift $\sigma=0$, and its default tolerance of zero, which requests convergence to machine precision. Left eigenpairs are computed analogously from the Hermitian transpose. After sorting by $|\Re\lambda|$, each right eigenvalue is paired greedily, without replacement, with the left eigenvalue closest to its complex conjugate. Pairs with $|\mathbf w_k^H\mathbf v_k|\le10^{-5}$ are excluded from independently interpreted forcing coefficients.

\section{Response perturbations, fitting, and aggregation}
\label{app:response_protocols}

\subsection{Sinusoidal actuator modulation and harmonic extraction}

For a reference actuator value $\theta_0$, a sinusoidal run applies
\begin{equation}
 \theta(t)=\theta_0\left[1+\epsilon\sin(2\pi f t)\right],
 \label{eq:app_sinusoidal_input}
\end{equation}
where $\epsilon$ is the fractional amplitude. The fit uses the terminal window of duration $n_c/f$; if the available record is shorter, the complete available record is retained. This time-window choice does not require a uniform time grid and is therefore compatible with UEDGE's adaptive stepping. In the all-cell analyses used for the reference-configuration results, $\epsilon=0.02$, $n_c=5$, and five harmonics are retained. The actuator is evaluated at the prospective next UEDGE time, $t=\texttt{dt\_tot}+\texttt{dtreal}$, before every internal advancement step rather than interpolated from a prescribed sampling grid. The time step is capped at $1/(20f)$ in the reference-configuration driver and $1/(10f)$ in the extended-physics driver.

For either the actuator $u(t)$ or an output $y(t)$, the retained samples are fitted by linear least squares to
\begin{equation}
 y(t)=c_0+\sum_{m=1}^{n_h}\left[a_m\cos(m\omega t)+b_m\sin(m\omega t)\right],
 \qquad \omega=2\pi f .
 \label{eq:app_harmonic_fit}
\end{equation}
The fundamental amplitude and phase are $A_1=(a_1^2+b_1^2)^{1/2}$ and $\phi_1=\operatorname{atan2}(a_1,b_1)$, using the same convention for input and output. Consequently, the measured gain and wrapped phase are
\begin{equation}
 G_y(f)=\frac{A_{1,y}}{A_{1,u}},\qquad
 \varphi_y(f)=\operatorname{wrap}\!\left(\phi_{1,y}-\phi_{1,u}\right).
 \label{eq:app_harmonic_response}
\end{equation}
Only this fundamental component enters the transfer-function identification. The higher harmonics quantify nonlinear distortion through
\begin{equation}
 \mathrm{THD}=\frac{\left(\sum_{m=2}^{n_h}A_m^2\right)^{1/2}}{A_1};
 \label{eq:app_thd}
\end{equation}
all-cell fits reject records with $\mathrm{THD}>0.25$.

At several forcing frequencies, the fundamental response is compared with the one-pole model
\begin{equation}
 H_y(i\omega)=\frac{K_y}{1+i\omega\tau_y}.
 \label{eq:app_bode_model}
\end{equation}
The sign of $K_y$ is inferred from the low-frequency phase. After removing the corresponding $0$ or $180^\circ$ offset, each well-conditioned phase point gives $\tau_y=\tan|\varphi_y|/\omega$; the reported $\tau_y$ is their median. Points with $|\varphi_y|<5^\circ$ or $|\varphi_y|>85^\circ$ are excluded because this inversion is poorly conditioned. The low-frequency magnitude points then determine $|K_y|$. This phase-based estimator, rather than a nonlinear fit of an entire transient, is the sinusoidal identification route used in Sec.~\ref{sec:routes}.

The attached reference case uses $f=0.1,0.2,0.5,1,2,3,5,$ and $10$~Hz, while the onset and detached cases omit $3$~Hz; their valid cached records span approximately $3.94$--$7.99$ periods. The attached extended-physics case uses $f=0.01,0.1,0.2,0.5,1,2,3,5,$ and $10$~Hz, the onset case uses $0.1,0.5,1,2,3,4,5,$ and $10$~Hz, and the detached case uses $0.1,1,2,5,8,$ and $10$~Hz. These extended-physics records use $\epsilon=0.10$ and span approximately $2.59$--$8.18$ periods. Available extended-physics cases at $100$~Hz, and at $20$--$40$~Hz where present, are excluded by the common $10$~Hz cutoff. Thus, records longer than five periods discard only the leading excess; shorter records retain all available samples. A machine-readable case table containing the precise time extent and sample count of every cached record accompanies the plotting archive.

\subsection{Actuator step changes and response times}

For a step test, the actuator is changed at $t=t_0$ from $\theta_0$ to $\theta_0+\Delta\theta$ and held fixed. Routes (6) and (7) in Sec.~\ref{sec:routes} use independent $+2\%$ gas-puff simulations and fit the entire retained response to
\begin{equation}
 y(t)=y_0+\Delta y_\infty\left[1-\exp\!\left(-\frac{t-t_0}{\tau_y}\right)\right].
 \label{eq:app_step_fit}
\end{equation}
Here $y_0$ is fixed by the first sample, while $\Delta y_\infty$ and $\tau_y>0$ are obtained by nonlinear least squares. The final-amplitude initial guess is the mean over the last $10\%$ of the record. Equation~\eqref{eq:app_step_fit} is equivalent to a $1/e$ definition: at $t-t_0=\tau_y$, the remaining distance to the fitted asymptote is $|y-y_\infty|/|y_0-y_\infty|=e^{-1}$.

For routes (6)--(7), $t_0$ is the first retained post-switch sample, recorded at $10^{-7}$~s after the first advancement step, and $y_0$ is fixed to that sample. Parameter uncertainties are the square roots of the diagonal entries of the nonlinear least-squares covariance matrix. No numerical result reported in this paper uses a separate fit-free transverse $1/e$ construction; the nonmonotonic switch trajectories in Sec.~\ref{sec:transverse} are instead interpreted through the independently computed eigenmodes.

\subsection{Gain-weighted spatial aggregation}

A local time is identified separately for $n_i$ and $T_e$ in every physical grid cell; guard cells are excluded. Since cells with negligible actuator response do not constrain a timescale reliably, the local results are combined using a response-strength-weighted statistic. For sinusoidal data, the raw gain is first normalized by the local dc scale $y_0/u_0$, making the $n_i$ and $T_e$ weights dimensionless and comparable. For the reference configuration the reported value is the weighted median
\begin{equation}
 \widetilde\tau=\operatorname{wmed}\!\left(\{\tau_j\},\{|K_j|\}\right),
 \label{eq:app_gain_weighted_tau}
\end{equation}
pooled over both fields and all physical cells. Failed fits, nonpositive gains or times, and times outside the accepted range are removed. For the step-response analogue, $|K_j|$ is replaced by the fractional response amplitude $|\Delta y_j/y_{0,j}|$; fits with relative uncertainty above $0.3$, fractional response below $10^{-4}$, or $\tau_j$ outside $0$--$200$~ms are excluded. The weighted median is used because it emphasizes informative regions without allowing a small number of exceptionally large gains to dominate an arithmetic mean.

This gain-\emph{weighted averaging} should not be confused with gain \emph{scheduling}. The former reduces many local estimates at one steady state to one representative time. The latter, proposed in Sec.~\ref{sec:candidate_applications}, updates $\tau_1(N)$, $dN/d\theta$, and $\mathbf t_N(N)$ as the state moves between steady states. For finite step prediction in Sec.~\ref{sec:step_prediction_application}, the local differential gain is compared with the secant gain between the initial and final steady states; no trajectory-dependent parameter is fitted.

For routes (4) and (6), respectively, the accepted counts out of 1920 density-and-temperature fits are $(1920,1915,1908)$ and $(1918,1889,1890)$ in the attached, onset, and detached regimes. To evaluate Eq.~\eqref{eq:app_gain_weighted_tau}, the samples are sorted by $\tau$, the cumulative sum of the raw positive weights is normalized to unity, and linear interpolation in this cumulative coordinate is evaluated at $0.5$. The extended-physics spatial maps additionally require magnitude relative error no larger than $0.25$ and phase root-mean-square error no larger than $30^\circ$; this is a fit-quality mask, not a neighborhood outlier filter. The accepted/sane/total counts are $1489/1496/1536$, $1363/1531/1536$, and $1362/1491/1536$ for $n_i$, and $1416/1423/1536$, $1370/1533/1536$, and $1356/1523/1536$ for $T_e$, from attached to detached. The quality mask changes the gain-weighted field means by less than $0.2$~ms except for detached $n_i$, where it changes $20.66$ to $19.15$~ms. The combined extended-physics values quoted in the main text use all sane cells, so this additional display mask does not alter them.

\section{Corrected-source construction of the fixed-parameter manifold}
\label{app:manifold_construction}

The invariance equation~\eqref{eq:invariance} requires a compensating residual $M\mathbf t g$ because a point on the slow manifold generally drifts with $\dot N=g$ and is therefore not a fixed point satisfying $\mathbf R=0$. We realize this residual through auxiliary particle, energy, and parallel-momentum sources. The tangent is normalized by $\mathbf q^T\mathbf t=1$, so the scalar $g$ has units of particles per second and directly specifies the inventory drift produced by the auxiliary forcing.

Before introducing this forcing, we tested two direct constructions. A bordered-Newton continuation of the full invariance equation advanced by only approximately $10^{-4}N_0$ before the corrector ceased to reduce the transverse defect and the continuation step collapsed. We also integrated the local tangent kinematically without reconvergence. Both explicit stepping and a damped-Picard variant then accumulated transverse error and failed after a few percent change in $N$. These outcomes reflect the same difficulty: ordinary steady-state continuation preserves nonlinear relaxation but seeks fixed points, whereas tangent integration follows the desired local direction but does not supply the fast transverse relaxation needed to remain near a curved attracting manifold. The auxiliary fixed-point construction combines these two requirements.

Care is required because the transport equations are written partly in conserved variables, whereas the state vector contains primitive variables such as temperature and parallel velocity. The auxiliary sources must therefore include the same density--temperature and density--velocity cross terms as the conversion between these two representations. For a temperature variable, the required relation is
\begin{equation}
 S_T=\frac{S_{nT}-T S_n}{n},
 \qquad\Longleftrightarrow\qquad
 S_{nT}=n\,g t_T+T\,g t_n,
 \label{eq:app_temperature_source}
\end{equation}
and the momentum source contains the analogous density--velocity correction. The particle contribution therefore follows the density components of $g\mathbf t$ directly, whereas the energy and momentum contributions also depend on the local thermodynamic state. After this correction, the implemented auxiliary forcing reproduced the requested direction $g\mathbf t$ with both cosine similarity and norm ratio equal to $1.000000$ at every tested interior cell.

The manifold is then constructed by chained continuation from the common steady state. At each link, we first evaluate the dominant mode of the unforced system and form the corrected source shape from its inventory-normalized tangent. We hold this shape fixed while reconverging the auxiliary forced problem, remove the forcing after convergence, and recompute the dominant mode at the new state before starting the next link. This repeated relaxation is essential because the desired manifold points are not themselves fixed points of the unforced equations.

Holding the source shape fixed within each link makes the procedure an explicit chained approximation to Eq.~\eqref{eq:invariance}, rather than a self-consistent nonlinear solution of the invariance equation. The construction uses ten accepted links in the two inventory directions. A link is accepted when its achieved inventory increment is within $15\%$ of the target. Otherwise, the forcing magnitude is updated from the two most recent forcing--response pairs using a bounded secant estimate, with a multiplicative fallback when that estimate is unsuitable. The accepted links required between one and four nonlinear solves. As shown in Fig.~\ref{fig:manifold_osp_comparison}, this procedure produces a fixed-parameter curve that closely follows the steady-state scan proxy over the constructed inventory range.

The ten accepted links span $N/N_0=0.895$--$1.074$, corresponding to $-10.5\%$ to $+7.4\%$ relative to the reference inventory. The tangent changes smoothly between links: successive directions have cosine similarity at least $0.9547$ and mostly above $0.99$. The associated dominant timescale varies smoothly from $58$ to $85$~ms, with no indication of critical slowing down over this interval.

\section{Amplitude recipe for the reduced three-mode prediction}
\label{app:three_mode_recipe}

The curves in Fig.~\ref{fig:transverse_prediction} use the three endpoint modes in Eq.~\eqref{eq:three_mode}, with no fit to the subsequent trajectory. The rates and mode shapes are evaluated at the final steady state, and the two transverse directions $\boldsymbol\phi_2$ and $\boldsymbol\phi_3$ are made inventory orthogonal as defined in Sec.~\ref{sec:transverse}. All quantities below denote deviations from the final steady state at the recorded post-switch state $t=0$.

Because $\mathbf q^T\boldsymbol\phi_k=0$ for $k=2,3$, the initial inventory amplitude is fixed exactly by
\begin{equation}
 \delta N(0)=\mathbf q^T\delta\mathbf U(0),
 \label{eq:three_mode_N0}
\end{equation}
whereas the two transverse amplitudes are determined from the initial $T_{e,\rm OSP}$ and $n_{i,\rm OSP}$ deviations. Let $\mathbf c_T$ and $\mathbf c_n$ select these two observables from the state. Subtracting the known inventory contribution gives
\begin{equation}
 \begin{pmatrix}
 \mathbf c_T^T\boldsymbol\phi_2 & \mathbf c_T^T\boldsymbol\phi_3\\
 \mathbf c_n^T\boldsymbol\phi_2 & \mathbf c_n^T\boldsymbol\phi_3
 \end{pmatrix}
 \begin{pmatrix}a_2(0)\\a_3(0)\end{pmatrix}
 =
 \begin{pmatrix}
 \delta T_{e,\rm OSP}(0)-(\mathbf c_T^T\mathbf t_N)\,\delta N(0)\\
 \delta n_{i,\rm OSP}(0)-(\mathbf c_n^T\mathbf t_N)\,\delta N(0)
 \end{pmatrix}.
 \label{eq:three_mode_2x2}
\end{equation}
The two rows are scaled separately by the largest magnitude of their mode-2 and mode-3 entries before solving. For all three switches shown in Fig.~\ref{fig:transverse_prediction}, the resulting matrix has condition number $3.867$ and requires no regularization. Both observations use the same outer-strike-point cell, $(i_x,i_y)=(40,13)$.

After the switch, the actuator remains fixed and each modal coordinate relaxes freely. The prediction for either observable is therefore
\begin{equation}
 y(t)=y_{\rm eq}+(\mathbf c_y^T\mathbf t_N)\,\delta N(0)\,e^{\lambda_1 t}
 +\sum_{k=2}^{3}(\mathbf c_y^T\boldsymbol\phi_k)\,a_k(0)\,e^{\lambda_k t},
 \qquad y\in\{T_{e,\rm OSP},n_{i,\rm OSP}\},
 \label{eq:three_mode_predict}
\end{equation}
where $\delta N(0)$ is given by Eq.~\eqref{eq:three_mode_N0} and $a_2(0),a_3(0)$ by Eq.~\eqref{eq:three_mode_2x2}. Thus, the prediction uses only the endpoint modal analysis and the three initial observables $N$, $T_{e,\rm OSP}$, and $n_{i,\rm OSP}$; none of its parameters is adjusted using the plotted time trace. The cached trajectories contain an explicit $t=0$ record, which is used for this initialization, followed by the first advanced state at $10^{-8}$~s.

\clearpage
\section{Construction and validation workflow}
\label{app:workflow}
\setcounter{figure}{0}
\renewcommand{\thefigure}{E\arabic{figure}}

\begin{figure}[htbp]
\centering
\includegraphics[width=368pt]{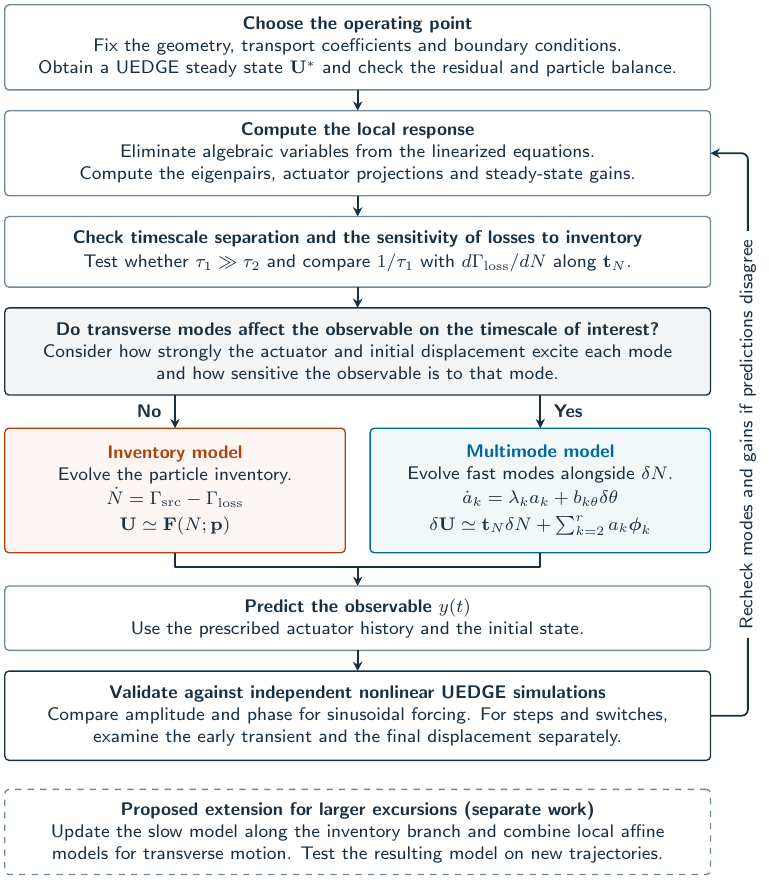}
\caption{Construction and validation of the reduced models. The choice of modes depends on their excitation and their contribution to the observable over the time interval of interest. The return arrow indicates how to investigate discrepancies. Early errors prompt a check of the retained modes, while errors in the predicted final displacement prompt a check of the steady-state gain. The validation trajectories are never used to fit the predictors. The dashed box outlines separate work (Secs.~\ref{sec:surrogate_control} and \ref{sec:transverse_prediction}).}
\label{fig:revision_workflow}
\end{figure}

\section*{\refname}
\bibliographystyle{unsrt}
\bibliography{unified_description}

\begin{thebibliography}{10}

\bibitem{Stangeby2000}
Peter~C. Stangeby.
\newblock {\em The Plasma Boundary of Magnetic Fusion Devices}.
\newblock Plasma Physics Series. Institute of Physics Publishing, Bristol,
  2000.

\bibitem{Loarte2007}
A.~Loarte, B.~Lipschultz, A.~S. Kukushkin, G.~F. Matthews, P.~C. Stangeby,
  N.~Asakura, G.~F. Counsell, G.~Federici, A.~Kallenbach, K.~Krieger,
  A.~Mahdavi, V.~Philipps, D.~Reiter, J.~Roth, J.~Strachan, D.~Whyte, et~al.
\newblock Chapter 4: Power and particle control.
\newblock {\em Nucl. Fusion}, 47:S203--S263, 2007.

\bibitem{Leonard2018}
A.~W. Leonard.
\newblock Plasma detachment in divertor tokamaks.
\newblock {\em Plasma Phys. Control. Fusion}, 60:044001, 2018.

\bibitem{Rognlien1992}
T.~D. Rognlien, J.~L. Milovich, M.~E. Rensink, and G.~D. Porter.
\newblock A fully implicit, time dependent 2-d fluid code for modeling tokamak
  edge plasmas.
\newblock {\em Journal of Nuclear Materials}, 196--198:347--351, 1992.

\bibitem{Wiesen2015}
S.~Wiesen, D.~Reiter, V.~Kotov, et~al.
\newblock The new {SOLPS-ITER} code package.
\newblock {\em J. Nucl. Mater.}, 463:480--484, 2015.

\bibitem{Harting2011}
D.~Harting, S.~Wiesen, H.~Frerichs, D.~Reiter, P.~B{\"o}rner, Y.~Feng, et~al.
\newblock Validating the 3d edge code {EMC3-EIRENE} against 2d simulations with
  {EDGE2D-EIRENE} for {JET} single-null configurations.
\newblock {\em J. Nucl. Mater.}, 415:S540--S544, 2011.

\bibitem{Bufferand2015}
H.~Bufferand, G.~Ciraolo, Y.~Marandet, et~al.
\newblock Numerical modelling for divertor design of the {WEST} device with a
  focus on plasma--wall interactions.
\newblock {\em Nucl. Fusion}, 55:053025, 2015.

\bibitem{Asakura2022}
N.~Asakura, K.~Hoshino, Y.~Homma, Y.~Sakamoto, et~al.
\newblock Development and application of {SONIC} divertor simulation code to
  power exhaust design of japanese {DEMO} divertor.
\newblock {\em Processes}, 10:872, 2022.

\bibitem{Dudson2024}
B.~Dudson, M.~Kryjak, H.~Muhammed, P.~Hill, and J.~Omotani.
\newblock {Hermes-3}: Multi-component plasma simulations with {BOUT++}.
\newblock {\em Comput. Phys. Commun.}, 296:108991, 2024.

\bibitem{schuster2023}
C.~U. Schuster, E.~Wolfrum, T.~G{\"o}rler, E.~Fable, R.~Fischer, M.~Griener,
  B.~Tal, C.~Angioni, P.~Manz, U.~Stroth, et~al.
\newblock Dynamic edge transport investigations at {ASDEX} {U}pgrade using gas
  puff modulation.
\newblock {\em Nucl. Fusion}, 63:092001, 2023.

\bibitem{winkel2026}
M.~W.~G. Winkel, K.~Verhaegh, B.~Kool, K.~Lee, M.~Carpita, A.~Perek, R.~Morgan,
  G.~L. Derks, O.~F{\'e}vrier, C.~Theiler, D.~Brida, M.~van Berkel, et~al.
\newblock Detachment dynamics and disturbance rejection in the {TCV}
  {X}-{P}oint {T}arget divertor.
\newblock {\em arXiv:2606.23432}, 2026.

\bibitem{derks2026}
G.~L. Derks, J.~T.~W. Koenders, H.~Yang, H.~Reimerdes, O.~F{\'e}vrier,
  S.~Kobussen, B.~Kool, E.~M.~M. Kivits, A.~Perek, C.~Theiler, T.~Wijkamp,
  M.~van Berkel, E.~Westerhof, S.~Wiesen, et~al.
\newblock A multi-model system-identification comparison with the global
  particle dynamics in {TCV}.
\newblock {\em Nucl. Fusion}, 66:066010, 2026.

\bibitem{ceelen2026}
L.~Ceelen, J.~T.~W. Koenders, D.~Eldon, H.~Anand, G.~L. Derks, Q.~Hu, A.~Moser,
  F.~Turco, R.~Gerr{\'u}, L.~Horvath, A.~Leonard, M.~de~Baar, and M.~van
  Berkel.
\newblock Identification and control of the exhaust using gas perturbations in
  the {DIII-D} tokamak.
\newblock {\em Nucl. Fusion}, 66:016008, 2026.

\bibitem{vanberkel2026}
M.~van Berkel, G.~L. Derks, L.~Ceelen, T.~O. S.~J. Bosman, B.~Kool,
  T.~Ravensbergen, J.~T.~W. Koenders, C.~Orrico, L.~L. T.~C. Jansen, J.~J.
  Palacios~Roman, A.~Perek, H.~Anand, M.~R. de~Baar, M.~Bernert, D.~Brida,
  I.~Carvalho, B.~P. Duval, D.~Eldon, N.~Fedorczak, O.~F{\'e}vrier,
  C.~Galperti, S.~S. Henderson, R.~J.~R. van Kampen, D.~King, K.~Kirov,
  O.~Kudl{\'a}{\v{c}}ek, M.~Lennholm, A.~Leonard, N.~Lonigro, J.~Lovell,
  R.~Nouailletas, A.~Parrott, L.~Piron, H.~Reimerdes, B.~Sieglin, J.~Slief,
  H.~Sun, T.~Tala, C.~Theiler, D.~Valcarcel, K.~Verhaegh, D.~Weldon,
  E.~Westerhof, T.~A. Wijkamp, S.~Wiesen, et~al.
\newblock Systematic multi-machine analysis of the exhaust time-dependent
  behavior in tokamaks.
\newblock {\em Nucl. Fusion}, 66:036017, 2026.

\bibitem{eldon2017}
D.~Eldon, E.~Kolemen, J.~L. Barton, A.~R. Briesemeister, D.~A. Humphreys, A.~W.
  Leonard, R.~Maingi, M.~A. Makowski, A.~G. McLean, A.~L. Moser, and P.~C.
  Stangeby.
\newblock Controlling marginally detached divertor plasmas.
\newblock {\em Nucl. Fusion}, 57:066039, 2017.

\bibitem{ravensbergen2021}
T.~Ravensbergen, M.~van Berkel, A.~Perek, C.~Galperti, B.~P. Duval,
  O.~F{\'e}vrier, R.~J.~R. van Kampen, F.~Felici, J.~T. Lammers, C.~Theiler,
  J.~Schoukens, B.~Linehan, M.~Komm, S.~Henderson, D.~Brida, and M.~R. de~Baar.
\newblock Real-time feedback control of the impurity emission front in tokamak
  divertor plasmas.
\newblock {\em Nat. Commun.}, 12:1105, 2021.

\bibitem{eldon2022}
D.~Eldon, H.~Anand, J.-G. Bak, J.~Barr, S.-H. Hahn, J.~H. Jeong, H.-S. Kim,
  H.~H. Lee, A.~W. Leonard, B.~Sammuli, G.~W. Shin, and H.~Q. Wang.
\newblock Enhancement of detachment control with simplified real-time modelling
  on the {KSTAR} tokamak.
\newblock {\em Plasma Phys. Control. Fusion}, 64:075002, 2022.

\bibitem{eldon2021nme}
D.~Eldon, H.~Q. Wang, L.~Wang, J.~Barr, S.~Ding, A.~Garofalo, X.~Z. Gong, H.~Y.
  Guo, A.~E. J{\"a}rvinen, K.~D. Li, J.~McClenaghan, A.~G. McLean, C.~M.
  Samuell, J.~G. Watkins, D.~Weisberg, and Q.~P. Yuan.
\newblock An analysis of controlled detachment by seeding various impurity
  species in high performance scenarios on {DIII-D} and {EAST}.
\newblock {\em Nucl. Mater. Energy}, 27:100963, 2021.

\bibitem{gupta2026}
Anchal Gupta, David Eldon, Eunnam Bang, KyuBeen Kwon, Hyungho Lee, Anthony
  Leonard, Junghoo Hwang, Xueqiao Xu, Menglong Zhao, and Ben Zhu.
\newblock Divertor detachment and heat exhaust mitigation control in {KSTAR}
  with tungsten divertor.
\newblock {\em Plasma Phys. Control. Fusion}, 68:055018, 2026.

\bibitem{ZhaoNF2026}
M.~Zhao, X.~Xu, B.~Zhu, T.~D. Rognlien, X.~Ma, W.~H. Meyer, K.~B. Kwon,
  D.~Eldon, N.~Li, H.~Lee, and J.~Hwang.
\newblock Physics insights from a large-scale 2d {UEDGE} simulation database
  for detachment control in {KSTAR}.
\newblock {\em Nucl. Fusion}, 66:036012, 2026.

\bibitem{SlowManifoldLetter}
M.~Zhao, X.~Xu, T.~D. Rognlien, B.~Zhu, B.~Dudson, K.~B. Kwon, D.~Eldon, and
  J.~van~de Wetering.
\newblock An attracting slow manifold organizes edge-plasma dynamics.
\newblock {\em arXiv:2612.25723}. Letter under review at {Nuclear
  Fusion}, 2026.

\bibitem{Fenstermacher2022}
M.~E. Fenstermacher et~al.
\newblock {DIII-D} research advancing the physics basis for optimizing the
  tokamak approach to fusion energy.
\newblock {\em Nucl. Fusion}, 62:042024, 2022.

\bibitem{Ko2024}
W.-H. Ko, S.~W. Yoon, W.~C. Kim, et~al.
\newblock Overview of the {KSTAR} experiments toward fusion reactor.
\newblock {\em Nucl. Fusion}, 64:112010, 2024.

\bibitem{Keesman2011}
Karel~J. Keesman.
\newblock {\em System Identification: An Introduction}.
\newblock Advanced Textbooks in Control and Signal Processing. Springer,
  London, 2011.

\bibitem{Brenan1996}
Kathryn~E. Brenan, Stephen~L. Campbell, and Linda~R. Petzold.
\newblock {\em Numerical Solution of Initial-Value Problems in
  Differential-Algebraic Equations}, volume~14 of {\em Classics in Applied
  Mathematics}.
\newblock Society for Industrial and Applied Mathematics, Philadelphia, 1996.

\bibitem{Zhang2005}
Fuzhen Zhang, editor.
\newblock {\em The Schur Complement and Its Applications}, volume~4 of {\em
  Numerical Methods and Algorithms}.
\newblock Springer, New York, 2005.

\bibitem{TrefethenEmbree2005}
Lloyd~N. Trefethen and Mark Embree.
\newblock {\em Spectra and Pseudospectra: The Behavior of Nonnormal Matrices
  and Operators}.
\newblock Princeton University Press, Princeton, NJ, 2005.

\bibitem{Antoulas2005}
Athanasios~C. Antoulas.
\newblock {\em Approximation of Large-Scale Dynamical Systems}, volume~6 of
  {\em Advances in Design and Control}.
\newblock Society for Industrial and Applied Mathematics, Philadelphia, 2005.

\bibitem{Fenichel1979}
Neil Fenichel.
\newblock Geometric singular perturbation theory for ordinary differential
  equations.
\newblock {\em J. Differential Equations}, 31(1):53--98, 1979.

\bibitem{Jones1995}
Christopher K. R.~T. Jones.
\newblock Geometric singular perturbation theory.
\newblock In Robert Johnson, editor, {\em Dynamical Systems}, volume 1609 of
  {\em Lecture Notes in Mathematics}, pages 44--118. Springer, Berlin, 1995.

\bibitem{Kuehn2015}
Christian Kuehn.
\newblock {\em Multiple Time Scale Dynamics}, volume 191 of {\em Applied
  Mathematical Sciences}.
\newblock Springer, Cham, 2015.

\bibitem{GorbanKarlin2005}
Alexander~N. Gorban and Iliya~V. Karlin.
\newblock {\em Invariant Manifolds for Physical and Chemical Kinetics}, volume
  660 of {\em Lecture Notes in Physics}.
\newblock Springer, Berlin, 2005.

\bibitem{Csala2026}
Hunor Csala, Sebastian De~Pascuale, Paul Laiu, Jeremy Lore, Jae-Sun Park, and
  Pei Zhang.
\newblock Autoregressive long-horizon prediction of plasma edge dynamics.
\newblock {\em Nucl. Fusion}, 66:066013, 2026.

\bibitem{Lore2023}
J.~D. Lore, S.~De~Pascuale, P.~Laiu, B.~Russo, J.-S. Park, J.~M. Park, S.~L.
  Brunton, J.~N. Kutz, and A.~A. Kaptanoglu.
\newblock Time-dependent {SOLPS-ITER} simulations of the tokamak plasma
  boundary for model predictive control using {SINDy}.
\newblock {\em Nucl. Fusion}, 63:046015, 2023.

\bibitem{RughShamma2000}
Wilson~J. Rugh and Jeff~S. Shamma.
\newblock Research on gain scheduling.
\newblock {\em Automatica}, 36(10):1401--1425, 2000.

\bibitem{RewienskiWhite2003}
Micha{\l} Rewie{\'n}ski and Jacob White.
\newblock A trajectory piecewise-linear approach to model order reduction and
  fast simulation of nonlinear circuits and micromachined devices.
\newblock {\em IEEE Transactions on Computer-Aided Design of Integrated
  Circuits and Systems}, 22(2):155--170, 2003.

\bibitem{Krasheninnikov2017Ultimate}
S.~I. Krasheninnikov and A.~S. Kukushkin.
\newblock Physics of ultimate detachment of a tokamak divertor plasma.
\newblock {\em J. Plasma Phys.}, 83:155830501, 2017.

\bibitem{Poels2023DIV1D}
Y.~Poels, G.~Derks, E.~Westerhof, K.~Minartz, S.~Wiesen, and V.~Menkovski.
\newblock Fast dynamic {1D} simulation of divertor plasmas with neural {PDE}
  surrogates.
\newblock {\em Nucl. Fusion}, 63:126012, 2023.

\bibitem{Jaervinen2018Cliff}
A.~E. Jaervinen, S.~L. Allen, D.~Eldon, M.~E. Fenstermacher, M.~Groth, D.~N.
  Hill, A.~W. Leonard, A.~G. McLean, G.~D. Porter, T.~D. Rognlien, C.~M.
  Samuell, and H.~Q. Wang.
\newblock {$E \times B$} flux driven detachment bifurcation in the {DIII-D}
  tokamak.
\newblock {\em Phys. Rev. Lett.}, 121:075001, 2018.

\bibitem{Scotti2024Cliff}
L.~Scotti, M.~Cavedon, M.~Bernert, D.~Brida, B.~Kurzan, R.~Dux, and {the ASDEX
  Upgrade Team}.
\newblock Existence of a detachment cliff at {ASDEX Upgrade}.
\newblock {\em Plasma Phys. Control. Fusion}, 66:075004, 2024.

\bibitem{Park2023KSTAR}
J.-S. Park, R.~Pitts, J.~Jang, Y.~S. Han, W.~Choe, J.~Lore, J.~Hwang, J.-G.
  Bak, J.-W. Juhn, and S.-H. Hong.
\newblock Bifurcation-like transition of divertor conditions induced by
  {X}-point radiation in {KSTAR} {L}-mode plasmas.
\newblock {\em Nucl. Fusion}, 63:086018, 2023.

\bibitem{Du2020SOLPS}
H.~Du, G.~Zheng, H.~Guo, A.~E. Jaervinen, X.~Duan, X.~Bonnin, D.~Eldon, and
  D.~Wang.
\newblock {SOLPS} analysis of the necessary conditions for detachment cliff.
\newblock {\em Nucl. Fusion}, 60:046028, 2020.

\bibitem{Ma2022Bifurcation}
X.~Ma, H.~Q. Wang, H.~Y. Guo, A.~Leonard, R.~Maurizio, E.~T. Meier, J.~Ren,
  P.~C. Stangeby, G.~Sinclair, D.~M. Thomas, R.~S. Wilcox, J.~H. Yu, and
  J.~Watkins.
\newblock {$E \times B$} flow driven electron temperature bifurcation in a
  closed slot divertor with ion {$B \times \nabla B$} away from the {X}-point
  in the {DIII-D} tokamak.
\newblock {\em Nucl. Fusion}, 62:126048, 2022.

\bibitem{Zhao2024PSICliff}
M.~Zhao, F.~Scotti, T.~D. Rognlien, A.~G. McLean, G.~Burke, and A.~Holm.
\newblock {2D} analysis of tokamak divertor-plasma detachment-bifurcation with
  operational parameters and geometries.
\newblock {\em Nucl. Mater. Energy}, 41:101811, 2024.

\bibitem{Zhao2026NFCliff}
M.~Zhao, T.~Rognlien, B.~Zhu, F.~Scotti, X.~Ma, and A.~McLean.
\newblock The trigger for plasma detachment bifurcation in the edge divertor
  region of tokamaks.
\newblock {\em Nucl. Fusion}, 67:014001, 2026.

\end{thebibliography}

\end{document}